\pdfoutput=1
\documentclass[10pt,aps,pra,twocolumn,nofootinbib,superscriptaddress,floatfix]{revtex4-2}
\usepackage{silence}
\usepackage{amsthm}
\usepackage{amsmath,bm}
\usepackage{amssymb}
\usepackage{amsfonts}
\usepackage{graphicx}
\usepackage{xcolor}
\usepackage{braket}
\usepackage{bbm}
\usepackage{ragged2e}
\usepackage[colorlinks=true,linkcolor=blue,citecolor=blue,urlcolor=blue]{hyperref}
\usepackage[capitalise]{cleveref}
\usepackage{xparse,tikz}
\usepgfmodule{decorations}
\usetikzlibrary{decorations,decorations.pathmorphing,patterns}

\newcommand{\ignore}[1]{}

\newcounter{SaveEqnCntr}

\newcommand{\be}{\begin{equation}}
\newcommand{\ee}{\end{equation}}
\newcommand{\ba}{\begin{eqnarray}}
\newcommand{\ea}{\end{eqnarray}}

\newtheorem{theorem}{Theorem}
\newtheorem{corollary}{Corollary}

\newtheorem{proposition}{Proposition}

\newtheorem{remark}{Remark}
\newtheorem{lemma}{Lemma}

\def\>{\rangle}
\def\<{\langle}

\begin{document}

\title{Sequential sharing of Bell nonlocality in continuous-variable systems}
 
\author{Sudip Chakrabarty}
\email{sudip27042000@gmail.com}
\affiliation{S. N. Bose National Centre for Basic Sciences, Block JD, Sector III, Salt Lake, Kolkata 700 106, India}
 
\author{A. S. Majumdar}
\email{archan@bose.res.in}
\affiliation{S. N. Bose National Centre for Basic Sciences, Block JD, Sector III, Salt Lake, Kolkata 700 106, India}

\begin{abstract}
Sequential sharing allows several independent observers, measuring one half of an entangled pair one after another, to each violate a Bell inequality with a single distant partner. It is well understood in finite dimensions but not for the continuous-variable (CV) states of quantum optics. In this work, we formulate sequential sharing of Bell nonlocality for CV states using photon-number pseudospin observables, for which we show that the problem is governed by a transverse pseudospin correlation and a local pseudospin polarization. With unsharp measurements, any nonzero transverse correlation supports arbitrarily long chains of violations for the two-mode squeezed vacuum (TMSV), photon-subtracted squeezed states, and entangled coherent states. With projective measurements assisted by local randomness and the measurement directions we use, the TMSV supports $N$ violations exactly when its mean photon number exceeds $2^{N-1}-1$, whereas photon subtraction, despite enhancing entanglement, never yields more than two, and a vanishing local polarization limits any state to two. Photon loss shortens all chains, more strongly for stronger squeezing, at a rate set by the photon statistics of the transmitted mode. We further show that heralded truncation to finitely many photon-number doublets leaves the conditional TMSV correlations unchanged. Finally, building on the isomorphic correspondence between photon-number pseudospin and the transverse spatial parity of single photons, we outline how every resource studied here can be emulated with linear optics, and identify two sequential observers with unsharp measurements as an experimentally accessible first test. These results identify the parity-sector structure of a state, rather than its non-Gaussianity or dimension, as what controls the recycling of Bell nonlocality in CV systems.
\end{abstract}
\maketitle
\tableofcontents

\section{Introduction}
\label{sec:introduction}

\subsection{Background and motivation}
 
Bell nonlocality marks one of the sharpest breaks quantum theory makes with classical intuition, rooted in the Einstein-Podolsky-Rosen argument~\cite{epr} and in Bell's response to it~\cite{Bellpaper,Bell1987}: the violation of a Bell inequality~\cite{CHSH} rules out any local hidden-variable account of quantum correlations. What began as a foundational puzzle is now a working resource, underwriting device-independent cryptography and randomness~\cite{crypto_ekert,cripto_rev,acin07,QCrev,LoCurtyQi2012,Gras2021,Farkas2024,Piro2010,Acin2012,Pivo2015}, self-testing~\cite{mckague,mckague12,MayersYao2004,supicrev,goswami2018,Bian2020}, reduced communication cost~\cite{Rev1,burnum1}, and network-level correlations relevant to quantum repeaters and the emerging quantum internet~\cite{Branciard_2010, Tavakoli2022, kunduBi, Bithree, repeater, repeater2, chakrabarty2026networknonlocalitytripartiteentangled, 10gisin17, northup2014quantum, dklm-6g7s}. Bell violations have been observed with photons over kilometre distances and without the fair-sampling assumption, with atoms, and with superconducting qubits~\cite{3gisin17,4gisin17,giustina2013,Shin2019,Zhong2019}, and loophole-free tests have been carried out with photons and with electron spins~\cite{Shalm2015,Hensen2015}.
 
A natural question follows: can this resource be reused? A single measurement is usually assumed to spend the nonlocality of a shared state, since any measurement disturbs what it touches. Such an intuition is, however, not valid in certain circumstances. If a chain of independent observers (Bobs) perform certain specially crafted measurements on the same half of an entangled pair in sequence, each handing the disturbed state to the next, several of them can, in turn, violate a Bell inequality with the one partner (Alice) who keeps the other half. A two-observer ceiling was found initially for one family of unsharp instruments~\cite{Silva2015,Mal2016}. However, it was later proved that a judiciously shrinking sequence of measurement strengths lets an unbounded number of observers share the nonlocality of a single maximally entangled qubit pair~\cite{BrownColbeck2020}. Sharp, projective measurements work just as well once supplemented by local randomness, first for two observers~\cite{SteffinlongoTavakoli2022} and then, with the required probabilities shrinking exponentially, for arbitrarily many observers~\cite{SasmalKanjilalPan2024}. A connection with Hardy's paradox has  shown that almost all pure entangled states allow CHSH violations between arbitrarily many sequential pairs of observers using only projective measurements and a small local memory~\cite{Steffinlongo2026Hardy}. 

The  idea of sequentially reusing quantum resources extends to
several kinds of quantum correlations, such as Bell-type nonlocality with multiple
settings~\cite{Das2019Facets,Cabello2021}, witnessing of entanglement~\cite{Bera2018,PhysRevA.101.042340,Srivastava2021},
quantum steerability sharing~\cite{Sasmal2018,Shenoy2019,PhysRevA.103.022421} and steerability of local quantum coherence~\cite{Datta2018NAQC}. Applications of quantum resource recycling through unsharp measurements have been exhibited for varied purposes such as
unbounded randomness extraction~\cite{Curchod2017} and remote state preparation by multiple observers~\cite{Datta2024RSP}, along with a verifiable advantage over
the non-sequential scenario~\cite{Das2022}. The projective mechanism has also been pushed well past a single qubit pair: it survives for pure bipartite states of arbitrary, finite dimension~\cite{Zhang2024}, and has been folded into an instrument-general framework for recycling entanglement and correlations more broadly~\cite{Wang2025,RaoKanjilal2026}. Moreover,
the scenario of sequential recycling of quantum resources has been demonstrated experimentally with unsharp as well as probabilistic projective measurements~\cite{Schiavon2017,Hu2018npjQI,Feng2020,Huo2026}.

The above studies have clearly demonstrated that sharing of quantum resources is not restricted to a single qubit pair. However, existing investigations pertain only to larger, but still finite-dimensional Hilbert spaces. We therefore ask whether sequential sharing can also be realized in continuous-variable (CV) systems, and more specifically, whether the structure of CV states leads to new features in the recycling of Bell nonlocality. This question is particularly relevant for quantum optics, where CV platforms already provide many of the central resources for modern quantum technology~\cite{Braunstein2005,Adesso2014,Andersen2009, Bartlett2002,Lloyd1999}. Gaussian states, and the two-mode squeezed vacuum in particular, are workhorse resources for teleportation, networking, and quantum communication~\cite{Gaussian2012}, while non-Gaussian operations such as photon subtraction can enhance their entanglement, enable distillation of Gaussian entanglement~\cite{Eisert2002,Giedke2002}, and generate nonclassicality remotely using Gaussian correlations~\cite{Walschaers2020, Xiang2022, Liu2022, Walschaers2023, chakrabarty2026exact_monogamy, chakrabarty2026exact_catalysis}. Non-Gaussian states can exhibit distinctive forms of CV nonclassicality, including Wigner-function negativity~\cite{Wigner,Bell1986,Kenfack2004, Nongaussian_Waleschaers,Genoni2007, mallick2025, smithey1993measurement,leibfried1996experimental,Hoshi2025, chakrabarty2026operationalcertificationnonclassicalityarbitrary, chakrabarty2026measurement_induced}. This motivates asking whether the non-Gaussian structure that distinguishes such states from their Gaussian counterparts also affects how Bell nonlocality can be sequentially shared.
 
A primary obstacle is that CV observables, the field quadratures, carry continuous spectra, while the Clauser-Horne-Shimony-Holt (CHSH) inequality is built for two outcomes for each party. Several inequivalent routes around this obstacle are known. Quadrature measurements by homodyne detection are the most accessible, but they cannot reveal the nonlocality of the two-mode squeezed vacuum: its Wigner function is positive and itself provides a local hidden-variable model for all quadrature outcomes~\cite{Bell1986}, so a Bell test built on quadrature outcomes alone requires specifically engineered non-Gaussian states together with a binning of the continuous outcomes (see Ref.~\cite{thearle_2018} for an experiment with CV measurements). On the other hand, displaced-parity measurements do detect the nonlocality of the two-mode squeezed vacuum~\cite{Banaszek1998,Jeong2003}, but the violation they give stays well below the Tsirelson bound even for infinite squeezing, and displaced-parity operators taken at different phase-space points do not close under multiplication, so no compact correlation-matrix description is available.

Nonetheless, pseudospin operators avoid limitations of both of the above  measurement prescriptions. They pair neighbouring Fock states into even-odd doublets and act on the full Fock space of the mode~\cite{Chen_Maximal_Bell,GHZ_cv,Dorantes2009,zhang2011,dklm-6g7s}. The $z$ component of a pseudospin operator, $s_z$, coincides, up to a sign, with the photon-number parity operator. With them, every two-mode squeezed vacuum with nonzero squeezing violates the CHSH inequality, and the violation reaches the Tsirelson bound in the limit of infinite squeezing~\cite{Chen_Maximal_Bell}. They obey an $\mathfrak{su}(2)$ algebra, so the maximal CHSH value of an arbitrary CV state is available in closed form through a $3\times3$ correlation matrix, and unsharp versions of the measurements, together with their state-update rules, can be written down explicitly. The last property is what a sequential scenario needs, since there the post-measurement state matters as much as the outcome statistics. For these reasons, pseudospin observables underlie a considerable body of work on CV nonlocality and network correlations~\cite{photon_subtracted, dklm-6g7s, Braunstein2005, CV_Werner}, and they are the natural choice for the present problem. The resulting Bell test is accordingly dichotomic, an effective-qubit CHSH inequality carried by an infinite-dimensional state, rather than a genuinely higher-dimensional generalization of CHSH of the kind recently built directly from Wigner negativity~\cite{Meyer2026}.
 However, what has not yet been examined is whether nonlocality built this way can be shared sequentially. The motivation of the present paper is to
 address this significant gap.
 
 Since the pseudospin operators obey the same commutation relations as Pauli operators while acting on the whole Fock space,  the measurement-disturbance mechanism of the known qubit constructions~\cite{Silva2015,Mal2016,BrownColbeck2020,SasmalKanjilalPan2024} is available here as well. The CV-specific content enters through the state-dependent values of the pseudospin correlations and of the local polarization, which are fixed by the photon-number distribution of the resource, and through the finite-doublet structure considered later.
Our aim is therefore not merely to reproduce the known qubit sharing mechanism in an infinite-dimensional Hilbert space, but to further determine how the internal structure of CV resources modifies the  mechanism of sequential sharing. Through our present work we show that the distinction between the universal and the CV-specific parts of the construction is sharpest when the two measurement protocols are compared. For the unsharp protocol, the sequential recursion reduces to the known qubit recursion after replacing the relevant transverse qubit correlation by the CV quantity $\kappa_\rho$, the transverse pseudospin correlation parameter. By contrast, the probabilistic projective protocol depends additionally on the local pseudospin polarization $m_\rho$, and therefore distinguishes CV resources that can have similar Bell correlations but different internal structure. The finite-doublet construction introduces a further CV feature through a preparation probability that changes with the number of retained photon-number sectors. Such state-dependent effects comprise specific highlights of our analysis. Put differently, a pseudospin test probes a CV state through an effective two-qubit state (Sec.~\ref{subsec:pseudospin}), and the question we answer is which effective states the standard CV resources reach, at what energy, and how robustly.

\subsection{Main results}
\label{subsec:main_results}

Our main results can be summarized as follows.
\begin{itemize}
\item
We formulate sequential CHSH sharing for CV states using photon-number pseudospin observables and show that the relevant correlations are governed by a $3\times3$ pseudospin correlation tensor.  For the class of states considered here, the tensor is characterized by a transverse correlation $\kappa_\rho$ and a local pseudospin polarization $m_\rho$. We apply the framework to four varieties of CV states, {\it viz.}, (i) the two-mode squeezed vacuum, (ii) asymmetric and (iii) symmetric photon-subtracted squeezed states, and (iv) an entangled coherent state.
\item
For sequential unsharp measurements implemented through the L\"uders instrument, we derive a general recursion for the CHSH value obtained by each Bob in terms of the two dominant singular directions of the pseudospin correlation matrix $T$, whose squared singular values we denote by $u_1\geq u_2$, that is, the two largest eigenvalues of $T^{\mathsf T}T$. We show that any state with $u_1=1$, which means one pseudospin direction is perfectly correlated, and $u_2>0$ admits a protocol supporting an arbitrarily large prescribed number of sequential CHSH violations. The CV dependence enters through $u_2$, or equivalently through $|\kappa_\rho|$ for the states studied here, for which $u_1=1$ and $u_2=\kappa_\rho^2$.
\item
For sequential probabilistic projective measurements (PPM), we derive a different recursion in which the local pseudospin polarization enters explicitly. The two-mode squeezed vacuum lies on the exact effective-qubit boundary $\kappa_\rho^2+m_\rho^2=1$, and for the measurement directions we use, it supports $N$ sequential violations if and only if its total mean photon number exceeds $2^{N-1}-1$, so the attainable chain length grows  logarithmically with energy. A vanishing local polarization, as for the entangled coherent state, limits the PPM chain to two observers irrespective of the values of the correlations.
\item
For the lossless PPM scenario, the TMSV furnishes the longest chains at fixed mean photon number. Photon subtraction enhances entanglement and lowers the local polarization, yet neither photon-subtracted state supports more than two PPM violations anywhere in the squeezing range we examine in the absence of loss. Non-Gaussianity alone therefore does not determine sequential sharing. What matters is how correlations and local polarization are distributed among the pseudospin sectors.
\item
We show that unbounded unsharp sharing requires a perfectly correlated pseudospin direction, and derive a general upper bound on the chain length when this correlation is imperfect. Applied to photon loss, the bound shows that a loss of one percent already limits a TMSV to a few sequential observers, and that stronger squeezing makes the chain more fragile, because more photons are lost. Robustness to loss is therefore set by the photon-number statistics of the transmitted mode rather than by non-Gaussianity as such. The most robust resource is the one that reaches a strong pseudospin correlation with the fewest photons in Bob's mode. Close to its single-photon limit, the entangled coherent state does this best and keeps two unsharp violations under about $17\%$ loss.
\item
We introduce a heralded truncation to finitely many photon-number doublets. This preserves the pseudospin algebra within the retained subspace while introducing a preparation probability $p_n$. For the TMSV the conditional correlations are exactly independent of the truncation order, and for the entangled coherent state the lowest doublet alone gives an exact pseudospin singlet. For the non-Gaussian resources, both the conditional correlations and $p_n$ depend on the truncation order, producing a CV trade-off between conditional Bell violation and preparation yield.
\item
We outline an optical route to testing these predictions, based on the isomorphic correspondence between photon-number pseudospin observables of single-mode multiphoton fields and spatial-parity observables of single photons distributed across many transverse modes. Both constructions realize the same $\mathfrak{su}(2)$ algebra, so spatially entangled photon pairs can emulate all the four of our studied resource states. Two sequential observers form the realistic first target, and the unsharp protocol tolerates considerably lower visibility than the projective one.
\end{itemize}
 
\subsection{Organization of the paper}
 
Section~\ref{sec:preliminaries} introduces the pseudospin observables, 
provides an overview of the correlation-matrix description of CHSH nonlocality, and presents the four CV states used throughout the paper, together with a summary of their pseudospin correlation structure (the underlying derivations are collected in Appendix~\ref{app:state_derivations}). Section~\ref{s3} develops the general sequential-sharing framework, first for unsharp measurements (Sec.~\ref{sec:unbounded_unsharp}) and then for probabilistic projective measurements (Sec.~\ref{sec:ppm}). Section~\ref{sec:state_specific_results} applies both protocols to the four classes of CV states considered here and compares their sequential-sharing performance. Section~\ref{sec:truncated} studies truncated pseudospin measurements acting on a finite number of photon-number doublets. Section~\ref{sec:experimental_feasibility} outlines an experimental route to the CV pseudospin protocols using spatial-parity photonic qubits, taking into account the limits set by finite visibility and photon loss. Section~\ref{sec:conclusion} summarizes our findings and outlines directions for future work. Detailed derivations and proofs are collected in Appendices~\ref{app:state_derivations}--\ref{app:ppm}.
 
\section{Setting: pseudospin observables and correlation matrix}\label{sec:preliminaries}
 
This section sets up the tools used throughout the paper. We first introduce the pseudospin observables that turn a CV mode into an effective qubit, then recall how the CHSH value of a two-qubit-like system is controlled by the singular values of its correlation matrix, and finally apply this construction to four representative CV states, summarizing the results in Table~\ref{tab:state_summary}. The discussion here focuses on the physical picture, while detailed derivations behind that table are given in Appendix~\ref{app:state_derivations}.
 
\subsection{Pseudospin observables}
\label{subsec:pseudospin}
 
The idea behind pseudospin observables is simple: since the CHSH inequality requires dichotomic outcomes, one can organize the Fock space into parity doublets whose operators obey the Pauli algebra within each doublet.
This construction does not truncate the physical Hilbert space: the full pseudospin operators act simultaneously on infinitely many orthogonal doublets.
For a non-negative integer $q$, which fixes where the pairing starts, we define
\begin{align}
s_x^{(q)}
&=
\sum_{n=0}^{\infty}
\Big(
\ket{2n+q}\bra{2n+q+1} \nonumber\\
&\qquad +
\ket{2n+q+1}\bra{2n+q}
\Big),
\nonumber\\
s_y^{(q)}
&=
i\sum_{n=0}^{\infty}
\Big(
\ket{2n+q}\bra{2n+q+1}\nonumber\\
&\qquad 
-
\ket{2n+q+1}\bra{2n+q}
\Big),
\nonumber\\
s_z^{(q)}
&=
\sum_{n=0}^{\infty}
\Big(
\ket{2n+q+1}\bra{2n+q+1} \nonumber\\
&\qquad 
-
\ket{2n+q}\bra{2n+q}
\Big).
\label{eq:pseudospin_def}
\end{align}
This decomposes the whole Fock space into the orthogonal doublets $\mathcal H=\bigoplus_{n=0}^{\infty}\operatorname{span}\{\ket{2n},\ket{2n+1}\}$ for $q=0$, and within each doublet the operators $\{s_x^{(0)},s_y^{(0)},s_z^{(0)}\}$ act exactly as Pauli operators, up to the sign convention fixed in Eq.~\eqref{eq:pseudospin_def}. For $q>0$ the same construction acts on the shifted subspace $\mathcal H_q=\operatorname{span}\{\ket{q},\ket{q+1},\ldots\}$, whose identity we denote $\mathbb I_q$; the $q$ lowest Fock states, $\ket0,\ldots,\ket{q-1}$, are annihilated by every $s_i^{(q)}$ and play no role below. Every state to which we apply an offset $q>0$ below (the asymmetrically photon-subtracted state of Sec.~\ref{subsec:cv_states}, with $q_A=1$) has support entirely within $\mathcal H_{q_A}\otimes\mathcal H_{q_B}$, so all statements involving dichotomic pseudospin observables below are to be understood on this subspace, on which $S_{\boldsymbol n}^{(q)}$ is dichotomic with eigenvalues $\pm1$, exactly as for $q=0$. On $\mathcal H_q$ the pseudospin operators reproduce the $\mathfrak{su}(2)$ algebra exactly,
\begin{align}
\left(s_i^{(q)}\right)^2 &= \mathbb I_q,
\nonumber \\
\left[s_i^{(q)},s_j^{(q)}\right] &= 2i\epsilon_{ijk}s_k^{(q)},
\nonumber \\
\left\{s_i^{(q)},s_j^{(q)}\right\} &= 2\delta_{ij}\mathbb I_q,
\label{eq:pseudospin_algebra}
\end{align}
with $i,j,k\in\{x,y,z\}$, so that $\boldsymbol s^{(q)}=(s_x^{(q)},s_y^{(q)},s_z^{(q)})$ furnishes an infinite direct sum of two-dimensional representations of $\mathfrak{su}(2)$. The raising and lowering combinations $s_\pm^{(q)}=\tfrac12(s_x^{(q)}\pm is_y^{(q)})$ interchange the two members of each doublet, and the same algebra generates rotations in the effective parity-spin space through $U(\vartheta,\boldsymbol n)=\exp[-\tfrac{i\vartheta}{2}S_{\boldsymbol n}^{(q)}]=\cos(\vartheta/2)\,\mathbb I_q-i\sin(\vartheta/2)\,S_{\boldsymbol n}^{(q)}$, where, for a unit vector $\boldsymbol n=(n_x,n_y,n_z)$, we write $S_{\boldsymbol n}^{(q)}=\boldsymbol n\cdot\boldsymbol s^{(q)}$. This directional observable has eigenvalues $\pm1$, with projectors $\Pi_{b|\boldsymbol n}^{(q)}=\tfrac12[\mathbb I_q+(-1)^bS_{\boldsymbol n}^{(q)}]$, $b\in\{0,1\}$. Because Eqs.~\eqref{eq:pseudospin_algebra} are precisely the algebraic relations obeyed by Pauli observables, every technique developed for two-qubit Bell tests carries over to CV states once the Pauli correlation matrix is replaced by the pseudospin correlation matrix introduced next.

There is a transparent way to see why this works. Grouping the Fock states into doublets identifies the Hilbert space of a mode (or $\mathcal H_q$, for $q>0$) with $\mathbb C^2\otimes\ell^2(\mathbb N)$, a parity qubit together with a doublet label, and on this decomposition every pseudospin operator acts as a Pauli operator on the parity qubit, up to the sign convention of Eq.~\eqref{eq:pseudospin_def}, and as the identity on the label. Pseudospin statistics, including the post-measurement states of the sequential protocols below, therefore depend on a CV state only through the effective two-qubit state obtained by discarding the doublet labels. We regard this as the strength of the construction rather than a limitation. It makes the sequential problem solvable in closed form for genuinely infinite-dimensional states, and it moves the CV content of the problem to the question of which effective two-qubit states the physical CV resources actually produce. Squeezing, photon subtraction, and coherent superpositions reach very different effective states, as the TMSV with its pure effective state and the photon-subtracted states with their mixed ones show below. The costs of reaching them, in mean photon number, in heralding probability after truncation, and in sensitivity to photon loss, are invisible at the qubit level.
 
\subsection{Pseudospin correlation matrix and CHSH nonlocality}
\label{subsec:correlation_matrix}
 
Let $\rho_{AB}$ be a bipartite two-mode CV state, with Alice and Bob free to use pseudospin operators with offsets $q_A$ and $q_B$, respectively. The associated pseudospin correlation matrix is the real $3\times3$ matrix $T^{(q_A,q_B)}(\rho_{AB})=[T_{ij}^{(q_A,q_B)}]_{i,j=x,y,z}$, with entries $T_{ij}^{(q_A,q_B)}=\operatorname{Tr}[\rho_{AB}(s_i^{(q_A)}\otimes s_j^{(q_B)})]$; we write simply $T(\rho_{AB})$ when the offsets are clear from context. For unit vectors $\boldsymbol a,\boldsymbol b\in\mathbb R^3$, the two-point correlation is $\langle S_{\boldsymbol a}^{(q_A)}\otimes S_{\boldsymbol b}^{(q_B)}\rangle_{\rho_{AB}}=\boldsymbol a^{\mathsf T}T\boldsymbol b$, so  for the pseudospin CHSH test $T$ plays the same mathematical role as the spin-correlation matrix of a two-qubit system. For the CHSH operator 
\[\mathcal B_{\mathrm{CHSH}}=A_0\otimes(B_0+B_1)+A_1\otimes(B_0-B_1),\]
with $A_x=S_{\boldsymbol a_x}^{(q_A)}$ and $B_y=S_{\boldsymbol b_y}^{(q_B)}$, the CHSH value is, 
\begin{align*}
\mathcal I_{\mathrm{CHSH}} &=\operatorname{Tr}[\rho_{AB}\mathcal B_{\mathrm{CHSH}}]\\
&=\boldsymbol a_0^{\mathsf T}T(\boldsymbol b_0+\boldsymbol b_1)+\boldsymbol a_1^{\mathsf T}T(\boldsymbol b_0-\boldsymbol b_1),
\end{align*} 
and any local hidden-variable model satisfies $|\mathcal I_{\mathrm{CHSH}}|\leq2$. Writing $U=T^{\mathsf T}T$ for the associated positive semidefinite matrix, with eigenvalues ordered as $u_1\geq u_2\geq u_3\geq0$ and singular values $t_i=\sqrt{u_i}$, the pseudospin algebra guarantees that the standard qubit correlation-matrix optimization~\cite{Horodecki_Bell} applies unchanged, giving the maximal achievable CHSH value
\begin{equation}
\mathcal I_{\mathrm{CHSH}}^{\max}(\rho_{AB})
=
2\sqrt{u_1+u_2}
=
2\sqrt{t_1^2+t_2^2}.
\label{eq:max_chsh_singular}
\end{equation}
The state therefore violates CHSH under the chosen pseudospin representation exactly when $t_1^2+t_2^2>1$. Let $\boldsymbol c_1,\boldsymbol c_2$ be orthonormal eigenvectors of $TT^{\mathsf T}$ associated with $u_1,u_2$; the corresponding right singular vectors,
\begin{equation}
\boldsymbol d_i
=
\frac{T^{\mathsf T}\boldsymbol c_i}{\left\|T^{\mathsf T}\boldsymbol c_i\right\|}
=
\frac{T^{\mathsf T}\boldsymbol c_i}{t_i},
\qquad i=1,2,
\label{eq:right_singular_vectors}
\end{equation}
identify the two correlation axes relevant to the optimal test, satisfying $\boldsymbol c_i^{\mathsf T}T\boldsymbol d_i=t_i$. This decomposition is what makes the sequential analysis tractable: as we show in Sec.~\ref{s3}, successive observers suppress the two singular directions at different rates, and the whole sequential problem reduces to tracking just $t_1$ and $t_2$.
 
\subsection{Four classes of continuous-variable states}
\label{subsec:cv_states}
 
We now introduce the four CV states used throughout this work, a two-mode squeezed vacuum (TMSV) and two of its photon-subtracted variants, together with an entangled coherent state. We record the transverse pseudospin correlation and local pseudospin polarization that control their sequential-sharing behavior. All four classes  share a common structure: with a suitable choice of the offsets $q_A,q_B$ and after local sign relabelings, their pseudospin correlation matrix is diagonal,
\begin{equation}
T_{\rho}
=
\operatorname{diag}\left(\kappa_{\rho},-\kappa_{\rho},1\right),
\label{eq:state_specific_canonical_T}
\end{equation}
so that its two largest singular values are simply $t_1=1$ and $t_2=|\kappa_\rho|$, and $u_1=1$, $u_2=\kappa_\rho^2$. The single number $\kappa_\rho$, the transverse pseudospin correlation, therefore encodes the entire pseudospin-CHSH content of the state,
\begin{equation}
\mathcal I_{\rho}^{\max}
=
2\sqrt{1+\kappa_{\rho}^{2}},
\label{eq:universal_chsh}
\end{equation}
which reaches the Tsirelson bound $2\sqrt2$ as $\kappa_\rho\to1$. A second quantity, Alice's local longitudinal pseudospin polarization $m_\rho=\left| \operatorname{Tr}[\rho_A s_z^{(q_A)}] \right|$, plays no role in Eq.~\eqref{eq:universal_chsh} but turns out to be essential once we move to sequential sharing with probabilistic projective measurements in Sec.~\ref{sec:ppm}. For the sequential problem, $\kappa_\rho$ and $m_\rho$ play complementary roles. The former determines the strength of the transverse Bell correlations and therefore the initial CHSH violation, while the latter does not affect the maximal CHSH value of Eq.~\eqref{eq:universal_chsh}, but enters the disturbance dynamics of probabilistic projective measurements. This distinction will allow us to separate features arising through the effective-qubit description from those  emanating from the underlying CV state.
 
\subsubsection{Two-mode squeezed vacuum (TMSV)} 
The TMSV state, $\ket{\zeta(r)}=\exp[r(\hat a^{\dagger}\hat b^{\dagger}-\hat a\hat b)]\ket{0,0}$ with squeezing parameter $r\geq0$, is most conveniently written in the Fock basis using $\lambda=\tanh r\in[0,1)$ as
\begin{equation}
\ket{\zeta_\lambda}
=
\sqrt{1-\lambda^2}
\sum_{n=0}^{\infty}
\lambda^n\ket{n,n}.
\label{eq:tmsv_state}
\end{equation}
Since the two modes always carry the same photon number, the natural choice of offsets is $q_A=q_B=0$, and every term in the state has matching parity in the two modes, so the longitudinal correlation is perfect, $\langle s_z^{(0)}\otimes s_z^{(0)}\rangle_{\zeta_\lambda}=1$. The transverse correlation follows from summing the doublet-crossing matrix elements (Appendix~\ref{app:derivation_tmsv}) and gives the compact result
\begin{equation}
\kappa_{\zeta}(\lambda)
=
\frac{2\lambda}{1+\lambda^2}
=
\tanh(2r),
\label{eq:tmsv_kappa}
\end{equation}
with $\langle s_y^{(0)}\otimes s_y^{(0)}\rangle_{\zeta_\lambda}=-\kappa_\zeta$ and all mixed correlations vanishing, so $T_\zeta=\operatorname{diag}(\kappa_\zeta,-\kappa_\zeta,1)$ exactly as in Eq.~\eqref{eq:state_specific_canonical_T}. Every entangled TMSV state, $r>0$, therefore violates the pseudospin CHSH inequality, with $\mathcal I_\zeta^{\max}=2\sqrt{1+\tanh^2(2r)}\to2\sqrt2$ as $r\to\infty$. The reduced state is thermal, and its local polarization is
\begin{equation}
m_{\zeta}(\lambda)
=
\frac{1-\lambda^2}{1+\lambda^2}
=
\operatorname{sech}(2r),
\label{eq:tmsv_m}
\end{equation}
so that $\kappa_\zeta$ and $m_\zeta$ satisfy the exact identity
\begin{equation}
\kappa_\zeta^2+m_\zeta^2=1,
\label{eq:tmsv_effective_bloch_identity}
\end{equation}
meaning that the TMSV behaves, in the pseudospin picture, exactly like a pure two-qubit state in Schmidt form, a fact we exploit repeatedly below.
 
\subsubsection{Photon-subtracted squeezed states} 
Removing a photon from a squeezed state is a standard way of injecting non-Gaussianity while enhancing entanglement at fixed squeezing~\cite{Navararrete2012,lee2011}; such conditional photon-subtraction operations have been realized experimentally via heralded click or homodyne detection~\cite{Zavatta2004,Parigi2007}, and the resulting states are moreover connected to the complexity of boson sampling~\cite{boson_sampling}. Subtracting a single photon from Bob's mode of the TMSV, $(\mathbb I\otimes\hat b)\ket{\zeta_\lambda}$, gives the normalized asymmetrically photon-subtracted state
\begin{equation}
\ket{\xi_1}
=
(1-\lambda^2)
\sum_{n=0}^{\infty}
\lambda^n\sqrt{n+1}\,
\ket{n+1,n}.
\label{eq:asym_ps_state}
\end{equation}
Because the two modes now differ by exactly one photon, the natural offsets are $q_A=1$, $q_B=0$, restoring a perfect longitudinal correlation, $\langle s_z^{(1)}\otimes s_z^{(0)}\rangle_{\xi_1}=1$. The transverse correlation and the local polarization are computed in Appendix~\ref{app:derivation_ps} and read
\begin{align}
\kappa_{\xi_1}(\lambda)
&=
2\lambda(1-\lambda^2)^2
\sum_{n=0}^{\infty}
\lambda^{4n}\sqrt{(2n+1)(2n+2)},
\nonumber \\ 
m_{\xi_1}(\lambda)
&=
\left(\frac{1-\lambda^2}{1+\lambda^2}\right)^{\!2}.
\label{eq:asym_kappa_m}
\end{align}
Subtracting one photon from \emph{each} mode instead, $(\hat a\otimes\hat b)\ket{\zeta_\lambda}$, gives the symmetrically photon-subtracted state, which remains photon-number correlated and so keeps $q_A=q_B=0$,
\begin{equation}
\ket{\xi_2}
=
(1-\lambda^2)\sqrt{\frac{1-\lambda^2}{1+\lambda^2}}
\sum_{n=0}^{\infty}
(n+1)\lambda^n\ket{n,n},
\label{eq:sym_ps_state}
\end{equation}
again with unit longitudinal correlation, and with transverse correlation and local polarization (Appendix~\ref{app:derivation_ps})
\begin{align}
\kappa_{\xi_2}(\lambda)
&=
\frac{4\lambda(1+3\lambda^4)}{(1+\lambda^2)^4},
\nonumber \\
m_{\xi_2}(\lambda)
&=
\left(\frac{1-\lambda^2}{1+\lambda^2}\right)^{\!4}
=
m_{\xi_1}(\lambda)^2.
\label{eq:sym_kappa_m}
\end{align}
The relation $m_{\xi_2}=m_{\xi_1}^2$ follows from the alternating photon-number sums evaluated in Appendix~\ref{app:derivation_ps}: with $f=(1-\lambda^2)/(1+\lambda^2)$ one finds $m_\zeta=f$, $m_{\xi_1}=f^2$, and $m_{\xi_2}=f^4$, so each photon subtraction lowers the local polarization at fixed squeezing. Neither photon-subtracted state saturates $\kappa^2+m^2=1$, in contrast to the TMSV. The reason is that the TMSV has the same ratio $\lambda$ between the two amplitudes of every even-odd doublet, whereas after photon subtraction this ratio varies from doublet to doublet, so that no single Schmidt angle describes all of them. In the language of Sec.~\ref{subsec:pseudospin}, the effective two-qubit state of the TMSV is pure, while that of a photon-subtracted state is a mixture of differently weighted Schmidt states. 
In general $\kappa_\rho^2+m_\rho^2\leq1$ (Appendix~\ref{app:ppm_necessary}), because the operator $\cos\theta\,s_x^{(q_A)}\otimes s_x^{(q_B)}+\sin\theta\,s_z^{(q_A)}\otimes\mathbb I$ squares to the identity for every $\theta$ and its expectation value therefore cannot exceed unity; the departure from equality measures how unevenly the correlations are distributed over the photon-number doublets.
 
\subsubsection{Entangled coherent state}
\begin{figure*}[t]
\centering
\includegraphics[width=0.9\linewidth]{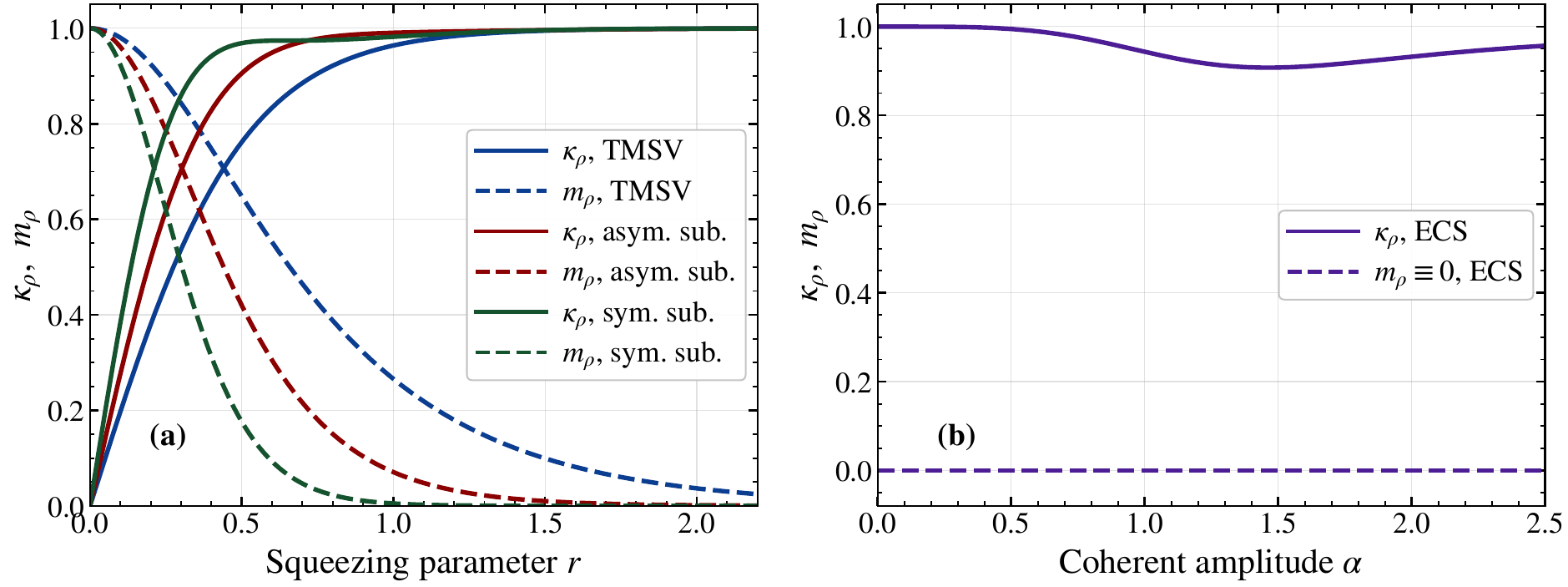}
\caption{
    \small \justifying
    Transverse pseudospin correlation $\kappa_\rho$ and local pseudospin polarization $m_\rho$ (Table~\ref{tab:state_summary}) as a function of the state parameter. (a) TMSV, asymmetrically subtracted, and symmetrically subtracted squeezed states versus the squeezing parameter $r$ ($\lambda=\tanh r$): $\kappa_\rho$ (solid) grows monotonically toward the qubit value $\kappa_\rho=1$, while $m_\rho$ (dashed) decays away from it, and only the TMSV keeps $\kappa_\rho^2+m_\rho^2=1$ exactly at every $r$, the pseudospin-Schmidt condition entering Theorem~\ref{thm:ppm_unbounded_cv}. (b) Entangled coherent state versus the coherent amplitude $\alpha$: $m_{\mathrm{ECS}}\equiv0$ for every $\alpha$, so its CHSH content is carried by $\kappa_{\mathrm{ECS}}=Q^2(\alpha)$ alone, which is not monotonic in $\alpha$.
}
\label{fig:state_correlations}
\end{figure*}

As a representative non-Gaussian resource of a different kind, we also consider the antisymmetric entangled coherent state~\cite{Sanders_1992_ECS,Van_Enk_ECS,DeFabritiis2023_ECS}
\begin{align}
\ket{\mathrm{ECS}_{\alpha}}
&=
\mathcal N_{\alpha}
\left(\ket{\alpha}\ket{-\alpha}-\ket{-\alpha}\ket{\alpha}\right), \label{eq:ECS_state}
\\
\text{where}\;\;\;
\mathcal N_{\alpha}
&=
\frac{1}{\sqrt{2(1-e^{-4\alpha^2})}}, \nonumber
\end{align}
for real, nonzero $\alpha$. Writing the coherent states in terms of the normalized even and odd cat states $\ket{\alpha_\pm}=(\ket{\alpha}\pm\ket{-\alpha})/\sqrt{2(1\pm e^{-2\alpha^2})}$ exposes the parity structure of the state,
\begin{equation}
\ket{\mathrm{ECS}_{\alpha}}
=
\frac{1}{\sqrt2}
\left(\ket{\alpha_-}\ket{\alpha_+}-\ket{\alpha_+}\ket{\alpha_-}\right),
\label{eq:ECS_cat_basis}
\end{equation}
so that the ECS is a maximally entangled state within the two-dimensional space locally spanned by the even and odd cat states, $q_A=q_B=0$. Because the two modes always carry opposite parity, the longitudinal correlation is $\langle s_z^{(0)}\otimes s_z^{(0)}\rangle_{\mathrm{ECS}_\alpha}=-1$. For finite $\alpha$, however, the physical pseudospin operator does not map $\ket{\alpha_+}$ perfectly onto $\ket{\alpha_-}$, so the transverse correlation is controlled by the parity-flip overlap
\begin{align}
Q(\alpha)
&=
\bra{\alpha_+}s_x^{(0)}\ket{\alpha_-} \nonumber\\
&=
\frac{\displaystyle\sum_{n=0}^{\infty}\dfrac{\alpha^{4n+1}}{\sqrt{(2n)!(2n+1)!}}}{\sqrt{\cosh(\alpha^2)\sinh(\alpha^2)}},
\label{eq:ECS_Q}
\end{align}
and one finds $\langle s_x^{(0)}\otimes s_x^{(0)}\rangle_{\mathrm{ECS}_\alpha}=\langle s_y^{(0)}\otimes s_y^{(0)}\rangle_{\mathrm{ECS}_\alpha}=-Q^2(\alpha)$ (Appendix~\ref{app:derivation_ecs}), so that, up to an overall sign that can be absorbed into local relabelings, $\kappa_{\mathrm{ECS}}(\alpha)=Q^2(\alpha)$. Since $\rho_A$ is an equal mixture of $\ket{\alpha_+}$ and $\ket{\alpha_-}$, which carry opposite parity, the local polarization vanishes identically, $m_{\mathrm{ECS}}=0$, for every $\alpha$: this is the one state among the four for which the PPM protocol of Sec.~\ref{sec:ppm} receives no help from the local marginal. Table~\ref{tab:state_summary} collects these results, and Fig.~\ref{fig:state_correlations} shows $\kappa_\rho$ and $m_\rho$ as functions of the state parameters. Since all four states satisfy Eq.~\eqref{eq:state_specific_canonical_T}, their pseudospin-CHSH value is governed entirely by $\kappa_\rho$ through Eq.~\eqref{eq:universal_chsh}, while $m_\rho$ is what later distinguishes them once sequential sharing is considered. This is the sense in which the CV dependence of every state considered here collapses onto two numbers, and it is what makes a unified sequential treatment possible in Sec.~\ref{s3}.
 
\begin{table*}[t]
\centering
\small
\caption{\small\justifying Transverse pseudospin correlation $\kappa_\rho$ and local pseudospin polarization $m_\rho$ for the four CV resources of Sec.~\ref{subsec:cv_states}, each with correlation matrix $T_\rho=\operatorname{diag}(\kappa_\rho,-\kappa_\rho,1)$. Derivations are given in Appendix~\ref{app:state_derivations}.}
\label{tab:state_summary}
\begin{tabular*}{\textwidth}{@{\extracolsep{\fill}}lll}
\hline\hline
State & $\kappa_\rho$ & $m_\rho$ \\
\hline
TMSV, $\ket{\zeta_\lambda}$ & $\dfrac{2\lambda}{1+\lambda^2}=\tanh(2r)$ & $\dfrac{1-\lambda^2}{1+\lambda^2}=\operatorname{sech}(2r)$ \\[2mm]
Asymmetric subtraction, $\ket{\xi_1}$ & $2\lambda(1-\lambda^2)^2\displaystyle\sum_{n=0}^\infty\lambda^{4n}\sqrt{(2n{+}1)(2n{+}2)}\ \ $ (Eq.~\eqref{eq:asym_kappa_m}) & $\left(\dfrac{1-\lambda^2}{1+\lambda^2}\right)^{2}$ \\[3mm]
Symmetric subtraction, $\ket{\xi_2}$ & $\dfrac{4\lambda(1+3\lambda^4)}{(1+\lambda^2)^4}$ & $\left(\dfrac{1-\lambda^2}{1+\lambda^2}\right)^{4}$ \\[2mm]
ECS, $\ket{\mathrm{ECS}_\alpha}$ & $Q^2(\alpha)$, Eq.~\eqref{eq:ECS_Q} & $0$ \\
\hline\hline
\end{tabular*}
\end{table*}
 
\section{Framework for sequential sharing}\label{s3}
 
\begin{figure*}[t]
\centering
\begin{tikzpicture}[scale=1, every node/.style={scale=0.9}]
 
    \node[draw=black!90!black, fill=red!60, circle, minimum size=1.5cm] (alice) at (0,3) {Alice};
    \node[] (alice_input) at (-0.7,4.1) {$X$};
    \node[] (alice_output) at (0.9,4.1) {$A$};
    \draw[->, thick] (alice_input) -- (alice);
    \draw[->, thick] (alice) -- (alice_output);
 
    \node[draw=red!90!black, fill=red!30, circle, minimum size=1.2cm] (bob1) at (0,0) {Bob$^{(1)}$};
    \node[] (bob1_input) at (-0.7, -1.1) {$Y^{(1)}$};
    \node[] (bob1_output) at (0.9, -1.1) {$B^{(1)}$};
    \draw[->, thick] (bob1_input) -- (bob1);
    \draw[->, thick] (bob1) -- (bob1_output);

    \node[] (state) at (-1.5,1.5) {$\rho_{AB^{(1)}}$};
    \draw[->, decorate, thick, decoration={snake, amplitude=.4mm, segment length=2mm}] (state) -- (alice);
    \draw[->, decorate, thick, decoration={snake, amplitude=.4mm, segment length=2mm}] (state) -- (bob1);
 
    \fill[pattern=north east lines, pattern color = magenta!100] (1.0,-0.6) rectangle ++(0.15,1.2);
 
    \node[draw=red!90!black, fill=red!15, circle, minimum size=1.2cm] (bob2) at (2.5,0) {Bob$^{(2)}$};
    \node[] (bob2_input) at (1.8, -1.1) {$Y^{(2)}$};
    \node[] (bob2_output) at (3.2, -1.1) {$B^{(2)}$};
    \draw[->, thick] (bob2_input) -- (bob2);
    \draw[->, thick] (bob2) -- (bob2_output);
    \draw[->, decorate, thick, decoration={snake, amplitude=.4mm, segment length=2mm}] (bob1) -- (bob2);
 
    \fill[pattern=north east lines, pattern color = magenta!80] (3.5,-0.6) rectangle ++(0.15,1.2);
 
    \node[] (dots) at (4.5,0) {\dots};
    \node[] at (4.5,-1.1) {\dots};
    \draw[->, decorate, thick, decoration={snake, amplitude=.4mm, segment length=2mm}] (bob2) -- (dots);
 
    \fill[pattern=north east lines, pattern color = magenta!60] (5.5,-0.6) rectangle ++(0.15,1.2);
 
    \node[draw=red!80!black, fill=red!5, circle, minimum size=1.2cm] (bobn) at (6.5,0) {Bob$^{(N)}$};
    \node[] (bobn_input) at (5.8, -1.1) {$Y^{(N)}$};
    \node[] (bobn_output) at (7.2, -1.1) {$B^{(N)}$};
    \draw[->, thick] (bobn_input) -- (bobn);
    \draw[->, thick] (bobn) -- (bobn_output);
    \draw[->, decorate, thick, decoration={snake, amplitude=.4mm, segment length=2mm}] (dots) -- (bobn);
 
\end{tikzpicture}
\caption{
    \small \justifying
    The sequential CHSH scenario considered in this work. All random variables $X,A,Y^{(k)},B^{(k)}$, $k=1,\dots,N$, are binary. A state $\rho_{AB^{(1)}}$ is shared between Alice and Bob$^{(1)}$; after recording his outcome, each Bob passes the post-measurement quantum state, but no classical data, to the next observer in the chain.
}
\label{fig:scenario}
\end{figure*}
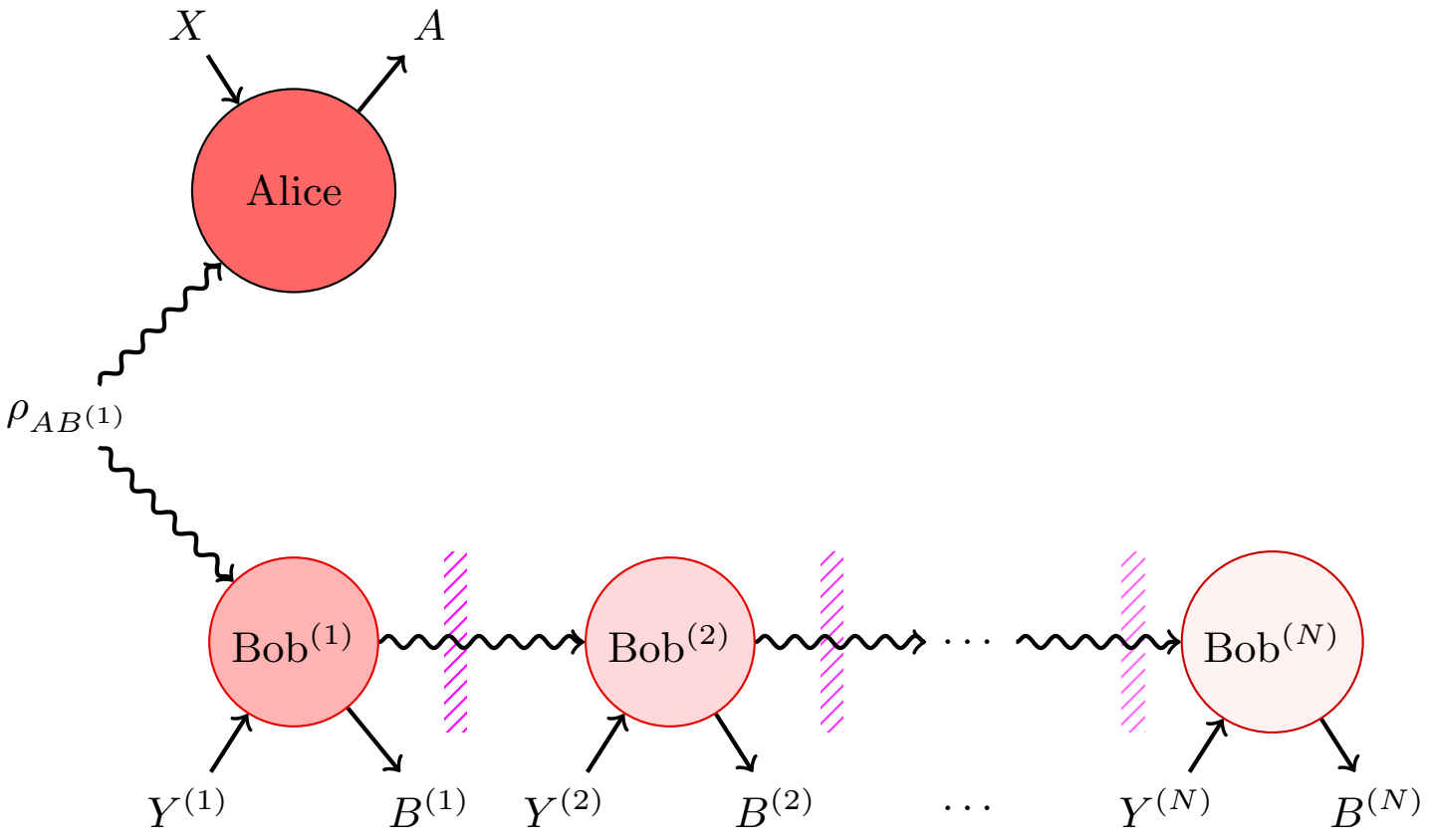

We now ask whether the nonlocality of a single bipartite CV state can be shared by an arbitrarily long chain of independent observers. Alice keeps the first mode throughout, while the second mode is passed sequentially through Bob$^{(1)}$, Bob$^{(2)}$, \ldots, Bob$^{(N)}$, each of whom measures it and forwards the post-measurement mode to the next observer (Fig.~\ref{fig:scenario}); no classical information about earlier settings or outcomes is passed forward, only the quantum state itself, and every Bob knows his position in the sequence. We consider two ways of implementing Bob's measurements: genuinely unsharp measurements realized through the L\"uders instrument (Sec.~\ref{sec:unbounded_unsharp}), and sharp projective measurements applied only with some probability, with a fixed outcome announced otherwise (Sec.~\ref{sec:ppm}). Both protocols reduce, thanks to the pseudospin algebra of Eq.~\eqref{eq:pseudospin_algebra}, to the same qubit-like calculation that underlies sequential sharing for finite-dimensional systems; what changes from state to state is only the pair $(\kappa_\rho,m_\rho)$ of Sec.~\ref{subsec:cv_states}.
 
\subsection{Sharing through unsharp measurements}
\label{sec:unbounded_unsharp}
 
Since $S_{\boldsymbol n}^2=\mathbb I$ and $S_{\boldsymbol n}S_{\boldsymbol m}=(\boldsymbol n\cdot\boldsymbol m)\mathbb I+iS_{\boldsymbol n\times\boldsymbol m}$ for any pseudospin directions, exactly as for Pauli observables, the entire sequential-measurement analysis can be carried out at the level of the pseudospin correlation matrix of Sec.~\ref{subsec:correlation_matrix}. Let $\rho_{AB}^{(1)}$ be the state initially shared by Alice and Bob$^{(1)}$, with correlation matrix $T^{(1)}$, largest eigenvalues $u_1\geq u_2>0$ of $T^{(1)}T^{(1)\mathsf T}$, and singular directions $\boldsymbol c_1,\boldsymbol c_2$ (left) and $\boldsymbol d_1,\boldsymbol d_2$ (right) as in Eq.~\eqref{eq:right_singular_vectors}. Alice fixes two projective measurements built from the dominant singular directions,
\begin{align}
A_0&=\cos\varphi\,S_{\boldsymbol c_1}+\sin\varphi\,S_{\boldsymbol c_2}, \nonumber
\\
A_1&=\cos\varphi\,S_{\boldsymbol c_1}-\sin\varphi\,S_{\boldsymbol c_2},
\label{eq:alice_unbounded_measurements}
\end{align}
with $0<\varphi\leq\pi/4$, so that $A_0^2=A_1^2=\mathbb I$. Every Bob$^{(k)}$ performs one sharp pseudospin measurement along $\boldsymbol d_1$ and one unsharp measurement along $\boldsymbol d_2$, with POVM effects $E_{b|0}^{(k)}=\tfrac12[\mathbb I+(-1)^bS_{\boldsymbol d_1}]$ and $E_{b|1}^{(k)}=\tfrac12[\mathbb I+(-1)^b\eta_kS_{\boldsymbol d_2}]$, $0<\eta_k\leq1$ being the sharpness of Bob$^{(k)}$'s second measurement, so that $B_0^{(k)}=S_{\boldsymbol d_1}$ and $B_1^{(k)}=\eta_kS_{\boldsymbol d_2}$. The post-measurement state is generated by the L\"uders instrument, $\rho\mapsto\sqrt{E_{b|y}^{(k)}}\,\rho\,\sqrt{E_{b|y}^{(k)}}$, which is the canonical, minimally disturbing realization of the chosen POVM: as we show in Appendix~\ref{app:luders_optimality}, any other instrument realizing the same POVM can be written as a L\"uders update followed by an additional, outcome-dependent channel. Theorem~\ref{thm:unbounded_cv_unsharp} below is established for this explicit realization; we do not claim it is optimal, for the sequential-CHSH figure of merit specifically, among all conceivable instruments compatible with the same POVM. Averaging over Bob$^{(k)}$'s uniformly chosen setting and outcome, the state handed to Bob$^{(k+1)}$ is, with $\Delta_k=\sqrt{1-\eta_k^2}$,
\begin{align}
\rho_{AB}^{(k+1)}
&=
\frac{2+\Delta_k}{4}\rho_{AB}^{(k)}
+
\frac{1}{4}
\left(\mathbb I\otimes S_{\boldsymbol d_1}\right)
\rho_{AB}^{(k)}
\left(\mathbb I\otimes S_{\boldsymbol d_1}\right) \nonumber\\
&+
\frac{1-\Delta_k}{4}
\left(\mathbb I\otimes S_{\boldsymbol d_2}\right)
\rho_{AB}^{(k)}
\left(\mathbb I\otimes S_{\boldsymbol d_2}\right),
\label{eq:sequential_state_reduced}
\end{align}
which makes the anisotropic disturbance produced by the two measurements explicit: the sharply measured direction is dephased with equal weight $1/4$ on either outcome, while the unsharply measured direction retains a larger diagonal weight, controlled by $\eta_k$, precisely because it was measured more gently.
 
\begin{proposition}
\label{prop:sequential_chsh_pseudospin}
For the initial state $\rho_{AB}^{(1)}$ and the measurement strategy of Eqs.~\eqref{eq:alice_unbounded_measurements}--\eqref{eq:sequential_state_reduced}, the CHSH value obtained by Alice and Bob$^{(k)}$ is
\begin{align}
\mathcal I_k
=
2^{2-k}
\Bigg[ 
&\sqrt{u_1}\cos\varphi
\prod_{j=1}^{k-1}
\left(1+\sqrt{1-\eta_j^2}\right)
\nonumber\\
&+
\eta_k\sqrt{u_2}\sin\varphi
\Bigg],
\label{eq:general_sequential_chsh}
\end{align}
where the empty product at $k=1$ equals unity.
\end{proposition}
 
Appendix~\ref{app:unsharp_derivation} derives this result by tracking the two correlations $X_k=\operatorname{Tr}[\rho_{AB}^{(k)}(S_{\boldsymbol c_1}\otimes S_{\boldsymbol d_1})]$ and $Y_k=\operatorname{Tr}[\rho_{AB}^{(k)}(S_{\boldsymbol c_2}\otimes S_{\boldsymbol d_2})]$ through the recurrence generated by Eq.~\eqref{eq:sequential_state_reduced}: the direction measured sharply by every Bob decays by a factor $[1+\sqrt{1-\eta_j^2}]/2$ at each step, while the direction probed only weakly decays by exactly one half at every step regardless of $\eta_j$, and Eq.~\eqref{eq:general_sequential_chsh} follows from iterating these two simple recursions and substituting into the CHSH expression. For the CV states of Sec.~\ref{subsec:cv_states}, where $u_1=1$ and $u_2=\kappa_\rho^2$, this becomes
\begin{align}
\mathcal I_k
=
2^{2-k}
\Bigg[
&\cos\varphi
\prod_{j=1}^{k-1}
\left(1+\sqrt{1-\eta_j^2}\right) \nonumber\\
&+ |\kappa_\rho|\,\eta_k\sin\varphi
\Bigg],
\label{eq:cv_sequential_chsh}
\end{align}
and Bob$^{(k)}$ violates CHSH, $\mathcal I_k>2$, precisely when
\begin{equation}
\eta_k
>
\frac{
2^{k-1}
-
\cos\varphi
\prod_{j=1}^{k-1}
\left(1+\sqrt{1-\eta_j^2}\right)
}{
|\kappa_\rho|\sin\varphi
}.
\label{eq:eta_violation_condition}
\end{equation}
 
The central result of this section is that this threshold can always be met, for any prescribed finite chain length, however small $|\kappa_\rho|$ is, as long as it is nonzero. The construction fixes a safety margin $\delta>0$ and sets each sharpness parameter just above the threshold of Eq.~\eqref{eq:eta_violation_condition},
\begin{align}
\eta_k(\varphi)
&=
(1+\delta)\,
\frac{2^{k-1}-\cos\varphi\,R_k(\varphi)}{\sqrt{u_2}\,\sin\varphi},
\nonumber\\
R_k(\varphi)
&=
\prod_{j=1}^{k-1}
\left(1+\sqrt{1-\eta_j^2(\varphi)}\right),
\label{eq:eta_recursion}
\end{align}
with $R_1=1$, whenever all earlier terms are finite and lie in $(0,1)$, and $\eta_k=+\infty$ otherwise. In particular $\eta_1(\varphi)=(1+\delta)(1-\cos\varphi)/(\sqrt{u_2}\sin\varphi)$. The construction rests on two properties of this sequence.
 
\begin{lemma}
\label{lem:eta_monotonic}
For $u_2>0$, $\delta>0$, $0<\varphi\leq\pi/4$, the sequence $\eta_k(\varphi)$ above is positive and nondecreasing, and strictly increasing wherever it stays finite.
\end{lemma}
Appendix~\ref{app:proof_eta_monotonic} establishes this monotonicity.
 
\begin{lemma}
\label{lem:eta_small_angle}
For $u_2>0$, $\delta>0$, and every finite $N$, there is $\varphi_N\in(0,\pi/4]$ such that $0<\eta_1(\varphi)<\cdots<\eta_N(\varphi)<1$ for all $\varphi\in(0,\varphi_N)$; moreover $\lim_{\varphi\to0^+}\eta_k(\varphi)=0$ for every fixed $k$.
\end{lemma}
 
We prove this second lemma in Appendix~\ref{app:proof_eta_small_angle}. Granting both, the central theorem of this section follows immediately.

\begin{theorem}\label{thm:unbounded_cv_unsharp}
Let $\rho^{(1)}_{AB}$ be a bipartite CV state whose pseudospin correlation matrix satisfies $u_1=1$ and $u_2>0$. For every finite $N\in\mathbb{N}$, there exist an angle $\varphi_N>0$ and sharpness parameters
\[
0<\eta_1<\eta_2<\cdots<\eta_N<1
\]
such that  $N$ sequential observers all violate the CHSH inequality.
\end{theorem}
The argument, which combines Proposition~\ref{prop:sequential_chsh_pseudospin} with Lemmas~\ref{lem:eta_monotonic} and~\ref{lem:eta_small_angle}, is given in the paragraph below.
 
The theorem establishes arbitrarily long sharing in the sense of arbitrarily large finite target length. It does not provide a single measurement sequence that produces infinitely many violations simultaneously. Lemma~\ref{lem:eta_small_angle} guarantees an angle $\varphi_N$ for which the first $N$ terms of the sequence are finite and below unity, and Lemma~\ref{lem:eta_monotonic} then shows they are strictly increasing, so they define valid sharpness parameters; by construction each lies strictly above the threshold of Eq.~\eqref{eq:eta_violation_condition}, giving $\mathcal I_k>2$ for $k=1,\ldots,N$, which proves Theorem~\ref{thm:unbounded_cv_unsharp}. Physically, $\varphi\to0$ makes Alice's two measurements nearly commuting, so that little disturbance is transmitted to Bob's side by her choice of setting, while shrinking $\eta_j$ makes each early Bob extract correspondingly little information, preserving enough correlation for the later Bobs in the chain. It is worth stressing what ``unbounded'' means here: for every finite $N$ one can find a strategy allowing the  $N$ Bobs to violate CHSH, but this does not produce a single, universal strategy giving infinitely many violations at once, and the required violations shrink toward the local bound as $N$ grows, so they become correspondingly more fragile to experimental imperfections. Since every state introduced in Sec.~\ref{subsec:cv_states} has $u_1=1$ and $u_2=\kappa_\rho^2>0$ for all nontrivial values of its parameters, Theorem~\ref{thm:unbounded_cv_unsharp} applies to all four of them immediately, as we make explicit in Sec.~\ref{sec:state_specific_results}.

The assumption $u_1=1$ cannot be dropped. Every factor of the product in Eq.~\eqref{eq:general_sequential_chsh} is at most $2$, and $\eta_N\leq1$, so the value obtained by Bob$^{(N)}$ obeys
\begin{align}
\mathcal I_N
&\leq
2\sqrt{u_1}\cos\varphi+2^{2-N}\sqrt{u_2}\sin\varphi
\nonumber\\
&\leq
2\sqrt{u_1+4^{1-N}u_2},
\label{eq:depth_bound_chsh}
\end{align}
where the second step maximizes over Alice's angle. A violation by Bob$^{(N)}$ therefore requires $u_1+4^{1-N}u_2>1$, and for a state with $u_1<1$ the chain length of the unsharp construction is limited to
\begin{align}
N
<
1+\frac12\log_2\frac{u_2}{1-u_1},
\label{eq:depth_bound}
\end{align}
whatever the angle and sharpness parameters. Unbounded sharing thus requires a perfectly correlated pseudospin direction, which all four pure resources of Sec.~\ref{subsec:cv_states} possess.  Noise  degrades the parity correlation, and Sec.~\ref{sec:loss} quantifies the consequence for photon loss.
 
\begin{figure}[t]
\centering
\includegraphics[width=\linewidth]{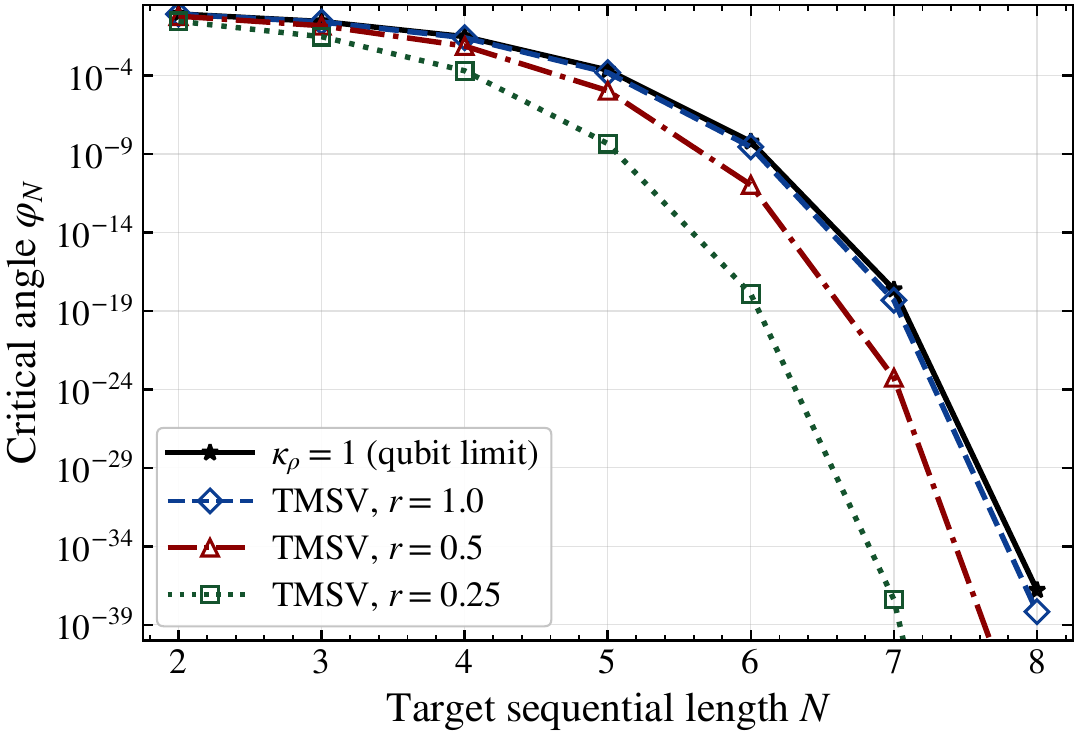}
\caption{
    \small \justifying
    Critical angle $\varphi_N$ below which the constructive unsharp sequence of Sec.~\ref{sec:unbounded_unsharp} (margin $\delta=10^{-2}$ in Eq.~\eqref{eq:eta_recursion}) supports $N$ sequential CHSH violations, computed at arbitrary precision to resolve its double-exponential collapse. The qubit case $\kappa_\rho=1$ (black) reproduces the fragility of Ref.~\cite{BrownColbeck2020}; weaker transverse correlation $\kappa_\rho<1$, reached here by the TMSV at finite squeezing $r$, pushes the entire curve down by the state-dependent factor described in Remark~\ref{rem:qubit_unsharp}, without changing its double-exponential character.
}
\label{fig:unsharp_growth}
\end{figure}

\begin{remark}[Relation to the qubit unsharp protocol]\label{rem:qubit_unsharp}
With $u_1=1$, the recursion defining $\eta_k(\varphi)$ in Eq.~\eqref{eq:eta_recursion} is, term for term, the general two-qubit sharpness recursion established by Brown and Colbeck~\cite{BrownColbeck2020} for an arbitrary pure entangled qubit pair, with their second singular value of the correlation matrix (the concurrence, for a pure qubit pair) replaced by $|\kappa_\rho|$; the maximally entangled qubit pair of their title corresponds to $\kappa_\rho=1$. Theorem~\ref{thm:unbounded_cv_unsharp} is therefore the CV counterpart of their result, and its proof follows the same steps. Consequently, the fragility they uncover numerically, that the admissible angle $\varphi_N$ must shrink double-exponentially fast in $N$ for a maximally entangled qubit pair, is inherited here unchanged in kind, and is not itself a new feature of the CV setting.
What is state-dependent is the overall scale at which this fragility sets in: for all four resources at finite parameter values, $|\kappa_\rho|<1$, introducing an additional multiplicative suppression on top of the double-exponential scaling (see Sec.~\ref{sec:state_specific_results} and Fig.~\ref{fig:unsharp_growth}).
\end{remark}

Thus, the unsharp protocol should not be interpreted as providing a new mechanism for unbounded sequential sharing at the level of measurement theory. Its significance here is instead that the mechanism survives in a CV setting and allows the state-dependent structure of genuinely infinite-dimensional resources to be studied within a common analytical framework.
 
\subsection{Sharing through probabilistic projective measurements}
\label{sec:ppm}
 
The unsharp protocol assumes access to genuine weak-measurement apparatus, in which the disturbance strength is built into the POVM itself. The probabilistic-projective protocol provides a useful contrast because it separates the effect of the measurement statistics from the effect of the measurement instrument. Although the resulting POVM can mimic an unsharp observable at the level of single-round statistics, its state-update map is different. This distinction becomes important for CV resources because the resulting sequential correlations depend explicitly on the local pseudospin polarization.
 
As before, Alice keeps one mode of $\rho_{AB}^{(1)}$ while Bob$^{(1)},\text{Bob}^{(2)},\ldots$ access the other sequentially, with uniformly and independently chosen settings. For two orthogonal pseudospin directions $\boldsymbol d_1\perp\boldsymbol d_2$, satisfying $S_{\boldsymbol d_i}^2=\mathbb I$ and $\{S_{\boldsymbol d_1},S_{\boldsymbol d_2}\}=0$, Bob$^{(k)}$ measures $S_{\boldsymbol d_1}$ projectively for input $y=0$. For input $y=1$ he instead consults a biased local coin: with probability $\gamma_k\in[0,1]$ he measures $S_{\boldsymbol d_2}$ projectively, and with probability $1-\gamma_k$ he leaves the state untouched and announces outcome $+1$. This instrument has Kraus operators $K_{\pm,1}^{(k)}=\sqrt{\gamma_k}\,P_{\pm|\boldsymbol d_2}$ and $K_{+,0}^{(k)}=\sqrt{1-\gamma_k}\,\mathbb I$, where $P_{\pm|\boldsymbol d_2}=\tfrac12(\mathbb I\pm S_{\boldsymbol d_2})$, and it realizes the POVM $E_{+|1}^{(k)}=\gamma_kP_{+|\boldsymbol d_2}+(1-\gamma_k)\mathbb I$, $E_{-|1}^{(k)}=\gamma_kP_{-|\boldsymbol d_2}$, with expectation operator $B_1^{(k)}=\gamma_kS_{\boldsymbol d_2}+(1-\gamma_k)\mathbb I$ (and $B_0^{(k)}=S_{\boldsymbol d_1}$ as before). The parameter $\gamma_k$ should not be confused with the sharpness $\eta_k$ of Sec.~\ref{sec:unbounded_unsharp}: here every quantum measurement that is actually performed is sharp, and $\gamma_k$ only sets the classical odds of performing it.
 
Averaging uniformly over Bob$^{(k)}$'s input and summing over outcomes gives (Appendix~\ref{app:ppm_state_derivation})
\begin{align}
\rho_{AB}^{(k+1)}
&=
\frac{3-\gamma_k}{4}\rho_{AB}^{(k)}
+
\frac{1}{4}
\left(\mathbb I\otimes S_{\boldsymbol d_1}\right)
\rho_{AB}^{(k)}
\left(\mathbb I\otimes S_{\boldsymbol d_1}\right) \nonumber\\
&+
\frac{\gamma_k}{4}
\left(\mathbb I\otimes S_{\boldsymbol d_2}\right)
\rho_{AB}^{(k)}
\left(\mathbb I\otimes S_{\boldsymbol d_2}\right),
\label{eq:ppm_state_recurrence}
\end{align}
so that the identity branch of the instrument, chosen with probability $1-\gamma_k$, leaves a sizable fraction of the original state untouched: this is the mechanism that keeps correlations available for later observers. Alice again uses Eq.~\eqref{eq:alice_unbounded_measurements}, now written as $A_0=\cos\varphi\,S_{\boldsymbol c_1}+\sin\varphi\,S_{\boldsymbol c_2}$, $A_1=\cos\varphi\,S_{\boldsymbol c_1}-\sin\varphi\,S_{\boldsymbol c_2}$ with $\boldsymbol c_1\perp\boldsymbol c_2$, and we define the three correlations that enter the PPM value,
\begin{align}
\kappa&=\operatorname{Tr}\!\left[\rho_{AB}^{(1)}\left(S_{\boldsymbol c_1}\otimes S_{\boldsymbol d_1}\right)\right],
\nonumber \\
\tau&=\operatorname{Tr}\!\left[\rho_{AB}^{(1)}\left(S_{\boldsymbol c_2}\otimes S_{\boldsymbol d_2}\right)\right],
\nonumber\\
m&=\operatorname{Tr}\!\left[\rho_{AB}^{(1)}\left(S_{\boldsymbol c_2}\otimes\mathbb I\right)\right],
\label{eq:ppm_correlations}
\end{align}
$|\kappa|,|\tau|$ being pseudospin correlation coefficients and $m$ Alice's local pseudospin polarization. Unlike the unsharp protocol, the identity branch of the PPM instrument makes $m$ appear explicitly in the sequential CHSH value.
 
\begin{proposition}
\label{prop:ppm_general_chsh}
For the measurement strategy above, the CHSH value between Alice and Bob$^{(k)}$ is
\begin{align}
\mathcal I_k^{\mathrm{PPM}}
=
2\Bigg[
&\kappa\cos\varphi
\prod_{j=1}^{k-1}
\left(1-\frac{\gamma_j}{2}\right)
+
m\sin\varphi \nonumber\\
&+
\frac{\gamma_k}{2^{k-1}}
\sin\varphi
\left(\tau-2^{k-1}m\right)
\Bigg].
\label{eq:ppm_general_chsh_value}
\end{align}
\end{proposition}
 
Appendix~\ref{app:ppm_chsh_derivation} derives this value by again tracking three correlations under Eq.~\eqref{eq:ppm_state_recurrence}: the sharply measured direction $X_k$ shrinks by a factor $(1-\gamma_k/2)$ at each step, the probabilistically measured direction $Y_k$ shrinks by exactly one half regardless of $\gamma_k$, and Alice's local marginal $M_k$ does not shrink at all, precisely because the identity branch of Bob's instrument never touches Alice's mode. The three terms of Eq.~\eqref{eq:ppm_general_chsh_value} accordingly have distinct origins: decay of the $B_0$ correlation, the deterministic $+1$ outcome of the identity branch, and the genuinely projective contribution from Bob$^{(k)}$'s $y=1$ setting.
 
A particularly transparent case is a state for which $\tau=1$ and $\kappa^2+m^2=1$, so that, after a suitable local sign choice, $\kappa=\cos\varphi$, $m=\sin\varphi$ for some $0<\varphi<\pi/2$: this is the pseudospin analogue of a two-qubit pure state written in Schmidt form, $\cos\theta\ket{00}+\sin\theta\ket{11}$ with $\kappa=\sin2\theta$ and $m=\cos2\theta$, and we refer to it as the \emph{pseudospin-Schmidt family}. For such partially entangled qubit states the construction below is that of Sasmal {\it et al.}~\cite{SasmalKanjilalPan2024}; here it is formulated for CV states through their pseudospin correlations. Matching Alice's angle to the state in this way turns Eq.~\eqref{eq:ppm_general_chsh_value} into
\begin{align}
\mathcal I_k^{\mathrm{PPM}}
=
2\Bigg[
&\cos^2\varphi
\prod_{j=1}^{k-1}
\left(1-\frac{\gamma_j}{2}\right)
+
\sin^2\varphi \nonumber\\
&+
\frac{\gamma_k}{2^{k-1}}
\sin\varphi
\left(1-2^{k-1}\sin\varphi\right)
\Bigg],
\label{eq:ppm_matched_chsh}
\end{align}
so that $\mathcal I_1^{\mathrm{PPM}}=2[1+\gamma_1\sin\varphi(1-\sin\varphi)]>2$ for every $\gamma_1>0$: the very first Bob always violates CHSH in this family. For $k\geq2$, $\mathcal I_k^{\mathrm{PPM}}>2$ whenever $\gamma_k>L_k(\varphi;\gamma_1,\ldots,\gamma_{k-1})$, with
\begin{equation}
L_k
=
\frac{
2^{k-1}\cos^2\varphi
\left[1-\prod_{j=1}^{k-1}\left(1-\gamma_j/2\right)\right]
}{
\sin\varphi\left(1-2^{k-1}\sin\varphi\right)
},
\label{eq:ppm_threshold}
\end{equation}
whose denominator stays positive, for a target sequence of $N$ Bobs, once $0<\varphi<\sin^{-1}(2^{1-N})$.
 
Setting $|m|=\sin\varphi$, define $\gamma_k=(1+\epsilon)L_k(\varphi;\gamma_1,\ldots,\gamma_{k-1})$ recursively whenever all earlier terms are physical, and $+\infty$ otherwise, for a fixed margin $\epsilon>0$. This sequence again has two properties analogous to Lemmas~\ref{lem:eta_monotonic} and~\ref{lem:eta_small_angle}.
 
\begin{lemma}
\label{lem:ppm_monotonic}
For a target length $N$ and $0<\varphi<\sin^{-1}(2^{1-N})$, the sequence $\gamma_k$ above is, wherever finite, positive and strictly increasing, with $\gamma_k>2\gamma_{k-1}$ for $k\geq3$.
\end{lemma}
Its proof appears in Appendix~\ref{app:ppm_monotonicity}.
 
\begin{lemma}
\label{lem:ppm_small_gamma}
For fixed $N$ and $\varphi$ as above, each finite $\gamma_k$, $k\le N$, is a polynomial in $\gamma_1$ with no constant term, so $\lim_{\gamma_1\to0^+}\gamma_k=0$ for every fixed $k$.
\end{lemma}
 
A short induction in Appendix~\ref{app:ppm_small_gamma} establishes this property. Before turning this sequence into a theorem, we note that a single violation at step $N$ already restricts the two quantities that enter Eq.~\eqref{eq:ppm_general_chsh_value}, for every state, every angle of Alice and every choice of the probabilities $\gamma_k$.

\begin{proposition}
\label{prop:ppm_necessary}
For any state and any orthogonal pseudospin directions in Eq.~\eqref{eq:ppm_correlations}, if $\mathcal I_N^{\mathrm{PPM}}>2$ for some $N\geq1$, some angle $\varphi$ and some $\gamma_1,\ldots,\gamma_N\in[0,1]$, then
\begin{align}
|m|&<2^{1-N},
\label{eq:ppm_necessary_m}\\
|\kappa|&>\sqrt{1-4^{1-N}}.
\label{eq:ppm_necessary_kappa}
\end{align}
\end{proposition}
The proof, given in Appendix~\ref{app:ppm_necessary}, rests on two facts. The polarization and the transverse correlation of any state obey $\kappa^2+m^2\leq1$, because the operators $S_{\boldsymbol c_1}\otimes S_{\boldsymbol d_1}$ and $S_{\boldsymbol c_2}\otimes\mathbb I$ anticommute. In Eq.~\eqref{eq:ppm_general_chsh_value}, the factor multiplying $\sin\varphi$ is a weighted average of $m$ and $2^{1-N}\tau$, so it never exceeds the larger of $|m|$ and $2^{1-N}$ in magnitude. If $|m|\geq2^{1-N}$, the CHSH value at step $N$ is therefore bounded by $2\sqrt{\kappa^2+m^2}\leq2$, and no choice of $\varphi$ or of the $\gamma_k$ can produce a violation. For the pseudospin-Schmidt family the converse also holds, which is the content of the following theorem.

\begin{theorem}
\label{thm:ppm_unbounded_cv}
Let $\rho_{AB}^{(1)}$ be a bipartite CV state possessing orthogonal pseudospin directions with $\langle S_{\boldsymbol c_2}\otimes S_{\boldsymbol d_2}\rangle=1$ and $\langle S_{\boldsymbol c_1}\otimes S_{\boldsymbol d_1}\rangle=\sqrt{1-m^2}$, where $m=\langle S_{\boldsymbol c_2}\otimes\mathbb I\rangle$, $0<|m|<1$. 
For any prescribed $N\geq2$, there exist an angle $\varphi$ for Alice's measurements of Eq.~\eqref{eq:alice_unbounded_measurements} and a sequence $0<\gamma_1<\gamma_2<\cdots<\gamma_N<1$ such that $\mathcal I_k^{\mathrm{PPM}}>2$ for $k=1,\ldots,N$ if and only if

\begin{equation}
0<|m|<2^{1-N}.
\label{eq:ppm_theorem_m_condition}
\end{equation}
\end{theorem}
\begin{proof}
We prove the two directions separately.

\emph{Necessity.} Suppose that $|m|\geq2^{1-N}$. Proposition~\ref{prop:ppm_necessary} then shows that $\mathcal I_N^{\mathrm{PPM}}\leq2$ for every angle of Alice and every choice of $\gamma_1,\ldots,\gamma_N$, so Bob$^{(N)}$ cannot violate the CHSH inequality and no sequence of $N$ violations exists. A sequence of $N$ violations therefore requires $|m|<2^{1-N}$, and $m\neq0$ holds by assumption.

\emph{Sufficiency.} Suppose that $0<|m|<2^{1-N}$, and choose Alice's angle with $\sin\varphi=|m|$, so that $0<\varphi<\sin^{-1}(2^{1-N})$. With this choice, Proposition~\ref{prop:ppm_general_chsh} gives the CHSH values of Eq.~\eqref{eq:ppm_matched_chsh}. Bob$^{(k)}$ violates the CHSH inequality whenever $\gamma_k>L_k$, with $L_k$ given in Eq.~\eqref{eq:ppm_threshold}. The sequence $\gamma_k=(1+\epsilon)L_k$ meets each of these thresholds by construction, so it only remains to check that its first $N$ terms are valid probabilities. By Lemma~\ref{lem:ppm_small_gamma}, all $N$ terms can be made smaller than unity at the same time by choosing $\gamma_1$ close enough to zero. By Lemma~\ref{lem:ppm_monotonic}, they are then strictly increasing. Hence $0<\gamma_1<\cdots<\gamma_N<1$ are valid local probabilities, and $\mathcal I_k^{\mathrm{PPM}}>2$ for $k=1,\ldots,N$.

The two directions together show that $N$ sequential violations exist if and only if $0<|m|<2^{1-N}$. This completes the proof.
\end{proof}

For this family the transverse correlation is fixed by the polarization, $C_{\mathrm{ps}}=|\kappa|=\sqrt{1-m^2}$, so the condition of Theorem~\ref{thm:ppm_unbounded_cv} can equivalently be written as $C_{\mathrm{ps}}>\sqrt{1-4^{1-N}}$, which is Eq.~\eqref{eq:ppm_necessary_kappa} for this family.

In contrast to the unsharp protocol of Theorem~\ref{thm:unbounded_cv_unsharp}, PPM sharing is therefore not free for an arbitrarily weak transverse correlation at fixed $N$: the required correlation approaches unity as the target chain length grows, precisely because Bob's identity branch, which is what keeps the resource available for later observers, contributes to the CHSH value only through the local marginal $m$, and $m$ must itself stay small enough for the denominator of Eq.~\eqref{eq:ppm_threshold} to remain positive up to step $N$. The transverse correlation and the local polarization are thus constrained from opposite sides, and both constraints tighten exponentially with the chain length.
 
\section{Sequential nonlocality of Gaussian and non-Gaussian resources}
\label{sec:state_specific_results}
 
We now apply the general framework of Sec.~\ref{s3} to the four CV states of Sec.~\ref{subsec:cv_states} and Table~\ref{tab:state_summary}. Because every state satisfies $u_1=1$, $u_2=\kappa_\rho^2>0$ for all nontrivial values of its physical parameter, Theorem~\ref{thm:unbounded_cv_unsharp} applies immediately to all four: under the L\"uders-unsharp protocol, an arbitrarily large finite number of sequential Bobs can share CHSH nonlocality with Alice, using any of the four resources, for any nonzero squeezing, photon subtraction, or coherent amplitude.
Explicitly, after suitable local sign relabelings, choosing $\boldsymbol c_1,\boldsymbol d_1$ along the transverse $x$ axis and $\boldsymbol c_2,\boldsymbol d_2$ along the longitudinal $z$ axis gives $\kappa=\kappa_\rho$, $\tau=1$, and $|m|=m_\rho$ in Eq.~\eqref{eq:ppm_general_chsh_value}, so that the state-specific unsharp and PPM CHSH values follow directly from Eqs.~\eqref{eq:cv_sequential_chsh} and~\eqref{eq:ppm_general_chsh_value} once $\kappa_\rho,m_\rho$ from Table~\ref{tab:state_summary} are substituted in. This is what we work out below, together with the more state-dependent behavior of the PPM protocol, whose reach depends jointly on $\kappa_\rho$ and $m_\rho$ and is summarized in Table~\ref{tab:ppm_condition}.
 
\subsection{Two-mode squeezed vacuum}
\label{subsec:state_specific_tmsv}
 
\begin{figure}[t]
\centering
\includegraphics[width=1\linewidth]{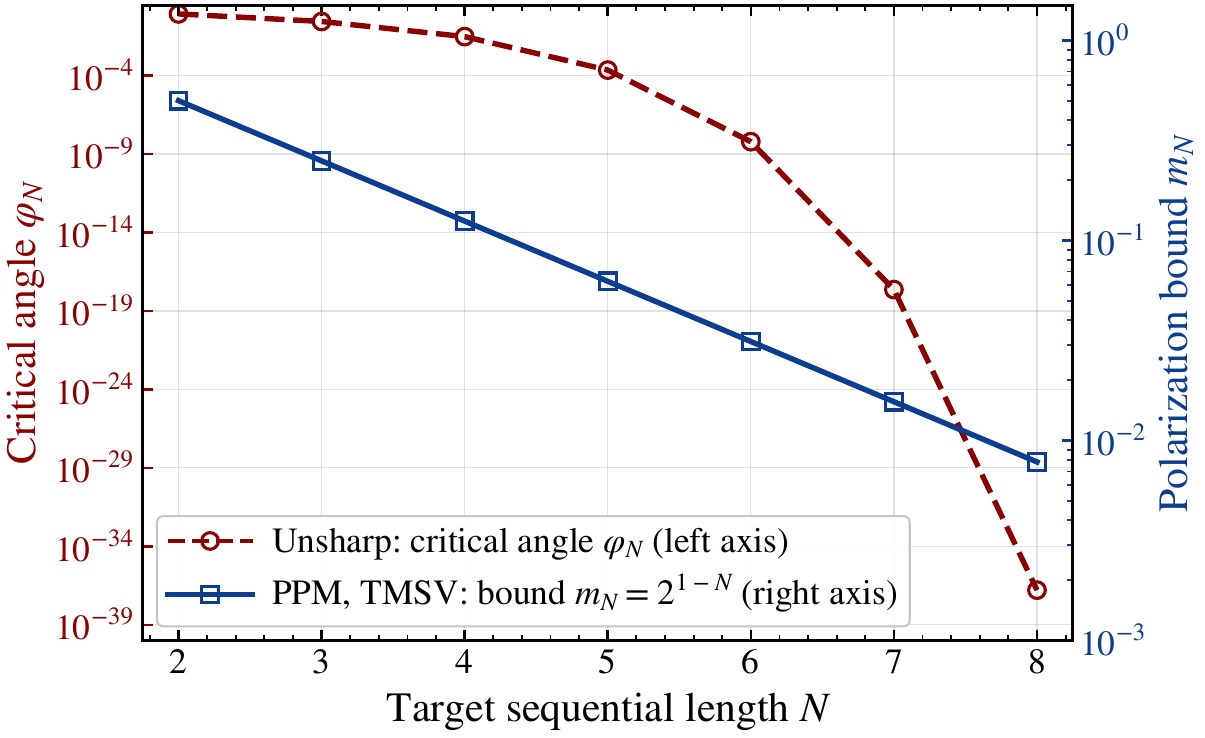}
\caption{
    \small \justifying
    Admissible window of the parameter that limits each protocol, as a function of the target number $N$ of sequential CHSH violations. The two curves show different quantities and are therefore drawn on separate logarithmic axes. The red dashed curve with circles (left axis) is the critical angle $\varphi_N$ of Alice's measurements in the unsharp protocol, for the qubit case $\kappa_\rho=1$ of Fig.~\ref{fig:unsharp_growth}. The blue solid curve with squares (right axis) is the largest local polarization allowed for PPM applied to the TMSV pseudospin-Schmidt family, $m_N=2^{1-N}$ from Eq.~\eqref{eq:ppm_theorem_m_condition}. Only their scaling with $N$ is compared, and the crossing of the two curves has no meaning. The PPM window is a straight line and halves with every additional Bob, shrinking by a factor $2^{6}=64$, less than two orders of magnitude, between $N=2$ and $N=8$. The unsharp window collapses double-exponentially and falls by roughly $37$ orders of magnitude over the same range. This is the numerical content of the exponential-versus-double-exponential contrast discussed in Corollary~\ref{cor:tmsv_ppm_reduction}.
}
\label{fig:ppm_vs_unsharp_decay}
\end{figure}

The TMSV satisfies $\kappa_\zeta^2+m_\zeta^2=1$ exactly [Eq.~\eqref{eq:tmsv_effective_bloch_identity}], and so belongs exactly to the pseudospin-Schmidt family of Sec.~\ref{sec:ppm}. Under the unsharp protocol, Eq.~\eqref{eq:cv_sequential_chsh} becomes
\begin{align}
\mathcal I_{k,\zeta}^{\mathrm{L}}
=
2^{2-k}
\Bigg[
&\cos\varphi
\prod_{j=1}^{k-1}
\left(1+\sqrt{1-\eta_j^2}\right) \nonumber\\
&+
\eta_k\tanh(2r)\sin\varphi
\Bigg],
\label{eq:tmsv_luders_chsh}
\end{align}
and since $\tanh(2r)>0$ for every $r>0$, Theorem~\ref{thm:unbounded_cv_unsharp} guarantees an arbitrarily large finite number of sequential violations for every entangled TMSV, though the required $\varphi$ and $\eta_j$ become more demanding as $r\to0$, when the transverse correlation shrinks.
Under the PPM protocol, substituting Eq.~\eqref{eq:tmsv_kappa} and Eq.~\eqref{eq:tmsv_m} into Eq.~\eqref{eq:ppm_general_chsh_value} gives 
\begin{align}
\mathcal I_{k,\zeta}^{\mathrm{PPM}}
=
2\Bigg[
&\tanh(2r)\cos\varphi\prod_{j<k}(1-\gamma_j/2) \nonumber\\
&+\operatorname{sech}(2r)\sin\varphi \nonumber\\
&+2^{1-k}\gamma_k\sin\varphi(1-2^{k-1}\operatorname{sech}(2r))\Bigg], 
\end{align}
and the matched choice $\cos\varphi=\tanh(2r)$, $\sin\varphi=\operatorname{sech}(2r)$, allowed precisely because $\tanh^2(2r)+\operatorname{sech}^2(2r)=1$, simplifies this to
\begin{align}
\mathcal I_{k,\zeta}^{\mathrm{PPM}}
=
2\Bigg[
&\tanh^2(2r)
\prod_{j=1}^{k-1}
\left(1-\frac{\gamma_j}{2}\right)
+
\operatorname{sech}^2(2r) \nonumber\\
&+
\frac{\gamma_k}{2^{k-1}}
\operatorname{sech}(2r)
\left(1-2^{k-1}\operatorname{sech}(2r)\right)
\Bigg].
\label{eq:tmsv_ppm_matched}
\end{align}
By Theorem~\ref{thm:ppm_unbounded_cv}, a sequence of $N$ PPM violations exists if and only if $\operatorname{sech}(2r)<2^{1-N}$, that is,
\begin{equation}
r>r_N^{\mathrm{PPM}}\equiv\frac12\operatorname{arcosh}\left(2^{N-1}\right).
\label{eq:tmsv_ppm_r_threshold}
\end{equation}
Equation~\eqref{eq:tmsv_ppm_r_threshold} gives a closed-form condition relating the targeted sequential length to the squeezing required by the probabilistic-projective protocol. With the pseudospin directions chosen above, the TMSV belongs to the pseudospin-Schmidt family with $m=\operatorname{sech}(2r)>0$, so the condition is both necessary and sufficient, whatever Alice's angle and whatever probabilities $\gamma_k$ the Bobs use. Since $\cosh(2r)=1+\bar n_\zeta$, with $\bar n_\zeta$ the total mean photon number of the TMSV, the condition reads $\bar n_\zeta>2^{N-1}-1$: the attainable chain length grows logarithmically with the energy of the resource.
In contrast to the unsharp construction, whose admissible angle becomes extremely fragile with increasing $N$, the TMSV PPM condition is controlled by a squeezing threshold that grows only linearly with $N$, $r_N^{\mathrm{PPM}}\simeq\tfrac{N}{2}\ln2$ for large $N$, which is the logarithmic energy scaling found above (Fig.~\ref{fig:ppm_vs_unsharp_decay}).
The contrast between the two protocols is instructive: the unsharp protocol allows arbitrarily long sharing at \emph{any} squeezing $r>0$, whereas PPM sharing of a prescribed length $N$ requires a squeezing that grows with $N$, since $N<1+\log_2[\cosh(2r)]$ bounds the chain length this construction supports at fixed $r$. For a fixed squeezing and target chain length, the condition obtained here is more easily satisfied by the unsharp protocol than by the probabilistic-projective construction. This reflects the different disturbance mechanisms of the two instruments rather than a general ordering of their physical resource costs.

\begin{corollary}[Exact reduction to the qubit PPM protocol]
\label{cor:tmsv_ppm_reduction}
Identifying $\sin2\theta=\kappa_\zeta(r)=\tanh(2r)$ and $\cos2\theta=m_\zeta(r)=\operatorname{sech}(2r)$, which is possible for a unique $\theta\in(0,\pi/4)$ at every $r>0$ because $\tanh^2(2r)+\operatorname{sech}^2(2r)=1$, Eq.~\eqref{eq:tmsv_ppm_matched} becomes term for term identical to the CHSH value derived by Sasmal {\it et al.}~\cite{SasmalKanjilalPan2024}, for the partially entangled two-qubit state $\cos\theta\ket{00}+\sin\theta\ket{11}$, that is $\tan\theta=\lambda$. Their PPM construction therefore transfers to the TMSV under this single substitution, with the squeezing playing the role of the qubit Schmidt angle: by Lemma~\ref{lem:ppm_monotonic} the probabilities $\gamma_k(r)$ needed for $N$ sequential violations at least double at every step, an exponential growth in $k$, in contrast with the double-exponential collapse of the admissible angle in the unsharp protocol. The condition $\operatorname{sech}(2r)<2^{1-N}$ of Eq.~\eqref{eq:tmsv_ppm_r_threshold} is the TMSV form of their condition on the concurrence. The limit of a maximally entangled qubit pair corresponds to $r\to\infty$.
\end{corollary}
Corollary~\ref{cor:tmsv_ppm_reduction} follows directly by inserting the stated identification into Eq.~\eqref{eq:tmsv_ppm_matched} and comparing with Ref.~\cite{SasmalKanjilalPan2024}, so no separate proof is needed.
 
No analogous exact reduction exists for the photon-subtracted states or the ECS, precisely because $\kappa_\rho^2+m_\rho^2<1$ for the former and $m_\rho=0$ for the latter (Table~\ref{tab:state_summary}): both lie outside the pseudospin-Schmidt family that the qubit PPM construction of Ref.~\cite{SasmalKanjilalPan2024} presupposes, which is why their sharing conditions must instead be read off the full recursion, as in Sec.~\ref{subsec:state_specific_ps} and Sec.~\ref{subsec:state_specific_ecs} below.
 
\subsection{Photon-subtracted squeezed states}
\label{subsec:state_specific_ps}
 
For both photon-subtracted states, the unsharp CHSH value follows Eq.~\eqref{eq:cv_sequential_chsh} with $\kappa_\rho$ replaced by $\kappa_{\xi_1}$ or $\kappa_{\xi_2}$ from Table~\ref{tab:state_summary}; since both are strictly positive for every $0<\lambda<1$, Theorem~\ref{thm:unbounded_cv_unsharp} again yields unbounded sequential violations for every nonzero degree of subtraction and squeezing.
 
The PPM protocol is more subtle here, because neither state satisfies $\kappa_\rho^2+m_\rho^2=1$: photon subtraction adds structure beyond a single effective qubit, so Theorem~\ref{thm:ppm_unbounded_cv} does not apply directly, and the achievable sharing must instead be read off from the full recursion of Eq.~\eqref{eq:ppm_general_chsh_value}, using $\tau=1$ and the state-specific $(\kappa_\rho,m_\rho)$. 
By Proposition~\ref{prop:ppm_necessary}, $N$ sequential PPM violations require $m_\rho<2^{1-N}$, which 
translates into an explicit condition on $\lambda$ for each state,
\begin{align}
\lambda^2
>
\frac{1-2^{(1-N)/2}}{1+2^{(1-N)/2}}
\quad(\xi_1),
\nonumber\\
\lambda^2
>
\frac{1-2^{(1-N)/4}}{1+2^{(1-N)/4}}
\quad(\xi_2),
\label{eq:ps_lambda_conditions}
\end{align}
obtained by inverting $m_{\xi_1}<2^{1-N}$ and $m_{\xi_2}<2^{1-N}$, respectively (Table~\ref{tab:state_summary}). Because $m_{\xi_2}=m_{\xi_1}^2\leq m_{\xi_1}$ for $0\le m_{\xi_1}\le1$, symmetric subtraction suppresses the local polarization more aggressively than asymmetric subtraction, and correspondingly the condition in Eq.~\eqref{eq:ps_lambda_conditions} is less restrictive for $\xi_2$ than for $\xi_1$: reaching a target chain length $N$ via PPM requires less squeezing when both photons are removed symmetrically. Whether this advantage survives once the full recursion, and not just this necessary condition, is taken into account depends also on the relative size of $\kappa_{\xi_1}$ and $\kappa_{\xi_2}$, and is best assessed numerically for a given $\lambda$ and $N$; a natural choice of Alice's angle for either state is $\tan\varphi=m_\rho/\kappa_\rho$, which maximizes the unperturbed combination $\kappa_\rho\cos\varphi+m_\rho\sin\varphi$ appearing at $k=1$. Carrying out this numerical assessment over the range $0<\lambda\leq0.9999$, with Alice's angle optimized, we find that the necessary condition of Eq.~\eqref{eq:ps_lambda_conditions} is far from sufficient. Neither photon-subtracted state supports more than two sequential PPM violations anywhere in the range $0<\lambda\leq0.9999$ that we scan, which corresponds to $r\lesssim4.95$ (see also Sec.~\ref{sec:fixed_resource}), even though both states approach the effective-qubit boundary as $\lambda\to1$. The reason is that $\kappa_\rho^2+m_\rho^2<1$ forces the first probability $\gamma_1$ to be finite, since $1-\kappa_\rho\cos\varphi-m_\rho\sin\varphi\geq1-(\kappa_\rho^2+m_\rho^2)^{1/2}>0$ for every $\varphi$, and this finite disturbance is amplified at each later step. For the TMSV the same quantity vanishes at the matched angle, which is what allows arbitrarily small probabilities and hence long chains. The approach of the photon-subtracted states to the boundary is too slow to change this. Appendix~\ref{app:ppm_third} makes the statement sharper by reducing the existence of a third violation to the sign of an explicit elementary function $H(\varphi;\kappa_\rho,m_\rho)$ of Alice's angle, Eq.~\eqref{eq:app_third_H}. Over the whole range above, its minimum is $0.107$ for $\xi_1$ and $0.249$ for $\xi_2$, attained where $m_\rho=1/4$, and it tends to the singlet value $1/4$ as $\lambda\to1$. The cap at two observers therefore holds with a finite margin rather than as a marginal numerical outcome.
 
\subsection{Entangled coherent state}
\label{subsec:state_specific_ecs}
 
For the ECS, $\kappa_{\mathrm{ECS}}=Q^2(\alpha)>0$ whenever $Q(\alpha)\neq0$, so Theorem~\ref{thm:unbounded_cv_unsharp} again guarantees unbounded unsharp sharing for every nonzero, finite $\alpha$. The PPM value simplifies markedly because $m_{\mathrm{ECS}}=0$. The ECS therefore occupies a qualitatively different position in the $(\kappa_\rho,m_\rho)$ description: it cannot exploit a local-polarization contribution from the identity branch of the PPM instrument. Its projective sequential sharing is consequently controlled entirely by the transverse pseudospin correlation. Explicitly,
\begin{align}
\mathcal I_{k,\mathrm{ECS}}^{\mathrm{PPM}}
=
2\kappa_{\mathrm{ECS}}\cos\varphi
\prod_{j=1}^{k-1}
\left(1-\frac{\gamma_j}{2}\right)
+
\frac{2\gamma_k}{2^{k-1}}
\sin\varphi,
\label{eq:ecs_ppm_chsh}
\end{align}
so that the deterministic branch of Bob's instrument contributes nothing to the Bell value: in the limit $\gamma_1\to0$, $\mathcal I_{1,\mathrm{ECS}}^{\mathrm{PPM}}\to2\kappa_{\mathrm{ECS}}\cos\varphi$, which fails to violate CHSH whenever $\kappa_{\mathrm{ECS}}<1$. Unlike the TMSV, where the nonzero local polarization $m_\zeta$ lets $\gamma_1$ be taken arbitrarily small while still violating CHSH, the ECS's first PPM probability cannot be pushed to zero: some genuinely projective measurement is required already at the first step. As $Q^2(\alpha)\to1$ the ECS approaches an ideal pseudospin singlet, but the chain does not grow without limit: a vanishing local polarization caps the PPM protocol at two sequential violations, for every value of the transverse and longitudinal correlations (Appendix~\ref{app:ppm_no_polarization}). With the measurement directions used here the second violation requires $\kappa_{\mathrm{ECS}}\gtrsim0.987$, which is reached only for small or for large amplitudes. If instead Bob measures sharply along the perfectly correlated direction and applies the probabilistic measurement along the transverse one, two violations are obtained whenever $\kappa_{\mathrm{ECS}}>1/\sqrt2$, which holds for every $\alpha$ since $Q^2(\alpha)\geq0.907$. The ECS thus shows that, within the PPM protocol, a local polarization is the ingredient that goes beyond the two-observer regime of Ref.~\cite{SteffinlongoTavakoli2022}. These caps concern the protocol of Sec.~\ref{sec:ppm}, in which Alice's measurements are fixed throughout the chain and each Bob applies his probabilistic measurement along one of the two directions above. They do not exclude longer chains for $m_\rho=0$ under other measurement strategies, and so do not contradict the unbounded sharing reported for maximally entangled qubit pairs in Ref.~\cite{RaoKanjilal2026}, which relies on a different strategy.
 
\subsection{State structure as the resource for sequential sharing}
\label{subsec:state_comparison}
 
\begin{table*}[t]
\centering
\small
\caption{\small\justifying Behavior of the PPM protocol for the four resources, for the measurement directions of Sec.~\ref{sec:state_specific_results}. The last column gives the condition for $N$ sequential violations or the largest number of violations. All four resources support unbounded sharing under the unsharp protocol of Sec.~\ref{sec:unbounded_unsharp} for every nontrivial parameter value.}
\label{tab:ppm_condition}
\begin{tabular*}{\textwidth}{@{\extracolsep{\fill}}lll}
\hline\hline
State & PPM structure & Result \\
\hline
TMSV & $\kappa_\zeta^2+m_\zeta^2=1$ (exact) & $r>\tfrac12\operatorname{arcosh}(2^{N-1})$ \\
Asym.\ subtraction & $\kappa_{\xi_1}^2+m_{\xi_1}^2<1$ & at most two violations (Appendix~\ref{app:ppm_third}) \\
Sym.\ subtraction & $\kappa_{\xi_2}^2+m_{\xi_2}^2<1$ & at most two violations (Appendix~\ref{app:ppm_third}) \\
ECS & $m_{\mathrm{ECS}}=0$ & at most two violations (Appendix~\ref{app:ppm_no_polarization}) \\
\hline\hline
\end{tabular*}
\end{table*}

The comparison above suggests that non-Gaussianity is not, by itself, the relevant organizing principle for sequential Bell sharing. The unsharp protocol depends only on the existence of a nonzero transverse pseudospin correlation, whereas the probabilistic-projective protocol is sensitive to both the transverse correlation and the local pseudospin polarization. The four resources therefore separate naturally according to their position in the $(\kappa_\rho,m_\rho)$ plane.
 
\begin{figure*}[t]
\centering
\includegraphics[width=0.85\linewidth]{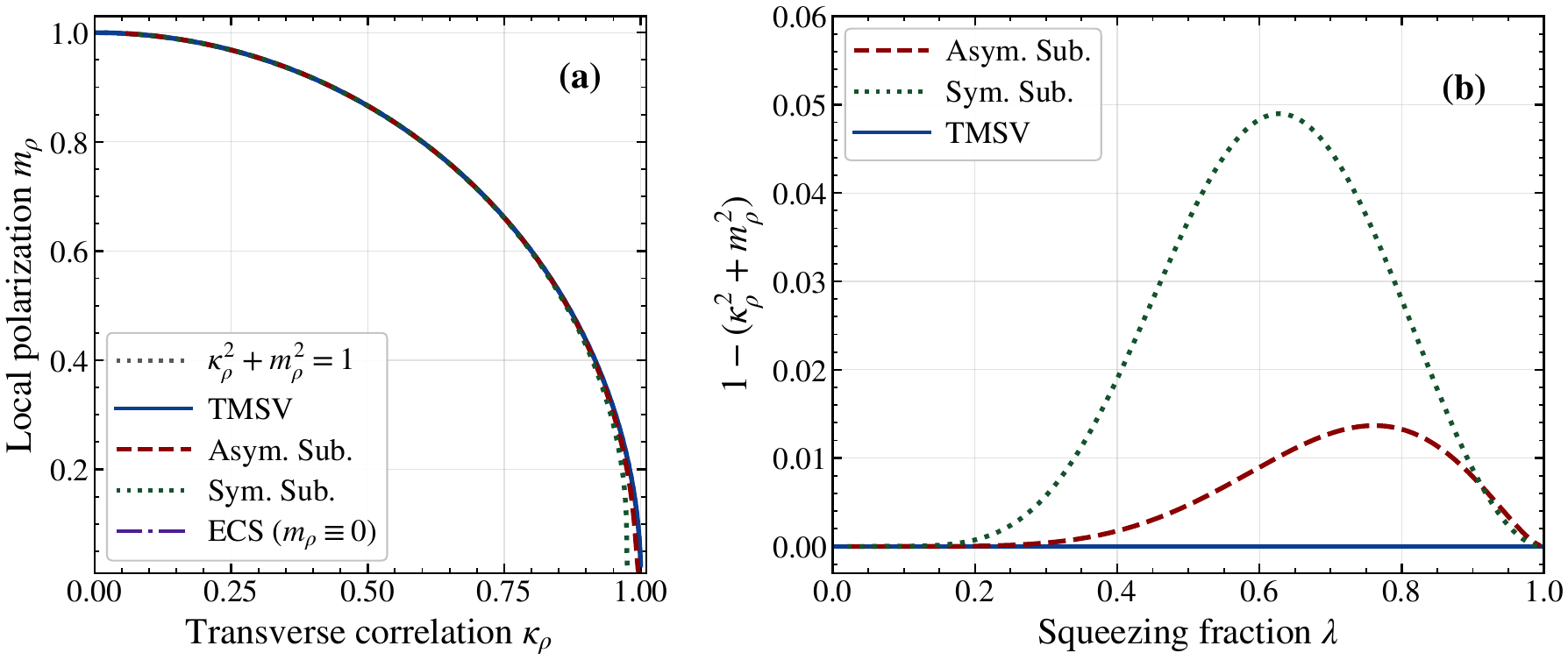}
\caption{
    \small \justifying
    The four CV resources in the pseudospin correlation-polarization plane. (a) Parametric curves $(\kappa_\rho,m_\rho)$: as $r$ or $\lambda$ or $\alpha$ sweeps its physical range, the TMSV (blue) sweeps the qubit boundary $\kappa_\rho^2+m_\rho^2=1$ exactly, the asymmetrically (red) and symmetrically (green) photon-subtracted states trace curves strictly inside it, and the ECS (purple) is confined to the $m_\rho=0$ axis, sweeping back and forth on it as $\alpha$ increases because $\kappa_{\mathrm{ECS}}=Q^2(\alpha)$ is not monotonic. (b) The same departure from the qubit boundary, $1-(\kappa_\rho^2+m_\rho^2)$, plotted directly against the squeezing fraction $\lambda=\tanh r$: invisible at the scale of panel (a), it is nonetheless nonzero throughout $0<\lambda<1$. It is larger for symmetric than for asymmetric subtraction over most of the range, with maxima of about $0.049$ near $\lambda\approx0.63$ and $0.014$ near $\lambda\approx0.76$, respectively, and the ordering reverses only close to $\lambda=1$, where both departures vanish.
}
\label{fig:resource_plane}
\end{figure*}
 
Figure~\ref{fig:resource_plane} makes this geometric picture explicit. 
Every point on the boundary $\kappa_\rho^2+m_\rho^2=1$ has the same $(\kappa_\rho,m_\rho)$ relation as a pure two-qubit Schmidt state under the present pseudospin description:  
the TMSV traces this entire boundary as its squeezing varies, which is exactly why Corollary~\ref{cor:tmsv_ppm_reduction} could match it term for term onto the qubit PPM result of Ref.~\cite{SasmalKanjilalPan2024}. Photon subtraction pulls the state measurably inside the boundary, by an amount that panel (a) alone cannot resolve but panel (b) shows directly: a state with the same $\kappa_\rho$ as some point on the TMSV curve is not the same resource once $m_\rho$ is accounted for, and the two photon-subtracted variants depart from the effective-qubit description by different, state-dependent amounts. The ECS occupies the opposite extreme, confined to the axis $m_\rho=0$ regardless of amplitude, so that unlike every other resource considered here it cannot trade a small $\kappa_\rho$ for a compensating local polarization; this is the geometric origin of the qualitative difference, noted above, between how the TMSV and the ECS approach PPM sharing.

\subsection{Sequential sharing at fixed physical resource}
\label{sec:fixed_resource}

The parameters $\kappa_\rho$ and $m_\rho$ provide a compact description of
the sequential PPM dynamics, but they do not by themselves specify the
physical cost of preparing the underlying CV resource.
Comparisons at fixed squeezing or fixed coherent amplitude can therefore
be misleading when different resources contain different amounts of
photonic energy. We therefore perform an additional comparison at fixed
total mean photon number,
\begin{equation}
\bar n_{\rm tot}
=
\text{Tr}\!\left[\rho_{AB}
(\hat n_A+\hat n_B)\right].
\end{equation}
This provides a common physical resource scale for the Gaussian,
photon-subtracted, and entangled coherent states considered here.

For the TMSV, asymmetric photon subtraction, and symmetric photon
subtraction, respectively, the total mean photon numbers are
\begin{align}
\bar n_{\zeta}
&=
\frac{2\lambda^2}{1-\lambda^2},
\\
\bar n_{\xi_1}
&=
1+\frac{4\lambda^2}{1-\lambda^2},
\\
\bar n_{\xi_2}
&=
2\lambda^2
\left(
\frac{1}{1+\lambda^2}
+
\frac{3}{1-\lambda^2}
\right).
\end{align}
For the antisymmetric entangled coherent state, one finds
\begin{equation}
\bar n_{\rm ECS}
=
2\alpha^2
\frac{1+e^{-4\alpha^2}}
     {1-e^{-4\alpha^2}}.
\end{equation}
We numerically invert these relations and, for each fixed
$\bar n_{\rm tot}$, evaluate the PPM recursion of Eq.~\eqref{eq:ppm_general_chsh_value}.
For a target length $N$ and a given assignment of Bob's measurements, we
search over Alice's angle $\varphi$ and construct the smallest admissible sequence
$\{\gamma_1,\ldots,\gamma_N\}$ satisfying
$\mathcal I_k^{\rm PPM}>2$ for every $k\leq N$. Choosing the smallest
admissible probability at each step is optimal for a given angle, because a
smaller $\gamma_j$ leaves a larger correlation for every later observer.

\begin{figure}[t]
    \centering
    \includegraphics[width=\linewidth]{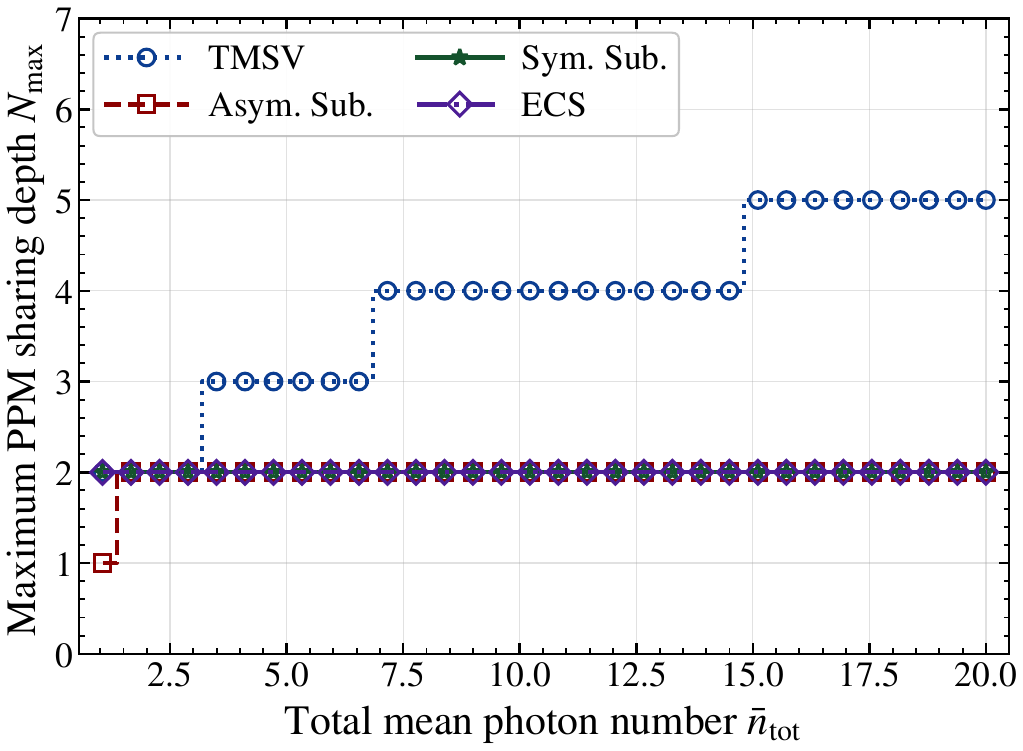}
    \caption{ \justifying \small
    Maximum sequential length under the PPM protocol as a function of the
    total mean photon number $\bar n_{\rm tot}$, used as a common physical
    resource. For each resource the full recursion of
    Eq.~\eqref{eq:ppm_general_chsh_value} is evaluated with Alice's angle
    optimized, the smallest admissible probabilities $\{\gamma_k\}$, and
    the better of the two assignments of Bob's measurements of
    Table~\ref{tab:fixed_resource}. The TMSV (blue, dotted, circles) grows
    as $\bar n_{\rm tot}>2^{N-1}-1$, whereas the asymmetrically (red,
    dashed, squares) and symmetrically (green, solid, stars) subtracted
    states and the ECS (purple, dash-dotted, diamonds) never exceed two
    observers, the asymmetric state reaching two only above
    $\bar n_{\rm tot}\approx1.4$, where $\kappa_{\xi_1}>1/\sqrt2$.
    }
    \label{fig:fixed_mean_ppm}
\end{figure}

Figure~\ref{fig:fixed_mean_ppm} and Table~\ref{tab:fixed_resource} show
the resulting maximum sequential depth. Since the measurement directions of
Sec.~\ref{sec:state_specific_results} are not always the best choice for
two violations, both report the better of two assignments of Bob's
measurements, the one of Sec.~\ref{sec:state_specific_results} and the one
with the roles of the two directions exchanged, discussed below.
\begin{table*}[t]
\centering
\caption{\small\justifying
Maximum number of sequential PPM violations at fixed total mean photon number $\bar n_{\rm tot}$, with Alice's angle optimized. Bob's measurements are assigned in one of two ways. In assignment (i), used in Sec.~\ref{sec:state_specific_results}, Bob measures sharply along the transverse direction and probabilistically along the perfectly correlated one. In assignment (ii) the two roles are exchanged. Each entry is the larger of the depths obtained with (i) and (ii). A number in parentheses is the depth with (i) alone, shown only where it is smaller.
}
\label{tab:fixed_resource}
\begin{tabular*}{\textwidth}{@{\extracolsep{\fill}}ccccc}
\hline\hline
$\bar n_{\rm tot}$ &
TMSV &
Asymmetric subtraction &
Symmetric subtraction &
ECS\\
\hline
$1.1$ & $2$ & $1$ & $2$ & $2$\\
$2$   & $2$ & $2$ & $2$ & $2\ (1)$\\
$5$   & $3$ & $2$ & $2\ (1)$ & $2\ (1)$\\
$10$  & $4$ & $2$ & $2\ (1)$ & $2\ (1)$\\
$20$  & $5$ & $2$ & $2$ & $2\ (1)$\\
\hline\hline
\end{tabular*}
\end{table*}
These values show that the smaller local polarization produced by
photon subtraction does not translate into a longer chain. With the
better of the two assignments, every non-Gaussian resource reaches
exactly two sequential violations at every energy in the table, apart
from the asymmetric state at $\bar n_{\rm tot}=1.1$, whose transverse
correlation $\kappa_{\xi_1}\approx0.42$ is too weak for a second
violation. Only the TMSV goes beyond two observers, and its depth keeps
growing with energy. The advantage of photon subtraction suggested by
$m_{\xi_2}<m_{\xi_1}<m_\zeta$ at fixed squeezing therefore disappears
once the physical resource is held fixed.

Two features of Table~\ref{tab:fixed_resource} deserve comment. First, the
TMSV column follows the closed form of
Sec.~\ref{subsec:state_specific_tmsv}. Since
$\operatorname{sech}(2r)=1/(1+\bar n_\zeta)$, the depth is the largest $N$ with
$\bar n_\zeta>2^{N-1}-1$, which gives $2,2,3,4,5$ for the five listed
energies. Second, the entries in parentheses show how strongly the depth
depends on the choice of directions. With the first assignment, a state
that is not close to the boundary $\kappa_\rho^2+m_\rho^2=1$ and has a
small local polarization behaves as in the polarization-free case of
Appendix~\ref{app:ppm_no_polarization}, where a second violation requires
$\kappa_\rho\gtrsim0.987$. This explains why these entries are not
monotonic in energy. For the symmetrically subtracted state, $m_{\xi_2}$
is still large enough to help at $\bar n_{\rm tot}=1.1$ and $2$, has
become too small at $5$ and $10$, where $\kappa_{\xi_2}\approx0.975$ and
$0.984$ remain below $0.987$, and is no longer needed at $20$, where
$\kappa_{\xi_2}\approx0.993$. The ECS has no local polarization at all
and exceeds the threshold only at $\bar n_{\rm tot}=1.1$, where
$\kappa_{\mathrm{ECS}}\approx0.993$. With the second assignment, the
relevant local polarization vanishes and two sequential violations are
obtained whenever $\kappa_\rho>1/\sqrt2$
(Appendix~\ref{app:ppm_no_polarization}), which covers every entry of
Table~\ref{tab:fixed_resource} except the asymmetric state at
$\bar n_{\rm tot}=1.1$. Chains longer than two, in contrast, are obtained
only with the first assignment and only for the TMSV. The depths reported
here are maxima over Alice's angle for these two assignments, and we do
not claim optimality over all conceivable measurement strategies.

This fixed-resource comparison also clarifies the role of the
CV structure. The PPM condition is controlled by the
pair $(\kappa_\rho,m_\rho)$, but these quantities are not interchangeable:
reducing $m_\rho$ makes the denominator of the PPM threshold more
favorable, while a simultaneous reduction of $\kappa_\rho$ weakens the
correlations entering every preceding stage. Sequential recyclability is
therefore determined by the combined state-dependent recursion rather
than by any single non-Gaussianity parameter.

\section{Truncated pseudospin measurements}\label{sec:truncated}
 
The pseudospin observables of Sec.~\ref{subsec:pseudospin} act coherently on infinitely many Fock-state doublets, which is demanding to implement experimentally. It is therefore natural to ask what happens if only a finite number $n$ of doublets is retained. We adopt a heralded truncation scheme: the initial state is projected onto the first $n$ pseudospin doublets and renormalized, and the entire sequential protocol, for either Alice's or any Bob's measurements, is then performed within this finite-dimensional subspace. For offset $q$, let
\begin{align}
\Pi_n^{(q)}
=
\sum_{\ell=0}^{n-1}
\Big(
&\ket{2\ell+q}\bra{2\ell+q} \nonumber\\
&+\ket{2\ell+q+1}\bra{2\ell+q+1}\Big)
\label{eq:trunc_projector}
\end{align}
project onto the first $n$ doublets, and define the truncated pseudospin vector $\boldsymbol s^{(q,n)}$ by restricting each of Eq.~\eqref{eq:pseudospin_def} to the range $\ell=0,\ldots,n-1$, so that $S_{\boldsymbol v}^{(q,n)}=\boldsymbol v\cdot\boldsymbol s^{(q,n)}$ for a unit vector $\boldsymbol v$. On the retained subspace these truncated operators reproduce the pseudospin algebra of Eq.~\eqref{eq:pseudospin_algebra} exactly, with $\mathbb I_q$ replaced by $\Pi_n^{(q)}$,
\begin{align}
\left(S_{\boldsymbol v}^{(q,n)}\right)^2&=\Pi_n^{(q)},
\nonumber\\
S_{\boldsymbol v}^{(q,n)}S_{\boldsymbol w}^{(q,n)}&=(\boldsymbol v\cdot\boldsymbol w)\Pi_n^{(q)}+iS_{\boldsymbol v\times\boldsymbol w}^{(q,n)},
\label{eq:trunc_algebra}
\end{align}
so that, once the Hilbert space is restricted to the support of $\Pi_n^{(q_A)}\otimes\Pi_n^{(q_B)}$, the whole apparatus of Sec.~\ref{s3} applies without modification, simply by replacing every full pseudospin operator by its truncated counterpart. For a bipartite state $\rho_{AB}$, the unnormalized truncated state $\widetilde\rho_{AB}^{(n)}=(\Pi_n^{(q_A)}\otimes\Pi_n^{(q_B)})\rho_{AB}(\Pi_n^{(q_A)}\otimes\Pi_n^{(q_B)})$ has heralding probability $p_n=\operatorname{Tr}[\widetilde\rho_{AB}^{(n)}]$, and the normalized resource is $\rho_{AB}^{(n)}=\widetilde\rho_{AB}^{(n)}/p_n$. Crucially, the projection is performed once, before the sequential protocol begins, so $p_n$ is not repeated at every step; it enters only as an overall preparation cost.

The truncation introduces a separation between three operational quantities: 
\(
p_n,\; \kappa_n,\; m_n.
\)
The first quantifies the probability of successfully preparing the truncated resource, while the latter two determine its conditional sequential Bell behavior. This separation allows us to distinguish the quality of a successful preparation from its experimental yield.

Three points fix the meaning of this construction. First, the truncation acts on the state and not on the observables: measuring truncated pseudospin operators on the untruncated state would add a third, null outcome for photon numbers outside the retained doublets, which is a different problem that we do not consider. Second, the projection is a preparation step that succeeds or fails before any measurement setting is chosen, so the Bell tests performed on the heralded state involve no postselection on measurement outcomes. Third, the projector $\Pi_n^{(q)}$ corresponds to a nondestructive test of whether the photon number of a mode lies below $2n+q$. For the photon-number-correlated states considered here it suffices to apply it to one of the two modes. We treat it as an idealized operation and regard $p_n$ as its cost, without proposing a specific implementation.
 
\subsection{Unsharp truncated measurements}
\label{subsec:truncated_unsharp}
 
Repeating the derivation of Sec.~\ref{sec:unbounded_unsharp} verbatim inside the retained subspace, with the truncated correlation matrix $T_{ij}^{(n)}=\operatorname{Tr}[\rho_{AB}^{(n)}(s_i^{(q_A,n)}\otimes s_j^{(q_B,n)})]$ and its two largest singular values $u_1^{(n)}\geq u_2^{(n)}$, gives the truncated analogue of Proposition~\ref{prop:sequential_chsh_pseudospin},
\begin{align}
\mathcal I_{k,n}^{\mathrm L}
=
2^{2-k}
\Bigg[
&\sqrt{u_1^{(n)}}\cos\varphi
\prod_{j=1}^{k-1}
\left(1+\sqrt{1-\eta_j^2}\right) \nonumber\\
&+
\eta_k\sqrt{u_2^{(n)}}\sin\varphi
\Bigg],
\label{eq:trunc_unsharp_general_chsh}
\end{align}
and, when the truncated correlation matrix again takes the canonical form $T^{(n)}=\operatorname{diag}(\kappa_n,-\kappa_n,1)$, so that $u_1^{(n)}=1$, $u_2^{(n)}=\kappa_n^2$, exactly the construction behind Theorem~\ref{thm:unbounded_cv_unsharp} carries over with $\sqrt{u_2}\to|\kappa_n|$:
 
\begin{theorem}
\label{thm:trunc_unsharp_unbounded}
Let $\rho_{AB}^{(1,n)}$ be the normalized state heralded onto the first $n$ pseudospin doublets, with $u_1^{(n)}=1$, $u_2^{(n)}>0$. Then, for every finite $N$, there exist $\varphi_N>0$ and $0<\eta_1<\cdots<\eta_N<1$ such that $\mathcal I_{k,n}^{\mathrm L}>2$ for all $k=1,\ldots,N$.
\end{theorem}
This follows exactly as Theorem~\ref{thm:unbounded_cv_unsharp} does, with $\sqrt{u_2}$ replaced by $|\kappa_n|$, because the truncated operators obey the same algebra, Eq.~\eqref{eq:trunc_algebra}, and the derivations of Appendices~\ref{app:unsharp_derivation}, \ref{app:proof_eta_monotonic}, and~\ref{app:proof_eta_small_angle} carry over unchanged.
 
Conditioned on successful heralding, then, a finite number of retained doublets already suffices for arbitrarily long sequential sharing; truncation shows up only in the preparation probability $p_n$, not in a fundamental limit on chain length. This distinction matters operationally, so it is useful to separate the conditional CHSH value from a rate-weighted measure that also accounts for how often the truncated resource is actually produced, $\mathcal R_{k,n}^{\mathrm L}=p_n\max\{0,\mathcal I_{k,n}^{\mathrm L}-2\}$.
 
\begin{table}[t]
\centering
\small
\caption{\small\justifying Heralding probability $p_n$ for truncation onto the first $n$ pseudospin doublets ($x=\lambda^2$), and the truncated transverse correlation $\kappa_n$, given for every $n$ for the TMSV and at $n=1$ for the other states. For the TMSV, $\kappa_n$ and $m_n$ do not depend on $n$.}
\label{tab:truncation_summary}
\begin{tabular*}{\columnwidth}{@{\extracolsep{\fill}}lll}
\hline\hline
State & $p_n$ & $\kappa_n$ \\
\hline
TMSV & $1-\lambda^{4n}$ & $\dfrac{2\lambda}{1+\lambda^2}$ (all $n$) \\[2mm]
Asym.\ sub. & $1-(2n{+}1)\lambda^{4n}+2n\lambda^{4n+2}$ & $\kappa_1^{(a)}=\dfrac{2\sqrt2\,\lambda}{1+2\lambda^2}$ \\[2mm]
Sym.\ sub. & $\dfrac{(1-x)^3}{1+x}\displaystyle\sum_{r=0}^{2n-1}(r{+}1)^2x^r$ & $\kappa_1^{(s)}=\dfrac{4\lambda}{1+4\lambda^2}$ \\[2mm]
ECS & $\dfrac{E_n(\alpha)O_n(\alpha)}{\cosh(\alpha^2)\sinh(\alpha^2)}$ & $\kappa_1^{(\mathrm{ECS})}=1$ \\
\hline\hline
\end{tabular*}
\end{table}
 
Table~\ref{tab:truncation_summary} records $p_n$ and the $n=1$ transverse correlation for all four states; general-$n$ closed forms and the corresponding local polarizations $m_n$ are derived in Appendix~\ref{app:state_derivations}. The TMSV again stands out: because every retained even-odd doublet contains an identical effective two-qubit state, $[\ket{00}+\lambda\ket{11}]/\sqrt{1+\lambda^2}$, up to normalization, its conditional transverse correlation and local polarization are completely independent of $n$, and truncation affects only the heralding probability $p_n=1-\lambda^{4n}$. For the photon-subtracted states, different doublets carry different effective Schmidt ratios, so both $\kappa_n$ and $m_n$ genuinely depend on $n$; for instance the symmetrically subtracted state has $\kappa_2^{(s)}=(4\lambda+24\lambda^5)/(1+4\lambda^2+9\lambda^4+16\lambda^6)$, already visibly different from $\kappa_1^{(s)}$. The ECS shows the most dramatic truncation dependence: projecting onto just the lowest doublet, $n=1$, converts it into an \emph{exact} pseudospin singlet, $\kappa_1^{(\mathrm{ECS})}=1$, so the conditional sequential statistics coincide with those of a maximally entangled qubit pair, at the cost of a comparatively small heralding probability $p_1^{(\mathrm{ECS})}=2\alpha^2/\sinh(2\alpha^2)$; larger $n$ trades some of this ideal conditional correlation for a higher success probability as $\kappa_n^{(\mathrm{ECS})}$ approaches $Q^2(\alpha)$ from above.
 
\subsection{PPM with truncated measurements}
\label{subsec:truncated_ppm}
 
The same replacement of full by truncated pseudospin operators carries the PPM protocol of Sec.~\ref{sec:ppm} into the finite-dimensional setting. With $\kappa_n,\tau_n,m_n$ defined as in Eq.~\eqref{eq:ppm_correlations} but for the normalized truncated state $\rho_{AB}^{(n)}$, and $\tau_n=1$ for all four states considered here, Proposition~\ref{prop:ppm_general_chsh} becomes
\begin{align}
\mathcal I_{k,n}^{\mathrm{PPM}}
=
2\Bigg[
&\kappa_n\cos\varphi
\prod_{j=1}^{k-1}
\left(1-\frac{\gamma_j}{2}\right)
+
m_n\sin\varphi \nonumber\\
&+
\frac{\gamma_k}{2^{k-1}}
\sin\varphi
\left(1-2^{k-1}m_n\right)
\Bigg],
\label{eq:trunc_ppm_general_chsh}
\end{align}
and Proposition~\ref{prop:ppm_necessary} again requires $m_n<2^{1-N}$, now for the truncated polarization. For a state of the number-correlated form $\ket{\psi}=\sum_rc_r\ket{r,r}$ (which covers the TMSV and the symmetrically subtracted state), truncation to the first $n$ doublets gives $p_n=\sum_{r=0}^{2n-1}c_r^2$ and
\begin{align}
\kappa_n&=\frac{2\sum_{\ell=0}^{n-1}c_{2\ell}c_{2\ell+1}}{\sum_{r=0}^{2n-1}c_r^2},
\nonumber \\
m_n&=\frac{\sum_{\ell=0}^{n-1}\left(c_{2\ell+1}^2-c_{2\ell}^2\right)}{\sum_{r=0}^{2n-1}c_r^2},
\label{eq:general_kappa_m_n}
\end{align}
which makes explicit that the truncated state is a coherent direct sum of $n$ effective two-qubit sectors, $\ket{\chi_\ell}\propto c_{2\ell}\ket{00}+c_{2\ell+1}\ket{11}$, and $\kappa_n,m_n$ are weighted averages of their individual transverse correlations and polarizations.
 
For the TMSV, $c_r=\sqrt{1-\lambda^2}\,\lambda^r$, and Eq.~\eqref{eq:general_kappa_m_n} reproduces $\kappa_n^{(\zeta)}=2\lambda/(1+\lambda^2)$ and $|m_n^{(\zeta)}|=(1-\lambda^2)/(1+\lambda^2)$ 
for \emph{every} $n\geq1$, again satisfying $(\kappa_n^{(\zeta)})^2+(m_n^{(\zeta)})^2=1$ exactly, so Theorem~\ref{thm:ppm_unbounded_cv} applies at every truncation order with the same matched angle as in Sec.~\ref{subsec:state_specific_tmsv}, and a sequence of $N$ PPM violations exists whenever $(1-\lambda^2)/(1+\lambda^2)<2^{1-N}$, independently of $n$: truncation only sets $p_n^{(\zeta)}=1-\lambda^{4n}$. For the photon-subtracted and entangled coherent states, the low-$n$ sectors are no longer identical, and $\kappa_n,m_n$ genuinely evolve with $n$; the asymmetric and symmetric $n=1$ states in particular satisfy $(\kappa_1)^2+(m_1)^2=1$ exactly, since projection onto a single doublet always produces a pure effective qubit, with $\kappa_1^{(a)}=2\sqrt2\lambda/(1+2\lambda^2)$, $m_1^{(a)}=|2\lambda^2-1|/(1+2\lambda^2)$ and $\kappa_1^{(s)}=4\lambda/(1+4\lambda^2)$, $m_1^{(s)}=|4\lambda^2-1|/(1+4\lambda^2)$; for $n>1$ the relation becomes an inequality, $\kappa_n^2+m_n^2\leq1$, reflecting the genuine multi-doublet entanglement structure that the full recursion, rather than Theorem~\ref{thm:ppm_unbounded_cv}, must then be used to analyze. For the ECS, $m_n^{(\mathrm{ECS})}=0$ at every truncation order, so its PPM value keeps the simplified form of Eq.~\eqref{eq:ecs_ppm_chsh} with $\kappa_{\mathrm{ECS}}\to\kappa_n^{(\mathrm{ECS})}=S_n^2(\alpha)/[E_n(\alpha)O_n(\alpha)]$, which equals unity at $n=1$ and approaches $Q^2(\alpha)$ from above as $n$ grows.
 
\begin{figure*}[t]
\centering
\includegraphics[width=0.85\linewidth]{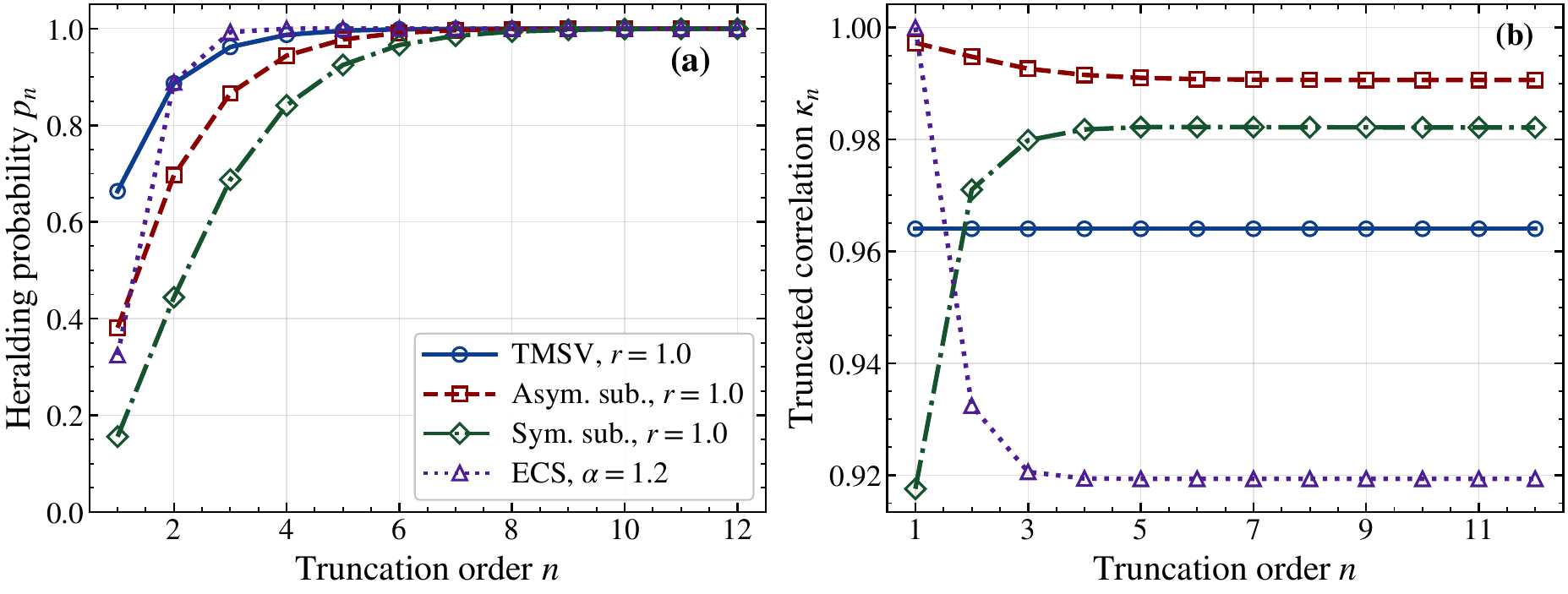}
\caption{
    \small \justifying
    Heralded finite-doublet truncation, at $r=1.0$ (TMSV, asymmetric and symmetric subtraction) and $\alpha=1.2$ (ECS): a feature arising from the finite-doublet structure of the CV resource. For the non-Gaussian resources, the conditional correlations depend on the number of retained doublets, producing a preparation-yield versus conditional-violation trade-off. (a) Heralding probability $p_n$ approaches unity as more doublets are retained, for every resource. (b) Truncated transverse correlation $\kappa_n$ (Eq.~\eqref{eq:general_kappa_m_n} and its ECS analogue): constant for the TMSV, since every doublet carries an identical effective qubit, but genuinely $n$-dependent for the non-Gaussian resources, with the ECS approaching its asymptotic $\kappa_{\mathrm{ECS}}=Q^2(\alpha)$ from above after an initial singlet-like $\kappa_1^{(\mathrm{ECS})}=1$.
}
\label{fig:truncation_tradeoff}
\end{figure*}

The overarching lesson of this section is that heralded truncation is governed by three quantities, $p_n,\kappa_n,m_n$: the first sets the probability of successfully preparing the finite-dimensional resource, and the latter two set the conditional sequential Bell values once it has been prepared. Figure~\ref{fig:truncation_tradeoff} makes this trade-off explicit for all four resources. For the TMSV, truncation affects only $p_n$; for the non-Gaussian resources, both the achievable Bell value and the preparation cost genuinely depend on how many doublets are retained, exposing a trade-off between conditional violation strength and success probability that has no counterpart in the idealized, full-pseudospin treatment of Secs.~\ref{s3} and~\ref{sec:state_specific_results}.
 
\subsection{Preparation yield versus conditional violation}
\label{sec:rate_weighted}

The conditional CHSH value alone does not quantify the operational
performance of the heralded truncation. A successful preparation of the
truncated state occurs only with probability $p_n$. We therefore use the
rate-weighted quantity already introduced in Sec.~\ref{subsec:truncated_unsharp},
\begin{equation}
\mathcal R_{k,n}
=
p_n\max\left\{0,\mathcal I_{k,n}-2\right\},
\label{eq:rate_weighted}
\end{equation}
which is the CHSH excess obtained on average per preparation attempt, a
failed heralding event contributing no violation. It is a simple yield
measure and not a rate with a direct operational meaning. For the first
Bob under the PPM protocol, a sharp measurement ($\gamma_1=1$) and an
optimized angle of Alice give the maximal conditional CHSH value
\begin{equation}
\mathcal I_{1,n}^{\rm PPM,max}
=
2\sqrt{1+\kappa_n^2},
\end{equation}
and consequently
\begin{equation}
\mathcal R_{1,n}^{\rm PPM}
=
2p_n
\left(
\sqrt{1+\kappa_n^2}-1
\right).
\label{eq:V1n}
\end{equation}
This first-observer value bounds the excess available to every later
observer, so it sets the scale of the whole sequence.

\begin{figure}[t]
    \centering
    \includegraphics[width=\linewidth]{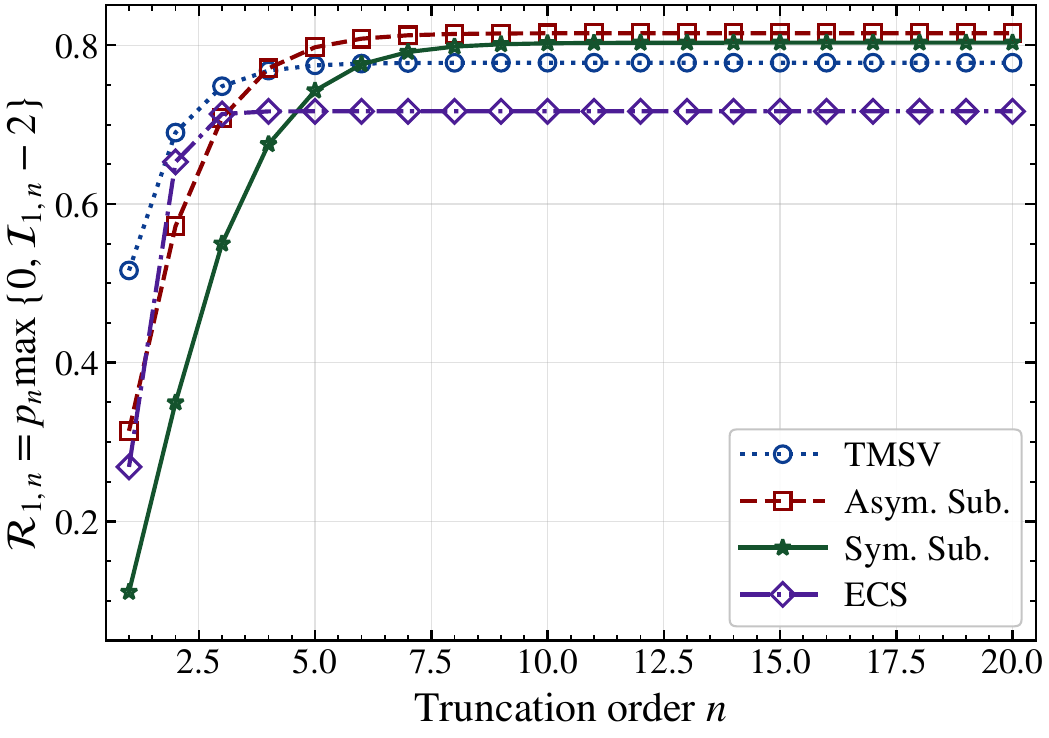}
    \caption{\justifying\small
    Rate-weighted first-Bob PPM violation
    $\mathcal R_{1,n}=p_n\max\{0,\mathcal I_{1,n}-2\}$ as a function of the truncation
    order $n$. The squeezed-state parameters are $r=1$, while the ECS
    parameter is $\alpha=1.2$. Unlike the conditional CHSH value alone,
    $\mathcal R_{1,n}$ accounts simultaneously for the probability of successfully
    preparing the truncated state and the strength of the resulting Bell
    violation.
    }
    \label{fig:rate_weighted_truncation}
\end{figure}

Figure~\ref{fig:rate_weighted_truncation} shows this quantity for the
same resource parameters used in Fig.~\ref{fig:truncation_tradeoff}. For the TMSV, $\kappa_n$ is
independent of $n$ and the rate-weighted quantity therefore increases
with the heralding probability towards its full-pseudospin value. The
photon-subtracted states display a different behavior because both
$p_n$ and $\kappa_n$ depend on the truncation order. For the ECS, the
strong conditional correlation of the lowest doublet is accompanied by
a reduced preparation probability, and increasing $n$ rapidly improves
the yield while lowering the conditional correlation toward its
full-state value.

At $r=1$ for the squeezed resources and $\alpha=1.2$ for the ECS, the
numerical values approach approximately
\begin{equation}
\mathcal R_{1,\infty}^{\rm PPM}
\simeq
0.7780,\quad
0.8152,\quad
0.8033,\quad
0.7168
\end{equation}
for the TMSV, asymmetric subtraction, symmetric subtraction, and ECS,
respectively. The photon-subtracted values are larger than the TMSV
value at fixed squeezing, but this comparison does not include the
heralding probability of the photon-subtraction operation itself.
Consequently, these numbers quantify the truncation trade-off rather
than establishing a preparation-cost advantage for photon subtraction.

The first Bob alone does not show whether the truncated resource still supports a sequence. Table~\ref{tab:trunc_later_bobs} therefore follows the same resources to the second and third Bob. For the unsharp protocol we report
\begin{align}
\mathcal I_{N,n}^{\ast}
=
\max\,\min_{1\le k\le N}\mathcal I_{k,n}^{\mathrm L},
\label{eq:common_value}
\end{align}
the largest CHSH value that the first $N$ Bobs reach simultaneously, maximized over Alice's angle and the sharpness parameters of Eq.~\eqref{eq:trunc_unsharp_general_chsh} with the last Bob measuring sharply, together with its rate-weighted excess $\mathcal R_{N,n}=p_n(\mathcal I_{N,n}^{\ast}-2)$. For the PPM protocol we report the number of sequential violations obtained from Eq.~\eqref{eq:trunc_ppm_general_chsh}, with the better of the two assignments of Bob's measurements introduced in Sec.~\ref{sec:fixed_resource}.

Every resource keeps a second and a third unsharp violation at every truncation order, as Theorem~\ref{thm:trunc_unsharp_unbounded} guarantees, but the margins shrink quickly. The second Bob exceeds the local bound by $0.12$ to $0.16$, the third by only about $0.01$, and the rate-weighted excess falls from about $0.8$ for the first Bob to about $0.15$ for the second and $0.01$ for the third. For the TMSV, all columns except $p_n$ are again independent of $n$. The ECS projected onto its lowest doublet is an exact singlet and gives the largest conditional values, but its small heralding probability keeps its rate-weighted excess at $n=1$ below half of its value at large $n$. Truncation also changes the PPM depth. 
At $n=1$ the asymmetrically subtracted state becomes a pure effective qubit with $2^{-4}<m_1^{(a)}\simeq0.074<2^{-3}$, so Theorem~\ref{thm:ppm_unbounded_cv} gives exactly four sequential PPM violations, 
whereas the untruncated state is limited to two (Lemma~\ref{lem:ppm_third}). 
From $n=2$ onwards it returns to two, like the other resources. For the TMSV the PPM depth stays at two for every $n$, since $m_n^{(\zeta)}\simeq0.266>2^{-2}$ at $r=1$.

\begin{table*}[t]
\centering
\caption{\small\justifying
Later Bobs for the heralded truncated resources, at $r=1$ for the squeezed resources and $\alpha=1.2$ for the ECS. The columns give the truncation order $n$ (with $n=\infty$ the untruncated state), the heralding probability $p_n$, the truncated correlation $\kappa_n$ and polarization $m_n$, the largest CHSH value $\mathcal I_{N,n}^{\ast}$ shared by the first $N=2$ and $N=3$ unsharp Bobs, Eq.~\eqref{eq:common_value}, the corresponding rate-weighted excess $\mathcal R_{N,n}=p_n(\mathcal I_{N,n}^{\ast}-2)$, and the number of Bobs that violate the CHSH inequality sequentially under PPM.}
\label{tab:trunc_later_bobs}
\begin{tabular*}{\textwidth}{@{\extracolsep{\fill}}llcccccccc}
\hline\hline
State & $n$ & $p_n$ & $\kappa_n$ & $m_n$ & $\mathcal I_{2,n}^{\ast}$ & $\mathcal I_{3,n}^{\ast}$ & $\mathcal R_{2,n}$ & $\mathcal R_{3,n}$ & PPM Bobs\\
\hline
TMSV & $1$ & $0.664$ & $0.964$ & $0.266$ & $2.142$ & $2.0092$ & $0.095$ & $0.0061$ & $2$ \\
 & $2$ & $0.887$ & $0.964$ & $0.266$ & $2.142$ & $2.0092$ & $0.126$ & $0.0082$ & $2$ \\
 & $3$ & $0.962$ & $0.964$ & $0.266$ & $2.142$ & $2.0092$ & $0.137$ & $0.0089$ & $2$ \\
 & $\infty$ & $1.000$ & $0.964$ & $0.266$ & $2.142$ & $2.0092$ & $0.142$ & $0.0092$ & $2$ \\[1mm]
Asym.\ sub. & $1$ & $0.381$ & $0.997$ & $0.074$ & $2.156$ & $2.0109$ & $0.059$ & $0.0041$ & $4$ \\
 & $2$ & $0.697$ & $0.995$ & $0.017$ & $2.155$ & $2.0107$ & $0.108$ & $0.0075$ & $2$ \\
 & $3$ & $0.866$ & $0.993$ & $0.049$ & $2.154$ & $2.0106$ & $0.133$ & $0.0092$ & $2$ \\
 & $\infty$ & $1.000$ & $0.991$ & $0.071$ & $2.153$ & $2.0105$ & $0.153$ & $0.0105$ & $2$ \\[1mm]
Sym.\ sub. & $1$ & $0.156$ & $0.918$ & $0.398$ & $2.125$ & $2.0072$ & $0.019$ & $0.0011$ & $2$ \\
 & $2$ & $0.444$ & $0.971$ & $0.149$ & $2.145$ & $2.0096$ & $0.064$ & $0.0042$ & $2$ \\
 & $3$ & $0.687$ & $0.980$ & $0.065$ & $2.149$ & $2.0100$ & $0.102$ & $0.0069$ & $2$ \\
 & $\infty$ & $1.000$ & $0.982$ & $0.005$ & $2.150$ & $2.0101$ & $0.150$ & $0.0101$ & $2$ \\[1mm]
ECS & $1$ & $0.324$ & $1.000$ & $0.000$ & $2.157$ & $2.0110$ & $0.051$ & $0.0036$ & $2$ \\
 & $2$ & $0.889$ & $0.932$ & $0.000$ & $2.130$ & $2.0078$ & $0.116$ & $0.0070$ & $2$ \\
 & $3$ & $0.993$ & $0.921$ & $0.000$ & $2.126$ & $2.0074$ & $0.125$ & $0.0073$ & $2$ \\
 & $\infty$ & $1.000$ & $0.919$ & $0.000$ & $2.125$ & $2.0073$ & $0.125$ & $0.0073$ & $2$ \\
\hline\hline
\end{tabular*}
\end{table*}

\section{An optical route towards implementation}
\label{sec:experimental_feasibility}

Sequential sharing is no longer only a theoretical prospect. One of the
first observations with unsharp measurements was by Hu \emph{et al.}~\cite{Hu2018npjQI}, 
who used polarization-entangled photon pairs from a periodically poled potassium titanyl phosphate (PPKTP) crystal in a Sagnac interferometer
and implemented the first observer's measurement with the photon path as the pointer, so that its strength could be tuned continuously. With this setup two sequential observers, Bob$^{(1)}$ and Bob$^{(2)}$, simultaneously
violated the CHSH inequality with a single Alice, which is the double violation predicted in Refs.~\cite{Silva2015,Mal2016}. The violation occurs only in a narrow window of measurement strengths, because the two CHSH values behave in opposite ways: a stronger first measurement raises the value of Bob$^{(1)}$ and lowers that of Bob$^{(2)}$. Sharing under projective measurements assisted by local randomness has now been demonstrated as well. Huo \emph{et al.}~\cite{Huo2026} prepared and measured a three-photon entangled state and observed sequential violations of the CHSH inequality in a bipartite system with sharp measurements only. In both experiments the number of violating observers is small and the violations lie close to the local bound, in line with the visibility requirements discussed in Sec.~\ref{sec:visibility}. What remains open, and what the route sketched below targets, is an implementation specific to the photon-number
pseudospin construction studied here.
 
The pseudospin observables used above act on infinitely many even-odd Fock-state doublets at once, which would demand coherent control over transitions between neighbouring photon numbers and parity-resolved, minimally disturbing measurements: a demanding task for propagating optical fields, especially in a sequential protocol where the measured mode must survive to be forwarded onward. Fortunately, the pseudospin algebra of Eq.~\eqref{eq:pseudospin_algebra} admits an alternative optical realization that sidesteps this difficulty, built on the transverse spatial parity of single photons, and it is this realization that offers a realistic route toward a proof-of-principle test of the protocols developed here. The transverse position of a photon is itself a continuous degree of freedom, and its even-odd parity sectors play the role of the photon-number doublets.

\subsection{Spatial-parity qubits}
\label{subsec:spatial_parity_realization}
 
The transverse spatial wave function of a single photon, $\psi(x)$, splits uniquely into even and odd parts, $\psi_{\mathrm e}(x)=[\psi(x)+\psi(-x)]/2$ and $\psi_{\mathrm o}(x)=[\psi(x)-\psi(-x)]/2$, which are mutually orthogonal; choosing any transverse-mode basis $\{\ket{n}\}$ with alternating spatial parity, the state decomposes as $\ket{\psi}=c_{\mathrm e}\ket{\mathrm e}+c_{\mathrm o}\ket{\mathrm o}$ with $c_{\mathrm e}\ket{\mathrm e}=\sum_nc_{2n}\ket{2n}$, $c_{\mathrm o}\ket{\mathrm o}=\sum_nc_{2n+1}\ket{2n+1}$. The identification $\ket{2n}\leftrightarrow\ket{\mathrm e}$, $\ket{2n+1}\leftrightarrow\ket{\mathrm o}$ is precisely the spatial counterpart of the pseudospin decomposition of Fock space: it maps the entire transverse-mode space onto a single effective two-dimensional parity qubit, without ever selecting out a particular pair of spatial modes, unlike filtering onto two chosen Hermite-Gaussian or orbital-angular-momentum modes. In this parity space, $s_z\leftrightarrow\ket{\mathrm o}\bra{\mathrm o}-\ket{\mathrm e}\bra{\mathrm e}$, $s_x\leftrightarrow\ket{\mathrm e}\bra{\mathrm o}+\ket{\mathrm o}\bra{\mathrm e}$, $s_y\leftrightarrow i(\ket{\mathrm e}\bra{\mathrm o}-\ket{\mathrm o}\bra{\mathrm e})$, and a general directional pseudospin observable is implemented by first rotating in the parity space, using phase plates that imprint a controlled relative phase between the half-planes $x>0$ and $x<0$, and then performing an even-odd parity measurement, which can be realized with a parity-sensitive Mach-Zehnder interferometer whose one arm applies the spatial flip $\psi(x)\mapsto\psi(-x)$, so that the two output ports correspond to the outcomes $\pm1$~\cite{YarnallSpatialQubit,YarnallBellParity}. This architecture has already produced a genuine spatial Bell violation using photon pairs from spontaneous parametric down-conversion, showing that the pseudospin-spatial-parity correspondence is more than formal and can be realized with standard linear optics~\cite{YarnallBellParity}.
 
\subsection{Source, sequential measurements, and limitations}
\label{subsec:experimental_source}
 
A proof-of-principle experiment could use a photon pair entangled in one-dimensional transverse spatial profile, with Schmidt decomposition $\ket{\Psi}=\sum_\ell c_\ell\ket{\phi_\ell}_A\ket{\chi_\ell}_B$, where the Schmidt modes are engineered to carry definite spatial parity so that the effective parity-space correlation matrix takes the target form $T_\Psi=\operatorname{diag}(\kappa,-\kappa,1)$. The effective correlation $\kappa$ can be tuned through the pump's transverse profile, phase masks, or spatial light modulators, since Gaussian pumps naturally generate even components while a relative phase across the two half-planes introduces an odd one, and more general profiles can emulate the tensors associated with the non-Gaussian states of Sec.~\ref{subsec:cv_states}.
 
For the unsharp protocol, each Bob needs an instrument that yields a classical parity outcome while still leaving a photon available for the next stage: a spatial-parity rotator, a partial parity analyzer coupling the parity degree of freedom to a path ancilla, and variable beam splitters or attenuators to set the required measurement strength $\eta_k$, with the outcome stored coherently in the path label rather than read out immediately by destructive photodetection. Analogous deferred-detection, tunable instruments have already been demonstrated for sequential Bell tests and sequential quantum random-access codes using polarization qubits~\cite{FolettoSequentialExperiment,AnwerUnsharpExperiment}, establishing feasibility at the effective-qubit level; replacing polarization optics by their spatial-parity counterparts supplies the ingredients needed here. 

The PPM protocol is conceptually simpler, requiring only projective parity measurements and local randomness: a classical random bit, generated by an electro-optic modulator, acousto-optic deflector, or optical switch, routes the photon either through a parity analyzer, with probability $\gamma_k$, or through a matched delay line that leaves it unchanged, with probability $1-\gamma_k$, with active phase stabilization needed to preserve coherence between the branches. A finite-mode implementation of the truncated protocol of Sec.~\ref{sec:truncated} follows naturally: retaining only $n$ even-odd mode pairs out of the full transverse basis, using spatial light modulators, multi-plane light conversion, or mode sorters, realizes the heralding event with probability $p_n$, and, for the TMSV-type spatial state, the theory predicts that the conditional correlations stay fixed while only $p_n$ grows as more mode pairs are retained, a prediction that could be checked directly by enlarging the collected mode set and comparing conditional CHSH values against the total coincidence rate.
 
Several practical effects would limit such an experiment. Finite interferometer visibility rescales the ideal correlation tensor, $T_{\mathrm{exp}}=VT$ with $V\leq1$, and because the violations obtained deep in a long sequence already sit close to the local bound, even modest visibility loss can cap the observable chain length. Optical losses accumulate at every rotator, interferometer, switch, and delay line, and while loss leaves the conditional state unchanged under fair sampling, it reduces the coincidence rate and opens the detection loophole, a problem compounded in the heralded truncated protocol where $p_n$ must be multiplied by the full sequential apparatus's transmission efficiency. Parity-sensitive interferometers further require stable, near-zero relative delay and high spatial overlap between the direct and inverted arms, so that imperfect inversion or mode-dependent loss causes cross talk between the even and odd outputs, favoring common-path or actively stabilized designs for long sequences. Finally, genuine sequential independence requires that each stage's setting be generated independently of earlier settings and outcomes; in a deferred-detection realization, all outcomes remain encoded coherently until the final measurement, which demonstrates the underlying quantum-instrument sequence convincingly but should not, without further qualification, be read as a loophole-free test involving physically independent, spacelike-separated observers.
 
Combining these ingredients, one possible architecture pumps a nonlinear crystal with a controlled transverse-parity profile to produce a photon pair entangled in spatial parity; Alice measures her photon through a parity rotator and analyzer, while her partner photon passes through a chain of independently controlled modules, one per Bob, each implementing either the unsharp or the PPM instrument described above; all path and parity outputs are finally resolved by multimode-coupled single-photon detectors, and coincidences conditioned on the independently chosen settings reconstruct the CHSH values for Alice and each Bob in the sequence. Because it combines two ingredients that have separately already been demonstrated, spatial-parity Bell violation and sequential tunable photonic measurement, this architecture is a plausible route toward a proof-of-principle test of sequential pseudospin nonlocality.

The proposed spatial-parity architecture should therefore be interpreted
as an isomorphic optical realization of the pseudospin correlation
algebra, rather than as a literal implementation of the photon-number
pseudospin of a single-mode TMSV. In the spatial realization, the
even-odd transverse sectors play the role of the photon-number parity
doublets, allowing the sequential measurement protocols and their
corresponding Bell statistics to be tested without requiring
nondestructive control over many photon-number sectors of a propagating
optical field. The construction thus provides a route toward a
proof-of-principle optical simulation of the CV pseudospin protocol.
A direct realization using photon-number pseudospins remains a separate
experimental challenge.

\subsection{Finite visibility and sequential depth}
\label{sec:visibility}

The arbitrarily long sharing results established above are asymptotic
statements: for every finite target $N$, the measurement parameters can
be chosen sufficiently weak. In an experiment, however, the resulting
Bell violations become increasingly close to the local bound. It is
therefore useful to quantify the corresponding visibility requirement.

We first introduce a phenomenological effective visibility $V$ that
rescales the observed Bell value according to
\begin{equation}
\mathcal I_k^{\rm obs}=V\mathcal I_k .
\label{eq:visibility_model}
\end{equation}
The CHSH condition then becomes
$\mathcal I_k>2/V$, and the PPM recursion of Eq.~\eqref{eq:ppm_general_chsh_value} can be evaluated
with this modified threshold. We emphasize that Eq.~(\ref{eq:visibility_model})
is a phenomenological model of finite contrast and is not intended to
represent a particular optical loss channel. It rescales the whole Bell
value, including the contribution of the local polarization, and is
therefore slightly more conservative than the rescaling of the
correlation tensor alone, $T_{\rm exp}=VT$, mentioned in
Sec.~\ref{subsec:experimental_source}.

\begin{figure}[t]
    \centering
    \includegraphics[width=\linewidth]{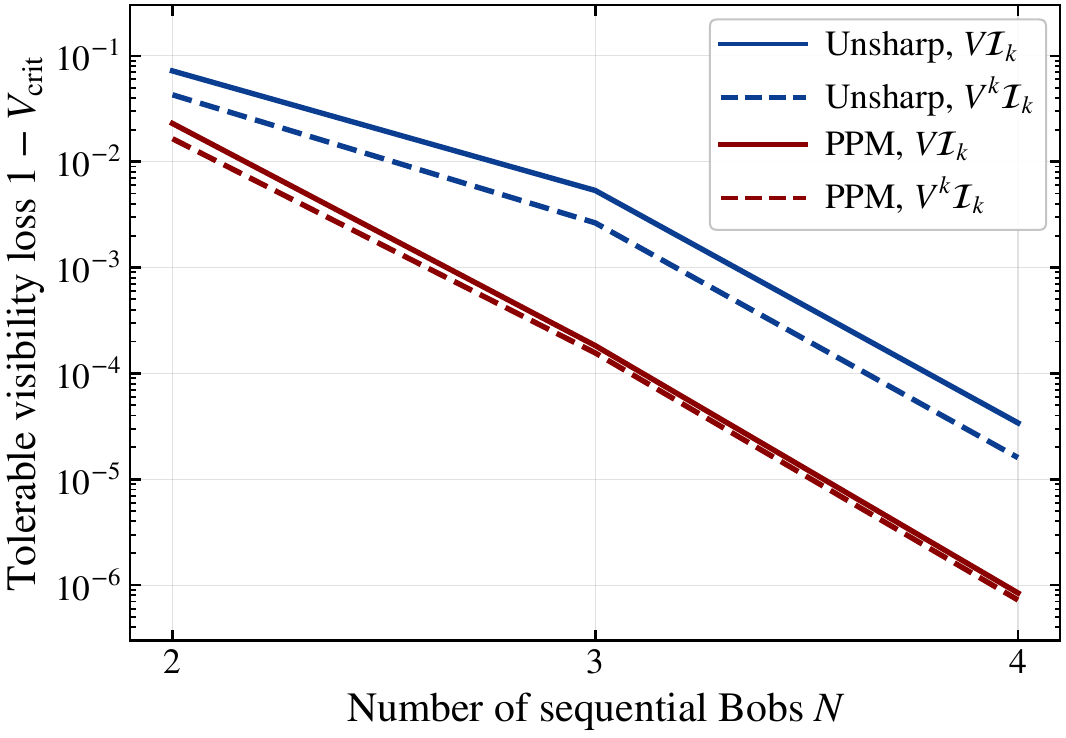}
    \caption{\justifying \small
    Tolerable visibility loss $1-V_{\rm crit}$ for $N$ sequential CHSH violations by a TMSV with $r=1.5$, on a logarithmic scale. Blue curves refer to the unsharp protocol, with Alice's angle and the sharpness parameters optimized, and red curves to the PPM protocol. Solid curves use a single effective visibility factor, $\mathcal I_k^{\rm obs}=V\mathcal I_k$, and dashed curves an accumulated factor, $\mathcal I_k^{\rm obs}=V^k\mathcal I_k$. At every depth the unsharp protocol tolerates the larger visibility loss, by a factor of two to three for $N=2$ and of about twenty to forty for $N=3$ and $4$.}
    \label{fig:visibility_robustness}
\end{figure}

For completeness, we also consider a more conservative accumulated
model,
\begin{equation}
\mathcal I_k^{\rm obs}=V^k\mathcal I_k ,
\label{eq:accumulated_visibility}
\end{equation}
which represents a fixed effective visibility factor associated with
each sequential stage. The corresponding numerical results for a TMSV
with $r=1.5$ are shown in Fig.~\ref{fig:visibility_robustness}, for both protocols. For PPM, the critical visibility increases rapidly with the target chain length:
for $N=2$ we obtain $V_{\rm crit}\simeq0.977$ in the single-factor model and
$V_{\rm crit}\simeq0.984$ in the accumulated model. For $N=3$, the
corresponding values are already above $0.9998$, while the four-Bob
case requires visibility above $0.999999$.

These results illustrate an important distinction between mathematical
unboundedness and experimental scalability. The former follows from the
existence of arbitrarily weak measurement parameters, whereas the
latter is constrained by finite visibility and accumulated experimental
imperfections. In particular, the long-chain regime predicted by the
ideal theory lies increasingly close to the CHSH boundary and is
therefore experimentally demanding even for strongly correlated
resources.

The thresholds above refer to the PPM protocol. At the depth that is
experimentally relevant, the unsharp protocol is considerably more
tolerant. For the same TMSV, optimizing Alice's angle and the first
sharpness in Eq.~\eqref{eq:general_sequential_chsh}, with $\eta_2=1$,
gives
\begin{align}
\min\left\{\mathcal I_1,\mathcal I_2\right\}
\simeq
2.155,
\label{eq:unsharp_two_bob_value}
\end{align}
so that two sequential violations survive in the single-factor model of
Eq.~\eqref{eq:visibility_model} down to $V_{\rm crit}\simeq0.928$, against
$0.977$ for PPM. The same ordering holds at every depth in Fig.~\ref{fig:visibility_robustness}. Three unsharp violations survive down to $V_{\rm crit}\simeq0.9947$ in the single-factor model and $0.9974$ in the accumulated one, and four down to $V_{\rm crit}\simeq0.99997$, so the unsharp protocol tolerates twenty to forty times more visibility loss than PPM at these depths. A realistic first experiment should therefore target two
sequential observers. Since the double violation has already been
observed at the qubit level~\cite{Hu2018npjQI,Huo2026}, the CV-specific
content of such a test lies in the state dependence predicted here, most
directly in the truncation prediction of
Sec.~\ref{subsec:experimental_source}, namely that for a TMSV-type parity
state the conditional CHSH values stay fixed while only the coincidence
yield grows as more mode pairs are collected.

\subsection{Photon loss}
\label{sec:loss}

Photon loss is the dominant imperfection of optical CV systems, and it
acts on the sequential protocol in a more specific way than the
phenomenological visibility above. We model loss on Bob's mode by a beam
splitter of transmissivity $t$ that couples the mode to vacuum. The
adjoint of this channel maps $z^{\hat n}$ to $(tz+1-t)^{\hat n}$, so the
parity $(-1)^{\hat n_B}$ becomes $(1-2t)^{\hat n_B}=(-1)^{\hat n_B}(2t-1)^{\hat n_B}$.
For each of our four states the longitudinal correlation is perfect, so
$s_z^{(q_A)}\otimes s_z^{(0)}$ takes a fixed value $\pm1$ on the support of
the state, and after loss its magnitude becomes
\begin{align}
\left|\langle s_z^{(q_A)}\otimes s_z^{(0)}\rangle_t\right|
&=
\sum_{n=0}^{\infty}P_B(n)\,(2t-1)^n
\nonumber\\
&=
1-2(1-t)\langle\hat n_B\rangle+O\!\left((1-t)^2\right),
\label{eq:loss_generating}
\end{align}
the generating function of Bob's photon-number distribution $P_B(n)$
evaluated at $2t-1$. For the TMSV of Eq.~\eqref{eq:tmsv_state},
$P_B(n)=(1-\lambda^2)\lambda^{2n}$ and
\begin{align}
\langle s_z^{(0)}\otimes s_z^{(0)}\rangle_t
&=
(1-\lambda^2)\sum_{n=0}^{\infty}\lambda^{2n}(2t-1)^n
\nonumber\\
&=
\frac{1}{1+(1-t)\,\bar n_\zeta},
\label{eq:loss_parity}
\end{align}
where $\bar n_\zeta=2\lambda^2/(1-\lambda^2)$ is the total mean photon
number of the lossless state. The perfect longitudinal correlation that
Theorem~\ref{thm:unbounded_cv_unsharp} requires is therefore lost at a
rate set by $(1-t)\bar n_\zeta$, which is proportional to the mean number
of photons removed from Bob's mode. A more strongly squeezed state thus
suffers more from the same transmissivity. The transverse correlations are
reduced as well, and we evaluate them numerically in the Fock basis. The
correlation matrix stays diagonal, of the form
$\operatorname{diag}(\kappa_t,-\kappa_t,\langle s_z^{(0)}\otimes s_z^{(0)}\rangle_t)$,
and whenever the transverse entry $\kappa_t$ exceeds the longitudinal one,
which happens here for $r=1.5$ at $t\leq0.99$ and for $r=1$ at $t=0.95$,
the two largest singular values coincide, $u_1=u_2=\kappa_t^2$.
Inserting the two largest singular values into Eq.~\eqref{eq:depth_bound}
gives the upper bounds on the chain length listed in
Table~\ref{tab:loss}, next to the depths that Eq.~\eqref{eq:general_sequential_chsh} actually reaches.

\begin{table}[t]
\centering
\caption{\small\justifying
Number of Bobs that violate the CHSH inequality sequentially in the unsharp construction of Sec.~\ref{sec:unbounded_unsharp}, for a TMSV with squeezing $r$ whose second mode passes through a loss channel of transmissivity $t$. Each entry gives the depth reached by Eq.~\eqref{eq:general_sequential_chsh}, optimized over Alice's angle and the sharpness parameters, followed in parentheses by the largest integer allowed by the upper bound of Eq.~\eqref{eq:depth_bound}. Without loss every entry is unbounded.}
\label{tab:loss}
\begin{tabular*}{\columnwidth}{@{\extracolsep{\fill}}cccc}
\hline\hline
$t$ & $r=0.5$ & $r=1.0$ & $r=1.5$\\
\hline
$0.999$ & $3$ $(5)$ & $3$ $(4)$ & $2$ $(3)$\\
$0.99$  & $2$ $(3)$ & $2$ $(3)$ & $2$ $(2)$\\
$0.95$  & $2$ $(2)$ & $1$ $(2)$ & $1$ $(1)$\\
\hline\hline
\end{tabular*}
\end{table}

Already a loss of one percent limits the chain to two observers, while the bound allows at most three. At five percent the most strongly squeezed state in the
table allows only one. Loss therefore turns the unbounded chains of
Theorem~\ref{thm:unbounded_cv_unsharp} into short ones, and it reverses
the role of squeezing, since in the lossless case stronger squeezing only
helps.

Equation~\eqref{eq:loss_generating} shows that robustness to loss is set
by the photon-number statistics of the transmitted mode rather than by
Gaussianity. At fixed total energy, the TMSV, the symmetrically subtracted
state, and the ECS all carry half of their photons in Bob's mode, whereas
the asymmetrically subtracted state keeps its extra photon on Alice's
side, $\langle\hat n_B\rangle=(\bar n_{\rm tot}-1)/2$, and its longitudinal
correlation is accordingly the most robust. Table~\ref{tab:loss_resources}
compares the four resources at $\bar n_{\rm tot}=2$ for several transmissivities, for both protocols. Each entry counts the Bobs that violate the CHSH inequality in sequence. The unsharp depths follow from Eq.~\eqref{eq:general_sequential_chsh} with the two largest singular values of the lossy correlation matrix, optimized over Alice's angle and the sharpness parameters, and the PPM depths are obtained from
Eq.~\eqref{eq:ppm_general_chsh_value}, which holds for general $\tau$,
with the better of the two measurement assignments of
Sec.~\ref{sec:fixed_resource}. The differences between the resources are
small. At $t=0.999$ every resource keeps three unsharp violations, and for $t=0.995$ and $0.99$ every resource keeps two. At $t=0.95$ the TMSV and the symmetrically subtracted state are limited to one, whereas the asymmetrically subtracted state and the ECS still allow two. The asymmetrically subtracted state owes this to the smaller photon number in Bob's mode, which keeps its longitudinal correlation at $0.990$ against $0.980$ for the TMSV at $t=0.99$, and the ECS to its larger transverse correlation at this energy. Under PPM
the TMSV and the two photon-subtracted states keep two violations down to $t=0.99$, while the ECS drops to one already at $t=0.995$,
because the reduction of $\tau$ by loss removes the narrow margin on which
its second violation relied. At $t=0.95$ no resource allows more than one PPM
violation. At equal energy, non-Gaussianity alone therefore gives no protection against loss. It helps only when it comes with fewer photons in Bob's mode or with stronger correlations, and then only in the unsharp protocol.

The fixed-energy comparison hides the regime in which the photon-number statistics matter most. Since loss acts through $\langle\hat n_B\rangle$ while the CHSH values depend on the correlations, a resource is robust when it reaches strong pseudospin correlations with few photons in Bob's mode. Table~\ref{tab:loss_tolerance} therefore lists, for each resource and target depth, the largest loss $1-t$ that still allows the target number of sequential violations, with the energy of the resource chosen to maximize it. Two unsharp violations survive several percent of loss for every resource, and the ECS stands out. For small $\alpha$ it approaches the single-photon state $(\ket{1,0}-\ket{0,1})/\sqrt2$, so its transverse correlation stays close to unity while Bob's mode carries only about half a photon, and two unsharp violations survive a loss of about $17\%$, two and a half times the tolerance of the TMSV, and three violations survive about $1.2\%$, four times the TMSV value. The photon-subtracted states also tolerate slightly more loss than the TMSV, while under PPM the four resources tolerate about two percent for two Bobs, and only the TMSV reaches a third violation. Optimal loss tolerance is thus found at low energy, and there a non-Gaussian resource, the ECS, is the most robust choice for the unsharp protocol.

\begin{table}[t]
\centering
\caption{\small\justifying
Number of Bobs that violate the CHSH inequality sequentially for the four resources at total mean photon number $\bar n_{\rm tot}=2$ after loss of transmissivity $t$ on Bob's mode. The upper block refers to the unsharp protocol and the lower block to the PPM protocol, and $\langle\hat n_B\rangle$ is Bob's mean photon number before loss. Without loss the unsharp protocol supports arbitrarily many Bobs, and every resource allows two PPM violations, since a third requires $\bar n_{\rm tot}>3$ for the TMSV and is impossible for the other three resources (Table~\ref{tab:fixed_resource}).}
\label{tab:loss_resources}
\begin{tabular*}{\columnwidth}{@{\extracolsep{\fill}}lccccc}
\hline\hline
State & $\langle\hat n_B\rangle$ & $t=0.999$ & $t=0.995$ & $t=0.99$ & $t=0.95$\\
\hline
\multicolumn{6}{l}{Unsharp protocol}\\
TMSV & $1.0$ & $3$ & $2$ & $2$ & $1$\\
Asym.\ sub. & $0.5$ & $3$ & $2$ & $2$ & $2$\\
Sym.\ sub. & $1.0$ & $3$ & $2$ & $2$ & $1$\\
ECS & $1.0$ & $3$ & $2$ & $2$ & $2$\\
\hline
\multicolumn{6}{l}{PPM protocol}\\
TMSV & $1.0$ & $2$ & $2$ & $2$ & $1$\\
Asym.\ sub. & $0.5$ & $2$ & $2$ & $2$ & $1$\\
Sym.\ sub. & $1.0$ & $2$ & $2$ & $2$ & $1$\\
ECS & $1.0$ & $2$ & $1$ & $1$ & $1$\\
\hline\hline
\end{tabular*}
\end{table}

\begin{table}[t]
\centering
\caption{\small\justifying
Largest loss $1-t$ on Bob's mode that still allows $N$ sequential CHSH violations, with the total mean photon number $\bar n_{\rm tot}$ of each resource chosen to maximize it. The value of $\bar n_{\rm tot}$ at the optimum is given in parentheses, and ``none'' means that the depth is not reached even without loss. The optimum is located numerically, and the entries are given to two significant digits.}
\label{tab:loss_tolerance}
\setlength{\tabcolsep}{2pt}
\begin{tabular*}{\columnwidth}{@{\extracolsep{\fill}}lcccc@{}}
\hline\hline
 & \multicolumn{2}{c}{Unsharp} & \multicolumn{2}{c}{PPM}\\
State & $N=2$ & $N=3$ & $N=2$ & $N=3$\\
\hline
TMSV & $6.8\%$ $(0.4)$ & $0.27\%$ $(0.9)$ & $2.0\%$ $(1.9)$ & $0.014\%$ $(4.1)$\\
Asym. & $7.3\%$ $(1.5)$ & $0.32\%$ $(1.9)$ & $2.4\%$ $(2.5)$ & none\\
Sym. & $7.8\%$ $(0.45)$ & $0.37\%$ $(0.8)$ & $2.3\%$ $(1.2)$ & none\\
ECS & $17\%$ $(1.2)$ & $1.2\%$ $(1.01)$ & $2.3\%$ $(1.03)$ & none\\
\hline\hline
\end{tabular*}
\end{table}

This degradation is specific to the photon-number pseudospins of
multiphoton fields. In the single-photon spatial-parity realization of
Sec.~\ref{subsec:spatial_parity_realization}, a lost photon removes the
whole event, so that under fair sampling, loss lowers the coincidence rate
and opens the detection loophole without changing the conditional
correlations, as noted in Sec.~\ref{subsec:experimental_source}. Loss
inside the sequential measurement stages, and detector inefficiency, call
for a comprehensive separate treatment using a channel-specific model of each stage.

\begin{table*}[t]
\centering
\footnotesize
\renewcommand{\arraystretch}{1.3}
\caption{\small\justifying Sequential CHSH sharing: this work compared with the known qubit results. ``Resource'' refers to the shared bipartite state, ``scaling with $N$'' refers to how the condition for $N$ sequential violations tightens with the target length.}
\label{tab:qubit_comparison}
\begin{tabular*}{\textwidth}{@{\extracolsep{\fill}}p{0.12\textwidth}p{0.16\textwidth}p{0.17\textwidth}p{0.23\textwidth}p{0.25\textwidth}@{}}
\hline\hline
\raggedright & \raggedright Mal \emph{et al.}~\cite{Mal2016} & \raggedright Brown \& Colbeck~\cite{BrownColbeck2020} & \raggedright Steffinlongo \& Tavakoli~\cite{SteffinlongoTavakoli2022}; Sasmal \emph{et al.}~\cite{SasmalKanjilalPan2024} & \raggedright This work \tabularnewline
\hline
\raggedright Resource & \raggedright maximally entangled qubit pair & \raggedright any pure entangled qubit pair & \raggedright maximally entangled~\cite{SteffinlongoTavakoli2022} and partially entangled~\cite{SasmalKanjilalPan2024} pure qubit pair & \raggedright TMSV, photon-subtracted states, ECS \tabularnewline
\raggedright Bob's measurement & \raggedright unsharp (equal $\eta$) & \raggedright unsharp (Kraus/L\"uders), tunable $\eta_k$ & \raggedright sharp projective $+$ local randomness $\gamma_k$ & \raggedright two protocols, unsharp and PPM \tabularnewline
\raggedright Sharing limit & \raggedright at most 2 Bobs & \raggedright unbounded & \raggedright 2 Bobs~\cite{SteffinlongoTavakoli2022}; unbounded~\cite{SasmalKanjilalPan2024} & \raggedright unsharp: unbounded for all four states (Thm.~\ref{thm:unbounded_cv_unsharp}); PPM: unbounded for the TMSV with growing squeezing (Thm.~\ref{thm:ppm_unbounded_cv}), at most two for the other states with the measurement directions used here \tabularnewline
\raggedright State dependence & \raggedright none (fixed state) & \raggedright concurrence $C$ & \raggedright none / concurrence $C$ & \raggedright $\kappa_\rho,m_\rho$: squeezing, subtraction, amplitude \tabularnewline
\raggedright Scaling with $N$ & \raggedright not applicable & \raggedright admissible angle shrinks double-exponentially & \raggedright not applicable / required concurrence approaches unity exponentially & \raggedright double-exp.\ angle (unsharp); $m_\rho<2^{1-N}$ for TMSV PPM (Thm.~\ref{thm:ppm_unbounded_cv}); at most two for $m_\rho=0$ \tabularnewline
\hline\hline
\end{tabular*}
\end{table*}

\section{Conclusions}
\label{sec:conclusion}

In this work we set out to ask whether the Bell nonlocality of a continuous-variable state can be recycled by a chain of independent observers. A related issue arises as to what, if anything, the continuous-variable structure adds to the qubit picture. Photon-number pseudospin observables make the question tractable, because they obey the Pauli algebra on every parity doublet and therefore see a CV state through an effective two-qubit state. The measurement mechanisms that allow sequential sharing for qubits carry over unchanged. What is genuinely continuous-variable lies elsewhere, in which effective states physical resources actually reach, at what energy, and how robustly. Table~\ref{tab:qubit_comparison} places our results alongside the qubit results they build on.

The first message is that energy, rather than dimension, sets the budget for recycling nonlocality. With unsharp measurements every nonzero transverse pseudospin correlation supports an arbitrarily long chain of violations, for Gaussian and non-Gaussian resources alike, provided one pseudospin direction is perfectly correlated, as Eq.~\eqref{eq:depth_bound} makes precise. With sharp measurements assisted by local randomness, the two-mode squeezed vacuum supports a chain whose length grows only logarithmically with its mean photon number, Eq.~\eqref{eq:tmsv_ppm_r_threshold}. This link between the number of observers and the energy of the source has no counterpart for a qubit pair, whose Schmidt angle can be chosen at no cost.

The second message is counterintuitive. Non-Gaussianity, which is widely regarded as a resource for CV quantum information, does not increase the number of sequential observers in the absence of loss. Photon subtraction enhances entanglement and lowers the local polarization, yet it moves the effective two-qubit state away from purity, and both photon-subtracted states are limited to two sequential observers in the projective protocol studied here (Appendix~\ref{app:ppm_third}). The entangled coherent state, which has no local polarization, is limited to two observers as well, and at fixed mean photon number the Gaussian TMSV gives the longest chains. What controls sequential sharing is how correlations and local polarization are distributed over the parity sectors of the state, not whether the state is Gaussian.

Two further results have no analogue in finite dimensions. Heralded truncation to finitely many photon-number doublets leaves the conditional correlations of the TMSV exactly unchanged and turns the entangled coherent state, projected onto its lowest doublet, into an exact pseudospin singlet, so that the strength of a conditional violation can be traded against the probability of preparing the resource. Photon loss, in turn, degrades the perfect parity correlation at a rate fixed by the photon-number distribution of the transmitted mode, Eq.~\eqref{eq:loss_generating}. As a result, stronger squeezing makes a sequential chain more fragile, and a loss of one percent already limits it to a few observers. What protects a chain against loss is not non-Gaussianity as such but a strong pseudospin correlation carried by few photons in the lossy mode. The entangled coherent state near its single-photon limit meets this condition best, combining a nearly perfect transverse correlation with half a photon in Bob's mode, and it keeps two unsharp violations under about $17\%$ loss, whereas a photon-subtracted state at equal energy gains little or nothing over the TMSV. Together with the visibility analysis, which favours the unsharp protocol and two sequential observers as a first experimental target, these results show that sequential Bell tests in CV systems probe the robustness of parity correlations as much as their strength. This makes sequential sharing a sensitive benchmark for squeezed-light sources and parity-resolved detection, and a natural tool for assessing how often entanglement distributed through a CV quantum network can be reused before it must be replenished.

Our work opens the way to several natural extensions. One is to find the optimal sequential strategy for CV states, beyond the fixed measurement assignments studied here, and to establish whether any strategy allows a non-Gaussian resource to support more than two observers under projective measurements, or improves on the logarithmic energy scaling of the TMSV. Another is to recycle nonlocality with genuinely CV measurements, such as displaced parity or binned homodyne detection, which would bring sequential tests closer to standard optical practice. Two-sided and network scenarios built on multimode Gaussian states, together with sequential sharing of CV steering and entanglement, form a third direction, where the energy and loss scalings found here are expected to shape how many parties a single source can serve. Finally, the same framework invites applications such as sequential randomness certification and self-testing with squeezed light, and protocols that counter loss, for instance through noiseless amplification or entanglement distillation before the chain begins.

\section*{Acknowledgments}
SC acknowledges Pritam Roy for useful discussions.

\section*{Data and code availability}
No external data were used in this work. All numerical results, tables, and figures were generated with a self-contained Jupyter notebook, which is openly available on GitHub~\cite{CodeRepo}.
 
\appendix
\onecolumngrid

\begin{center}
\Large{APPENDIX}
\end{center}
 
\section{Pseudospin correlations of the continuous-variable resources}
\label{app:state_derivations}

This appendix gives the derivations behind Table~\ref{tab:state_summary} and Table~\ref{tab:truncation_summary}, one algebraic step at a time.
 
We first record, once and for all, how the pseudospin operators of Eq.~\eqref{eq:pseudospin_def} act on individual Fock states, since every derivation below is repeated bookkeeping with these three rules. For offset $q$ and non-negative integers $n,n'$, the matrix elements of $s_x^{(q)}$ are
\begin{align}
&\bra{n}s_x^{(q)}\ket{n'}
\nonumber\\
&\quad=
\begin{cases}
1, & \{n,n'\}=\{2\ell+q,\,2\ell+q+1\},\\[2pt]
& \text{some } \ell\geq0,\\[2pt]
0, & \text{otherwise}.
\end{cases}
\label{eq:app_sx_element}
\end{align}
In words, $s_x^{(q)}$ connects the two Fock states inside a doublet, and annihilates everything else. The operator $s_y^{(q)}$ obeys the same selection rule, with an extra factor of $i$ and a sign fixed by the order of the two indices,
\begin{align}
&\bra{2\ell+q}s_y^{(q)}\ket{2\ell+q+1}
\nonumber\\
&\quad=
-\bra{2\ell+q+1}s_y^{(q)}\ket{2\ell+q}
\nonumber\\
&\quad=
i,
\label{eq:app_sy_element}
\end{align}
while $s_z^{(q)}$ is diagonal, assigning opposite signs to the two members of each doublet,
\begin{equation}
\bra{n}s_z^{(q)}\ket{n}
=
(-1)^{n-q+1},
\qquad n\geq q.
\label{eq:app_sz_element}
\end{equation}
Equation~\eqref{eq:app_sz_element} assigns eigenvalue $-1$ to the lower member of a doublet, $n=2\ell+q$, and eigenvalue $+1$ to the upper member, $n=2\ell+q+1$. Because of Eq.~\eqref{eq:app_sx_element}, every transverse pseudospin correlation computed below reduces to a sum, over doublets, of products of two Fock-amplitude coefficients; because of Eq.~\eqref{eq:app_sz_element}, every local polarization reduces to an alternating sum of Fock-state probabilities. Keeping these two reductions in mind makes every derivation that follows a matter of evaluating one specific series.
 
\subsection{Two-mode squeezed vacuum}
\label{app:derivation_tmsv}
 
Consider the TMSV of Eq.~\eqref{eq:tmsv_state}, $\ket{\zeta_\lambda}=\sqrt{1-\lambda^2}\sum_n\lambda^n\ket{n,n}$, with offsets $q_A=q_B=0$. By definition, the transverse pseudospin correlation is the expectation value
\begin{equation}
\kappa_\zeta
=
\bra{\zeta_\lambda}s_x^{(0)}\otimes s_x^{(0)}\ket{\zeta_\lambda}.
\label{eq:app_tmsv_kappa_def}
\end{equation}
Inserting the Fock expansion of $\ket{\zeta_\lambda}$ turns this into a double sum over the photon numbers $n$ and $n'$ appearing in the ket and the bra,
\begin{equation}
\kappa_\zeta
=
(1-\lambda^2)
\sum_{n=0}^{\infty}
\sum_{n'=0}^{\infty}
\lambda^{n+n'}
\bra{n}s_x^{(0)}\ket{n'}
\bra{n}s_x^{(0)}\ket{n'},
\label{eq:app_tmsv_kappa_doublesum}
\end{equation}
where the two identical factors $\bra{n}s_x^{(0)}\ket{n'}$ come from the action of $s_x^{(0)}$ on mode $A$ and on mode $B$, both evaluated at the same $(n,n')$ because the TMSV only contains diagonal terms $\ket{n,n}$. By the selection rule Eq.~\eqref{eq:app_sx_element}, a term in Eq.~\eqref{eq:app_tmsv_kappa_doublesum} survives only when $n,n'$ belong to the same doublet, that is, $(n,n')=(2m,2m+1)$ or $(n,n')=(2m+1,2m)$ for some $m\geq0$; in either case both matrix elements equal $1$, so the double sum collapses to a single sum over $m$, with the two cases contributing equally,
\begin{align}
\kappa_\zeta
&=
(1-\lambda^2)
\sum_{m=0}^{\infty}
\left(
\lambda^{4m+1}
+
\lambda^{4m+1}
\right)
\nonumber\\
&=
2(1-\lambda^2)
\sum_{m=0}^{\infty}
\lambda^{4m+1}.
\label{eq:app_tmsv_kappa_sum}
\end{align}
The remaining series is geometric in $\lambda^4$,
\begin{equation}
\sum_{m=0}^{\infty}\lambda^{4m}
=
\frac{1}{1-\lambda^4},
\qquad |\lambda|<1,
\label{eq:app_geometric_series}
\end{equation}
and substituting Eq.~\eqref{eq:app_geometric_series} into Eq.~\eqref{eq:app_tmsv_kappa_sum} gives
\begin{equation}
\kappa_\zeta
=
\frac{2\lambda(1-\lambda^2)}{1-\lambda^4}.
\label{eq:app_tmsv_kappa_pre}
\end{equation}
Factoring the denominator as $1-\lambda^4=(1-\lambda^2)(1+\lambda^2)$ and cancelling the common factor $(1-\lambda^2)$ gives the closed form quoted in Eq.~\eqref{eq:tmsv_kappa},
\begin{equation}
\kappa_\zeta
=
\frac{2\lambda}{1+\lambda^2}.
\label{eq:app_tmsv_kappa_final}
\end{equation}
 
We now turn to the local polarization $m_\zeta$. Since the TMSV only contains terms $\ket{n,n}$, tracing out mode $B$ leaves mode $A$ diagonal in the Fock basis,
\begin{equation}
\rho_A
=
\operatorname{Tr}_B\ket{\zeta_\lambda}\bra{\zeta_\lambda}
=
(1-\lambda^2)
\sum_{n=0}^{\infty}
\lambda^{2n}
\ket{n}\bra{n}.
\label{eq:app_tmsv_rhoA}
\end{equation}
The local polarization is the expectation value of $s_z^{(0)}$ in this state,
\begin{equation}
m_\zeta
=
\operatorname{Tr}\!\left[\rho_A\,s_z^{(0)}\right]
=
(1-\lambda^2)
\sum_{n=0}^{\infty}
\lambda^{2n}
\bra{n}s_z^{(0)}\ket{n}.
\label{eq:app_tmsv_m_def}
\end{equation}
Using Eq.~\eqref{eq:app_sz_element} with $q=0$, so that $\bra{n}s_z^{(0)}\ket{n}=(-1)^{n+1}$, this becomes an alternating series,
\begin{equation}
m_\zeta
=
-(1-\lambda^2)
\sum_{n=0}^{\infty}
\left(-\lambda^2\right)^{n}.
\label{eq:app_tmsv_m_series}
\end{equation}
This sum is again geometric, with ratio $-\lambda^2$,
\begin{equation}
\sum_{n=0}^{\infty}\left(-\lambda^2\right)^{n}
=
\frac{1}{1+\lambda^2},
\label{eq:app_alt_geometric_series}
\end{equation}
so that Eq.~\eqref{eq:app_tmsv_m_series} gives, taking $m_\zeta$ to be the non-negative magnitude of the polarization,
\begin{equation}
m_\zeta
=
\frac{1-\lambda^2}{1+\lambda^2},
\label{eq:app_tmsv_m_final}
\end{equation}
which is Eq.~\eqref{eq:tmsv_m}. Finally, we verify the Bloch-sphere identity of Eq.~\eqref{eq:tmsv_effective_bloch_identity}. Squaring and adding Eqs.~\eqref{eq:app_tmsv_kappa_final} and~\eqref{eq:app_tmsv_m_final} gives
\begin{equation}
\kappa_\zeta^2+m_\zeta^2
=
\frac{(2\lambda)^2+(1-\lambda^2)^2}{(1+\lambda^2)^2}
=
\frac{1+2\lambda^2+\lambda^4}{(1+\lambda^2)^2},
\label{eq:app_tmsv_bloch_step1}
\end{equation}
and since the numerator is the perfect square $(1+\lambda^2)^2$,
\begin{equation}
\kappa_\zeta^2+m_\zeta^2
=
\frac{(1+\lambda^2)^2}{(1+\lambda^2)^2}
=
1
\label{eq:app_tmsv_bloch_final}
\end{equation}
for every value of $\lambda$: the TMSV saturates the pure-qubit relation exactly, which is why it plays such a distinguished role throughout the paper.
 
\subsection{Photon-subtracted squeezed states}
\label{app:derivation_ps}
 
\subsubsection{Three auxiliary series identities}
 
Both photon-subtracted states require weighted geometric sums that go beyond the plain series of Eq.~\eqref{eq:app_geometric_series}, so we derive the three identities we need before putting them to use. Differentiating the geometric series $\sum_{n=0}^\infty x^n=1/(1-x)$ once, after multiplying by $x$ to keep the result a power series, gives
\begin{equation}
\sum_{n=0}^{\infty}nx^{n}
=
x\frac{d}{dx}\left[\frac{1}{1-x}\right]
=
\frac{x}{(1-x)^2},
\label{eq:app_series_nx}
\end{equation}
and repeating the same step starting from Eq.~\eqref{eq:app_series_nx} gives
\begin{equation}
\sum_{n=0}^{\infty}n^2x^{n}
=
x\frac{d}{dx}\left[\frac{x}{(1-x)^2}\right]
=
\frac{x(1+x)}{(1-x)^3}.
\label{eq:app_series_n2x}
\end{equation}
Combining Eq.~\eqref{eq:app_series_nx} with $\sum_nx^n=1/(1-x)$ gives the first identity we need,
\begin{equation}
\sum_{n=0}^{\infty}(n+1)x^{n}
=
\frac{x}{(1-x)^2}+\frac{1}{1-x}
=
\frac{1}{(1-x)^2}.
\label{eq:app_series_n1}
\end{equation}
Expanding $(n+1)^2=n^2+2n+1$ and combining Eqs.~\eqref{eq:app_series_nx} and~\eqref{eq:app_series_n2x} with $\sum_nx^n=1/(1-x)$ over the common denominator $(1-x)^3$ gives the second,
\begin{align}
&\sum_{n=0}^{\infty}(n+1)^2x^{n}
\nonumber\\
&\quad=
\frac{x(1+x)+2x(1-x)+(1-x)^2}{(1-x)^3}
\nonumber\\
&\quad=
\frac{1+x}{(1-x)^3}.
\label{eq:app_series_n1sq}
\end{align}
Finally, expanding $(2m+1)(2m+2)=4m^2+6m+2$ and again combining Eqs.~\eqref{eq:app_series_nx} and~\eqref{eq:app_series_n2x}, now with summation index $m$, over the common denominator $(1-x)^3$ gives the third identity, needed below for the symmetrically subtracted state,
\begin{align}
&\sum_{m=0}^{\infty}(2m+1)(2m+2)x^{m}
\nonumber\\
&\quad=
\frac{4x(1+x)+6x(1-x)+2(1-x)^2}{(1-x)^3}
\nonumber\\
&\quad=
\frac{2(1+3x)}{(1-x)^3}.
\label{eq:app_series_odd}
\end{align}
We use Eqs.~\eqref{eq:app_series_n1} and~\eqref{eq:app_series_odd} with $x=\lambda^2$ or $x=\lambda^4$ for transverse correlations and heralding probabilities below, and Eqs.~\eqref{eq:app_series_n1} and~\eqref{eq:app_series_n1sq} with $x=-\lambda^2$ for the corresponding local polarizations.
 
\subsubsection{Asymmetric subtraction}
 
The asymmetrically subtracted state of Eq.~\eqref{eq:asym_ps_state} is $\ket{\xi_1}=\sum_nc_n\ket{n+1,n}$, with amplitudes
\begin{equation}
c_n
=
(1-\lambda^2)\lambda^n\sqrt{n+1},
\label{eq:app_asym_cn}
\end{equation}
mode $A$ carrying offset $q_A=1$ and mode $B$ carrying offset $q_B=0$. The transverse correlation is
\begin{align}
\kappa_{\xi_1}
=
\bra{\xi_1}s_x^{(1)}\otimes s_x^{(0)}\ket{\xi_1}
=
\sum_{n,n'=0}^{\infty}
c_nc_{n'}
\bra{n+1}s_x^{(1)}\ket{n'+1}
\bra{n}s_x^{(0)}\ket{n'},
\label{eq:app_asym_kappa_def}
\end{align}
the sum running over the label $n$ used in $\ket{\xi_1}$, with mode $A$ carrying photon number $n+1$ and mode $B$ carrying $n$. By Eq.~\eqref{eq:app_sx_element}, the mode-$A$ factor is nonzero only when $\{n+1,n'+1\}$ is an offset-$1$ doublet, that is, $\{n,n'\}=\{2m+1,2m+2\}$ for some $m$, while the mode-$B$ factor is nonzero only when $\{n,n'\}$ is an offset-$0$ doublet, $\{n,n'\}=\{2m',2m'+1\}$; both conditions hold together only for $(n,n')=(2m,2m+1)$ or $(2m+1,2m)$, so the double sum again collapses,
\begin{align}
\kappa_{\xi_1}
&=
\sum_{m=0}^\infty\left(c_{2m}c_{2m+1}+c_{2m+1}c_{2m}\right)
=
2\sum_{m=0}^{\infty}
c_{2m}c_{2m+1}.
\label{eq:app_asym_kappa_sum}
\end{align}
Substituting Eq.~\eqref{eq:app_asym_cn} into Eq.~\eqref{eq:app_asym_kappa_sum} and collecting powers of $\lambda$ gives the result quoted in Eq.~\eqref{eq:asym_kappa_m},
\begin{align}
\kappa_{\xi_1}
&=
2(1-\lambda^2)^2
\sum_{m=0}^{\infty}
\lambda^{2m}\sqrt{2m+1}\;\lambda^{2m+1}\sqrt{2m+2}
\nonumber\\
&\quad=
2\lambda(1-\lambda^2)^2
\sum_{m=0}^{\infty}
\lambda^{4m}\sqrt{(2m+1)(2m+2)}.
\label{eq:app_asym_kappa_final}
\end{align}
Unlike the TMSV sum, the factor $\sqrt{(2m+1)(2m+2)}$ is not a pure power of $\lambda^4$, so the series in Eq.~\eqref{eq:app_asym_kappa_final} does not reduce to elementary functions of $\lambda$; we leave it as an infinite sum, to be evaluated numerically once $\lambda$ is fixed.
 
For the local polarization, tracing $\ket{\xi_1}\bra{\xi_1}$ over mode $B$ leaves mode $A$ diagonal in the shifted basis $\{\ket{n+1}\}$,
\begin{align}
\rho_A
&=
\sum_{n=0}^{\infty}
c_n^2
\ket{n+1}\bra{n+1}
\nonumber\\
&=
(1-\lambda^2)^2
\sum_{n=0}^{\infty}
(n+1)\lambda^{2n}
\ket{n+1}\bra{n+1}.
\label{eq:app_asym_rhoA}
\end{align}
Since $s_z^{(1)}$ assigns $(-1)^{n+1}$ to $\ket{n+1}$ by Eq.~\eqref{eq:app_sz_element}, the local polarization is
\begin{align}
m_{\xi_1}
&=
\left|
(1-\lambda^2)^2
\sum_{n=0}^{\infty}
(-1)^{n+1}(n+1)\lambda^{2n}
\right|
\nonumber\\
&=
(1-\lambda^2)^2
\left|
\sum_{n=0}^{\infty}
(n+1)(-\lambda^2)^n
\right|.
\label{eq:app_asym_m_def}
\end{align}
Applying the auxiliary identity Eq.~\eqref{eq:app_series_n1} with $x=-\lambda^2$,
\begin{equation}
\sum_{n=0}^{\infty}(n+1)(-\lambda^2)^n
=
\frac{1}{(1+\lambda^2)^2},
\label{eq:app_asym_m_series}
\end{equation}
turns Eq.~\eqref{eq:app_asym_m_def} into
\begin{equation}
m_{\xi_1}
=
\frac{(1-\lambda^2)^2}{(1+\lambda^2)^2}
=
\left(\frac{1-\lambda^2}{1+\lambda^2}\right)^{\!2},
\label{eq:app_asym_m_final}
\end{equation}
which is Eq.~\eqref{eq:asym_kappa_m}. Comparing with Eq.~\eqref{eq:app_tmsv_m_final} shows $m_{\xi_1}=m_\zeta^2$: removing a single photon from Bob's mode squares the TMSV's local polarization.
 
\subsubsection{Symmetric subtraction}
 
The symmetrically subtracted state of Eq.~\eqref{eq:sym_ps_state} is $\ket{\xi_2}=\sum_nc_n\ket{n,n}$, again with $q_A=q_B=0$, but with amplitudes
\begin{equation}
c_n
=
(1-\lambda^2)
\sqrt{\frac{1-\lambda^2}{1+\lambda^2}}\,
(n+1)\lambda^n.
\label{eq:app_sym_cn}
\end{equation}
Because $\ket{\xi_2}$ has the same $\ket{n,n}$ structure as the TMSV, the pairing argument that produced Eq.~\eqref{eq:app_tmsv_kappa_sum} applies without modification,
\begin{equation}
\kappa_{\xi_2}
=
2\sum_{m=0}^{\infty}
c_{2m}c_{2m+1}.
\label{eq:app_sym_kappa_sum}
\end{equation}
Substituting Eq.~\eqref{eq:app_sym_cn} and writing $A^2=(1-\lambda^2)^3/(1+\lambda^2)$ for the squared normalization prefactor,
\begin{align}
\kappa_{\xi_2}
&=
2A^2
\sum_{m=0}^{\infty}
(2m+1)\lambda^{2m}\,(2m+2)\lambda^{2m+1}
\nonumber\\
&=
2\lambda A^2
\sum_{m=0}^{\infty}
(2m+1)(2m+2)\lambda^{4m}.
\label{eq:app_sym_kappa_sub}
\end{align}
The remaining sum is exactly Eq.~\eqref{eq:app_series_odd} with $x=\lambda^4$,
\begin{equation}
\sum_{m=0}^{\infty}
(2m+1)(2m+2)\lambda^{4m}
=
\frac{2\left(1+3\lambda^4\right)}{\left(1-\lambda^4\right)^3},
\label{eq:app_sym_kappa_series}
\end{equation}
so that Eq.~\eqref{eq:app_sym_kappa_sub} becomes
\begin{equation}
\kappa_{\xi_2}
=
\frac{4\lambda A^2\left(1+3\lambda^4\right)}{\left(1-\lambda^4\right)^3}
=
\frac{4\lambda(1-\lambda^2)^3\left(1+3\lambda^4\right)}{(1+\lambda^2)\left(1-\lambda^4\right)^3}.
\label{eq:app_sym_kappa_pre}
\end{equation}
Writing $(1-\lambda^4)^3=(1-\lambda^2)^3(1+\lambda^2)^3$ and cancelling the common factor $(1-\lambda^2)^3$ gives the closed form quoted in Eq.~\eqref{eq:sym_kappa_m},
\begin{equation}
\kappa_{\xi_2}
=
\frac{4\lambda\left(1+3\lambda^4\right)}{(1+\lambda^2)^4}.
\label{eq:app_sym_kappa_final}
\end{equation}
 
For the local polarization, tracing over mode $B$ leaves
\begin{equation}
\rho_A
=
\frac{(1-\lambda^2)^3}{1+\lambda^2}
\sum_{n=0}^{\infty}
(n+1)^2\lambda^{2n}
\ket n\bra n,
\label{eq:app_sym_rhoA}
\end{equation}
and, since $s_z^{(0)}$ assigns $(-1)^{n+1}$ to $\ket n$,
\begin{equation}
m_{\xi_2}
=
\frac{(1-\lambda^2)^3}{1+\lambda^2}
\left|
\sum_{n=0}^{\infty}
(n+1)^2(-\lambda^2)^n
\right|.
\label{eq:app_sym_m_def}
\end{equation}
Applying Eq.~\eqref{eq:app_series_n1sq} with $x=-\lambda^2$,
\begin{equation}
\sum_{n=0}^{\infty}(n+1)^2(-\lambda^2)^n
=
\frac{1-\lambda^2}{(1+\lambda^2)^3},
\label{eq:app_sym_m_series}
\end{equation}
turns Eq.~\eqref{eq:app_sym_m_def} into
\begin{equation}
m_{\xi_2}
=
\frac{(1-\lambda^2)^3}{1+\lambda^2}\cdot\frac{1-\lambda^2}{(1+\lambda^2)^3}
=
\left(\frac{1-\lambda^2}{1+\lambda^2}\right)^{\!4}
=
m_{\xi_1}^2,
\label{eq:app_sym_m_final}
\end{equation}
which is Eq.~\eqref{eq:sym_kappa_m}: symmetric subtraction, which removes one photon from each arm, compounds the effect of a single asymmetric subtraction on the local marginal, squaring $m_{\xi_1}$ exactly as $m_{\xi_1}$ itself is squared $m_\zeta$.
 
\subsection{Entangled coherent state}
\label{app:derivation_ecs}
 
The ECS of Eq.~\eqref{eq:ECS_cat_basis} is $\ket{\mathrm{ECS}_\alpha}=\tfrac{1}{\sqrt2}(\ket{\alpha_-}\ket{\alpha_+}-\ket{\alpha_+}\ket{\alpha_-})$, built from the even and odd cat states $\ket{\alpha_\pm}$, with offsets $q_A=q_B=0$. Because $\ket{\alpha_\pm}$ are not themselves Fock states, we first derive their Fock-basis expansions, then use these to compute both $Q(\alpha)$ and the pseudospin correlations of the ECS.
 
\subsubsection{Fock expansion of the cat states and the overlap \texorpdfstring{$Q(\alpha)$}{Q(alpha)}}
 
A coherent state has the standard Fock expansion
\begin{equation}
\ket{\alpha}
=
e^{-\alpha^2/2}
\sum_{n=0}^{\infty}
\frac{\alpha^n}{\sqrt{n!}}
\ket{n},
\label{eq:app_coherent_fock}
\end{equation}
for real $\alpha$. Adding and subtracting $\ket{\alpha}$ and $\ket{-\alpha}$, the terms with $n$ of a given parity either double or cancel, since $(-\alpha)^n=\pm\alpha^n$ according to whether $n$ is even or odd,
\begin{align}
\ket{\alpha}+\ket{-\alpha}
&=
2e^{-\alpha^2/2}
\sum_{\ell=0}^{\infty}
\frac{\alpha^{2\ell}}{\sqrt{(2\ell)!}}
\ket{2\ell},
\nonumber\\
\ket{\alpha}-\ket{-\alpha}
&=
2e^{-\alpha^2/2}
\sum_{\ell=0}^{\infty}
\frac{\alpha^{2\ell+1}}{\sqrt{(2\ell+1)!}}
\ket{2\ell+1}.
\label{eq:app_cat_unnormalized}
\end{align}
Normalizing these two vectors by the prefactors already quoted above Eq.~\eqref{eq:ECS_cat_basis}, $\ket{\alpha_\pm}=\frac{(\ket\alpha\pm\ket{-\alpha})}{\sqrt{2(1\pm e^{-2\alpha^2})}}$, gives
\begin{align}
\ket{\alpha_+}
&=
C_+
\sum_{\ell=0}^{\infty}
\frac{\alpha^{2\ell}}{\sqrt{(2\ell)!}}
\ket{2\ell},
\qquad
\ket{\alpha_-}
=
C_-
\sum_{\ell=0}^{\infty}
\frac{\alpha^{2\ell+1}}{\sqrt{(2\ell+1)!}}
\ket{2\ell+1},
\label{eq:app_cat_normalized}
\end{align}
with normalization constants
\begin{align}
C_+
&=
\sqrt{\frac{2}{1+e^{-2\alpha^2}}}\,e^{-\alpha^2/2},
\qquad
C_-
=
\sqrt{\frac{2}{1-e^{-2\alpha^2}}}\,e^{-\alpha^2/2}.
\label{eq:app_cat_normalization_constants}
\end{align}
The prefactors simplify using hyperbolic functions: multiplying and dividing by $e^{\alpha^2}$,
\begin{equation}
C_+^2
=
\frac{2e^{-\alpha^2}}{1+e^{-2\alpha^2}}
=
\frac{2}{e^{\alpha^2}+e^{-\alpha^2}}
=
\frac{1}{\cosh(\alpha^2)},
\label{eq:app_Cplus_squared}
\end{equation}
and, by the same manipulation with a relative sign,
\begin{equation}
C_-^2
=
\frac{2}{e^{\alpha^2}-e^{-\alpha^2}}
=
\frac{1}{\sinh(\alpha^2)}.
\label{eq:app_Cminus_squared}
\end{equation}
Equation~\eqref{eq:app_cat_normalized} makes the parity structure used throughout the paper explicit: $\ket{\alpha_+}$ is a superposition of even Fock states only, while $\ket{\alpha_-}$ is a superposition of odd Fock states only.
 
We can now derive the parity-flip overlap $Q(\alpha)=\bra{\alpha_+}s_x^{(0)}\ket{\alpha_-}$ of Eq.~\eqref{eq:ECS_Q}. Applying $s_x^{(0)}$ to $\ket{\alpha_-}$ shifts every odd Fock state down by one, $s_x^{(0)}\ket{2\ell+1}=\ket{2\ell}$, by Eq.~\eqref{eq:app_sx_element},
\begin{equation}
s_x^{(0)}\ket{\alpha_-}
=
C_-
\sum_{\ell=0}^{\infty}
\frac{\alpha^{2\ell+1}}{\sqrt{(2\ell+1)!}}
\ket{2\ell}.
\label{eq:app_sx_on_alpha_minus}
\end{equation}
Taking the overlap with $\bra{\alpha_+}$ then picks out the matching even Fock states from Eq.~\eqref{eq:app_cat_normalized},
\begin{align}
Q(\alpha)
&=
\bra{\alpha_+}s_x^{(0)}\ket{\alpha_-}
=
C_+C_-
\sum_{\ell=0}^{\infty}
\frac{\alpha^{4\ell+1}}{\sqrt{(2\ell)!(2\ell+1)!}},
\label{eq:app_Q_prefactor}
\end{align}
and, using Eqs.~\eqref{eq:app_Cplus_squared} and~\eqref{eq:app_Cminus_squared}, the prefactor is simply
\begin{equation}
C_+C_-
=
\frac{1}{\sqrt{\cosh(\alpha^2)\sinh(\alpha^2)}},
\label{eq:app_Q_prefactor_final}
\end{equation}
so that Eq.~\eqref{eq:app_Q_prefactor} reproduces Eq.~\eqref{eq:ECS_Q} exactly,
\begin{equation}
Q(\alpha)
=
\frac{1}{\sqrt{\cosh(\alpha^2)\sinh(\alpha^2)}}
\sum_{\ell=0}^{\infty}
\frac{\alpha^{4\ell+1}}{\sqrt{(2\ell)!(2\ell+1)!}}.
\label{eq:app_Q_final}
\end{equation}
 
\subsubsection{Transverse correlation}
 
We now evaluate the quantity entering $\kappa_{\mathrm{ECS}}$, $\bra{\mathrm{ECS}_\alpha}s_x^{(0)}\otimes s_x^{(0)}\ket{\mathrm{ECS}_\alpha}$, directly from the definition $\ket{\mathrm{ECS}_\alpha}=\tfrac1{\sqrt2}(\ket{\alpha_-}_A\ket{\alpha_+}_B-\ket{\alpha_+}_A\ket{\alpha_-}_B)$. Applying $s_x^{(0)}\otimes s_x^{(0)}$ and taking the overlap produces four terms,
\begin{align}
\bra{\mathrm{ECS}_\alpha}s_x^{(0)}\otimes s_x^{(0)}\ket{\mathrm{ECS}_\alpha}
= \quad &
\tfrac12
\Big[
\bra{\alpha_-}s_x^{(0)}\ket{\alpha_-}
\bra{\alpha_+}s_x^{(0)}\ket{\alpha_+}
-
\bra{\alpha_-}s_x^{(0)}\ket{\alpha_+}
\bra{\alpha_+}s_x^{(0)}\ket{\alpha_-}
\nonumber\\
&-
\bra{\alpha_+}s_x^{(0)}\ket{\alpha_-}
\bra{\alpha_-}s_x^{(0)}\ket{\alpha_+}
+
\bra{\alpha_+}s_x^{(0)}\ket{\alpha_+}
\bra{\alpha_-}s_x^{(0)}\ket{\alpha_-}
\Big].
\label{eq:app_ecs_four_terms}
\end{align}
Because $s_x^{(0)}$ changes photon-number parity while $\ket{\alpha_+}$ and $\ket{\alpha_-}$ have definite, opposite parity, the two diagonal overlaps vanish identically,
\begin{equation}
\bra{\alpha_+}s_x^{(0)}\ket{\alpha_+}
=
\bra{\alpha_-}s_x^{(0)}\ket{\alpha_-}
=
0,
\label{eq:app_ecs_diagonal_vanish}
\end{equation}
so the first and fourth terms of Eq.~\eqref{eq:app_ecs_four_terms} drop out. The two remaining cross terms are both equal to $Q(\alpha)$, by Eq.~\eqref{eq:app_Q_final} and the Hermiticity of $s_x^{(0)}$ for real $\alpha$,
\begin{equation}
\bra{\alpha_-}s_x^{(0)}\ket{\alpha_+}
=
\bra{\alpha_+}s_x^{(0)}\ket{\alpha_-}
=
Q(\alpha),
\label{eq:app_ecs_cross_terms}
\end{equation}
so Eq.~\eqref{eq:app_ecs_four_terms} reduces to
\begin{align}
&\bra{\mathrm{ECS}_\alpha}s_x^{(0)}\otimes s_x^{(0)}\ket{\mathrm{ECS}_\alpha}
=
-\tfrac12\left[Q^2(\alpha)+Q^2(\alpha)\right]
=
-Q^2(\alpha).
\label{eq:app_ecs_kappa_raw}
\end{align}
An identical computation, term by term, gives $\bra{\mathrm{ECS}_\alpha}s_y^{(0)}\otimes s_y^{(0)}\ket{\mathrm{ECS}_\alpha}=-Q^2(\alpha)$ as well, since $s_y^{(0)}$ obeys the same selection rule as $s_x^{(0)}$ up to the phases of Eq.~\eqref{eq:app_sy_element}, which cancel between the two cross terms. Both transverse correlations of the ECS therefore equal $-Q^2(\alpha)$; absorbing this common overall sign into a local relabeling of the pseudospin axes, exactly as is always allowed when bringing a correlation matrix to the canonical diagonal form of Eq.~\eqref{eq:state_specific_canonical_T}, gives the quantity quoted in the main text,
\begin{equation}
\kappa_{\mathrm{ECS}}(\alpha)
=
Q^2(\alpha).
\label{eq:app_ecs_kappa_final}
\end{equation}
 
\subsubsection{Local polarization}
 
Tracing $\ket{\mathrm{ECS}_\alpha}\bra{\mathrm{ECS}_\alpha}$ over mode $B$ leaves mode $A$ in an equal mixture of the two cat states,
\begin{equation}
\rho_A
=
\tfrac12\ket{\alpha_+}\bra{\alpha_+}
+
\tfrac12\ket{\alpha_-}\bra{\alpha_-},
\label{eq:app_ecs_rhoA}
\end{equation}
because the two terms of $\ket{\mathrm{ECS}_\alpha}$ are orthogonal on mode $B$. Since $\ket{\alpha_+}$ is a superposition of even Fock states, Eq.~\eqref{eq:app_sz_element} assigns it the eigenvalue $-1$ of $s_z^{(0)}$ exactly, and since $\ket{\alpha_-}$ is a superposition of odd Fock states, it is assigned $+1$,
\begin{equation}
\bra{\alpha_+}s_z^{(0)}\ket{\alpha_+}
=
-1,
\qquad
\bra{\alpha_-}s_z^{(0)}\ket{\alpha_-}
=
+1.
\label{eq:app_ecs_sz_eigen}
\end{equation}
Substituting Eq.~\eqref{eq:app_ecs_sz_eigen} into $m_{\mathrm{ECS}}=\operatorname{Tr}[\rho_As_z^{(0)}]$ gives
\begin{equation}
m_{\mathrm{ECS}}
=
\tfrac12(-1)+\tfrac12(+1)
=
0
\label{eq:app_ecs_m_final}
\end{equation}
identically, for every $\alpha$: because the two branches of $\rho_A$ carry exactly opposite, and exactly balanced, parity, their contributions to the local polarization cancel completely, independently of how close $\ket{\alpha_+}$ and $\ket{\alpha_-}$ are to being perfectly distinguishable.
 
\subsection{Heralded truncation}
\label{app:derivation_truncation}
 
We now derive the truncated quantities $p_n,\kappa_n,m_n$ that appear in Table~\ref{tab:truncation_summary} and in Sec.~\ref{sec:truncated}, first for the general class of states with a common photon-number structure, and then, separately, for the ECS, whose truncation does not fit that class.
 
\subsubsection{States of the form \texorpdfstring{$\ket\psi=\sum_rc_r\ket{r,r}$}{of number-correlated form}}
 
The TMSV and the symmetrically subtracted state both have the form $\ket\psi=\sum_{r=0}^\infty c_r\ket{r,r}$, with $q_A=q_B=0$. Truncating to the first $n$ doublets means projecting onto Fock numbers $r=0,1,\ldots,2n-1$ in both modes, using the projector $\Pi_n^{(0)}$ of Eq.~\eqref{eq:trunc_projector}. The unnormalized truncated state is simply the same series with the sum cut off,
\begin{equation}
\ket{\widetilde\psi_n}
=
(\Pi_n^{(0)}\otimes\Pi_n^{(0)})\ket\psi
=
\sum_{r=0}^{2n-1}
c_r
\ket{r,r},
\label{eq:app_trunc_state}
\end{equation}
and its squared norm is the heralding probability,
\begin{equation}
p_n
=
\braket{\widetilde\psi_n}{\widetilde\psi_n}
=
\sum_{r=0}^{2n-1}
c_r^2.
\label{eq:app_trunc_pn}
\end{equation}
The truncated transverse correlation is the same expectation value as before, now evaluated in the (unnormalized) truncated state and divided by $p_n$ to restore normalization,
\begin{equation}
\kappa_n
=
\frac{1}{p_n}
\bra{\widetilde\psi_n}
s_x^{(0)}\otimes s_x^{(0)}
\ket{\widetilde\psi_n}.
\label{eq:app_trunc_kappa_def}
\end{equation}
Because every doublet $(2\ell,2\ell+1)$ with $\ell=0,\ldots,n-1$ lies entirely within the truncated range $r=0,\ldots,2n-1$, the pairing argument of Eq.~\eqref{eq:app_tmsv_kappa_sum} applies unchanged inside $\ket{\widetilde\psi_n}$, restricted to $\ell=0,\ldots,n-1$,
\begin{equation}
\bra{\widetilde\psi_n}
s_x^{(0)}\otimes s_x^{(0)}
\ket{\widetilde\psi_n}
=
2
\sum_{\ell=0}^{n-1}
c_{2\ell}c_{2\ell+1},
\label{eq:app_trunc_kappa_numerator}
\end{equation}
so that, dividing by Eq.~\eqref{eq:app_trunc_pn},
\begin{equation}
\kappa_n
=
\frac{2\displaystyle\sum_{\ell=0}^{n-1}c_{2\ell}c_{2\ell+1}}{\displaystyle\sum_{r=0}^{2n-1}c_r^2}.
\label{eq:app_trunc_kappa_final}
\end{equation}
By the same reasoning applied to $s_z^{(0)}$, whose eigenvalues on the retained Fock states are unaffected by truncation,
\begin{equation}
m_n
=
\frac{\displaystyle\sum_{\ell=0}^{n-1}\left(c_{2\ell+1}^2-c_{2\ell}^2\right)}{\displaystyle\sum_{r=0}^{2n-1}c_r^2}.
\label{eq:app_trunc_m_final}
\end{equation}
Equations~\eqref{eq:app_trunc_kappa_final} and~\eqref{eq:app_trunc_m_final} are exactly Eq.~\eqref{eq:general_kappa_m_n}, and together they make explicit that the truncated state is a coherent direct sum of $n$ effective two-qubit sectors, $\ket{\chi_\ell}\propto c_{2\ell}\ket{00}+c_{2\ell+1}\ket{11}$, so that $\kappa_n$ and $m_n$ are weighted averages of the individual transverse correlations and polarizations of these sectors.
 
\subsubsection{Truncated two-mode squeezed vacuum}
 
For the TMSV, $c_r=\sqrt{1-\lambda^2}\,\lambda^r$, so $c_r^2=(1-\lambda^2)\lambda^{2r}$. The heralding probability follows from the finite geometric series $\sum_{r=0}^{M-1}x^r=(1-x^M)/(1-x)$, applied with $M=2n$ and $x=\lambda^2$,
\begin{align}
p_n^{(\zeta)}
&=
(1-\lambda^2)
\sum_{r=0}^{2n-1}
\lambda^{2r}
=
1-\lambda^{4n}.
\label{eq:app_tmsv_pn}
\end{align}
For the numerator of $\kappa_n^{(\zeta)}$, the same finite geometric series appears again,
\begin{align}
2\sum_{\ell=0}^{n-1}c_{2\ell}c_{2\ell+1}
&=
2\lambda(1-\lambda^2)
\sum_{\ell=0}^{n-1}
\lambda^{4\ell}
=
\frac{2\lambda\left(1-\lambda^{4n}\right)}{1+\lambda^2},
\label{eq:app_tmsv_trunc_kappa_num}
\end{align}
where the last step cancels $(1-\lambda^2)$ against the same factor in $1-\lambda^4$. Dividing Eq.~\eqref{eq:app_tmsv_trunc_kappa_num} by Eq.~\eqref{eq:app_tmsv_pn}, the factor $1-\lambda^{4n}$ common to numerator and denominator cancels exactly,
\begin{equation}
\kappa_n^{(\zeta)}
=
\frac{2\lambda\left(1-\lambda^{4n}\right)/(1+\lambda^2)}{1-\lambda^{4n}}
=
\frac{2\lambda}{1+\lambda^2},
\label{eq:app_tmsv_trunc_kappa}
\end{equation}
independently of $n$. The local polarization follows the same pattern: since $c_{2\ell+1}^2-c_{2\ell}^2=(1-\lambda^2)\lambda^{4\ell}(\lambda^2-1)=-(1-\lambda^2)^2\lambda^{4\ell}$, the numerator of Eq.~\eqref{eq:app_trunc_m_final} is
\begin{align}
\sum_{\ell=0}^{n-1}\left(c_{2\ell+1}^2-c_{2\ell}^2\right)
&=
-(1-\lambda^2)^2
\sum_{\ell=0}^{n-1}
\lambda^{4\ell}
=
-\frac{(1-\lambda^2)\left(1-\lambda^{4n}\right)}{1+\lambda^2},
\label{eq:app_tmsv_trunc_m_num}
\end{align}
and dividing by $p_n^{(\zeta)}=1-\lambda^{4n}$ again cancels this factor exactly, giving
\begin{equation}
m_n^{(\zeta)}
=
-\frac{1-\lambda^2}{1+\lambda^2},
\qquad
\left|m_n^{(\zeta)}\right|
=
\frac{1-\lambda^2}{1+\lambda^2},
\label{eq:app_tmsv_trunc_m}
\end{equation}
also independent of $n$. This exact cancellation is the algebraic reason, promised in Sec.~\ref{sec:truncated}, that truncating the TMSV changes only the heralding probability and never the conditional pseudospin correlations: every retained doublet of the TMSV carries an identical effective Schmidt ratio $c_{2\ell+1}/c_{2\ell}=\lambda$, so restricting the sum to fewer doublets rescales numerator and denominator by the same factor.
 
\subsubsection{A finite weighted sum}
 
The asymmetrically subtracted state does not have the $\ket{r,r}$ structure used above, and its heralding probability requires the finite sum $\sum_{k=0}^{M-1}(k+1)x^k$, which we now derive by subtracting the tail of the infinite series Eq.~\eqref{eq:app_series_n1} from the series itself. Splitting off the terms with $k\geq M$ and substituting $k=M+j$,
\begin{align}
&\sum_{k=0}^{\infty}(k+1)x^k
-
\sum_{k=0}^{M-1}(k+1)x^k
=
\sum_{j=0}^{\infty}(M+j+1)x^{M+j}
=
x^M
\sum_{j=0}^{\infty}(M+1+j)x^j.
\label{eq:app_finite_sum_split}
\end{align}
The remaining sum splits into two series already evaluated in Eqs.~\eqref{eq:app_series_nx} and~\eqref{eq:app_geometric_series},
\begin{align}
\sum_{j=0}^{\infty}(M+1+j)x^j
&=
(M+1)\sum_{j=0}^{\infty}x^j
+
\sum_{j=0}^{\infty}jx^j
=
\frac{M+1}{1-x}
+
\frac{x}{(1-x)^2},
\label{eq:app_finite_sum_tail}
\end{align}
which combines, over the common denominator $(1-x)^2$, to
\begin{align}
\sum_{j=0}^{\infty}(M+1+j)x^j
&=
\frac{(M+1)(1-x)+x}{(1-x)^2}
=
\frac{M+1-Mx}{(1-x)^2}.
\label{eq:app_finite_sum_tail_simplified}
\end{align}
Substituting Eq.~\eqref{eq:app_finite_sum_tail_simplified} into Eq.~\eqref{eq:app_finite_sum_split} and using $\sum_{k=0}^\infty(k+1)x^k=1/(1-x)^2$ from Eq.~\eqref{eq:app_series_n1} gives the finite sum we need,
\begin{align}
\sum_{k=0}^{M-1}(k+1)x^k
&=
\frac{1}{(1-x)^2}
-
\frac{x^M(M+1-Mx)}{(1-x)^2}
=
\frac{1-(M+1)x^M+Mx^{M+1}}{(1-x)^2}.
\label{eq:app_finite_sum_final}
\end{align}
 
\subsubsection{Truncated asymmetrically subtracted state}
 
For the asymmetrically subtracted state, $c_k=(1-\lambda^2)\lambda^k\sqrt{k+1}$, and truncating to the first $n$ doublets keeps the terms $k=0,\ldots,2n-1$ of $\ket{\xi_1}=\sum_kc_k\ket{k+1,k}$. The heralding probability is
\begin{equation}
p_n^{(a)}
=
\sum_{k=0}^{2n-1}
c_k^2
=
(1-\lambda^2)^2
\sum_{k=0}^{2n-1}
(k+1)\lambda^{2k},
\label{eq:app_asym_trunc_pn_def}
\end{equation}
and applying Eq.~\eqref{eq:app_finite_sum_final} with $M=2n$, $x=\lambda^2$ gives
\begin{align}
p_n^{(a)}
&=
(1-\lambda^2)^2\cdot
\frac{1-(2n+1)\lambda^{4n}+2n\lambda^{4n+2}}{(1-\lambda^2)^2}
=
1-(2n+1)\lambda^{4n}+2n\lambda^{4n+2},
\label{eq:app_asym_trunc_pn}
\end{align}
matching Table~\ref{tab:truncation_summary}. Beyond the heralding probability, no comparably compact closed form exists for $\kappa_n^{(a)}$ and $m_n^{(a)}$ at general $n$, since they involve truncated versions of the non-elementary sum in Eq.~\eqref{eq:app_asym_kappa_final}; they are readily evaluated numerically once $\lambda$ and $n$ are fixed. The single lowest doublet, $n=1$, is special, because it is an exact pure two-qubit state and admits closed forms. Keeping only $k=0,1$, so that $\ket{\widetilde\xi_1}=c_0\ket{1,0}+c_1\ket{2,1}$ with
\begin{equation}
c_0=1-\lambda^2,
\qquad
c_1=(1-\lambda^2)\lambda\sqrt2,
\label{eq:app_asym_n1_c}
\end{equation}
the heralding probability at $n=1$ is
\begin{equation}
p_1^{(a)}
=
c_0^2+c_1^2
=
(1-\lambda^2)^2\left(1+2\lambda^2\right),
\label{eq:app_asym_n1_pn}
\end{equation}
which agrees with Eq.~\eqref{eq:app_asym_trunc_pn} at $n=1$. The transverse correlation is
\begin{equation}
\kappa_1^{(a)}
=
\frac{2c_0c_1}{p_1^{(a)}}
=
\frac{2\sqrt2\,\lambda(1-\lambda^2)^2}{(1-\lambda^2)^2(1+2\lambda^2)}
=
\frac{2\sqrt2\,\lambda}{1+2\lambda^2},
\label{eq:app_asym_n1_kappa}
\end{equation}
and the local polarization is
\begin{align}
m_1^{(a)}
&=
\left| \frac{c_1^2-c_0^2}{p_1^{(a)}} \right|
=
\left| \frac{(1-\lambda^2)^2\left(2\lambda^2-1\right)}{(1-\lambda^2)^2(1+2\lambda^2)} \right|
=
\frac{\left| 2\lambda^2-1 \right|}{1+2\lambda^2},
\label{eq:app_asym_n1_m}
\end{align}
both matching the values quoted in Sec.~\ref{subsec:truncated_ppm}. Because $(2\sqrt2\lambda)^2+(2\lambda^2-1)^2=8\lambda^2+4\lambda^4-4\lambda^2+1=4\lambda^4+4\lambda^2+1=(1+2\lambda^2)^2$, these satisfy $(\kappa_1^{(a)})^2+(m_1^{(a)})^2=1$ exactly, as must happen whenever a single retained doublet is projected out: it is always an exact pure two-qubit state, with no room for the departure from the Bloch identity that appears once several doublets are combined.
 
\subsubsection{Truncated symmetrically subtracted state}
 
For the symmetrically subtracted state, $c_r=(1-\lambda^2)\sqrt{(1-\lambda^2)/(1+\lambda^2)}\,(r+1)\lambda^r$ has the $\ket{r,r}$ structure, so $p_n^{(s)}$ follows directly from Eq.~\eqref{eq:app_trunc_pn} with $c_r^2=\tfrac{(1-\lambda^2)^3}{1+\lambda^2}(r+1)^2\lambda^{2r}$,
\begin{align}
p_n^{(s)}
&=
\frac{(1-\lambda^2)^3}{1+\lambda^2}
\sum_{r=0}^{2n-1}
(r+1)^2\lambda^{2r}
=
\frac{(1-x)^3}{1+x}
D_n^{(s)}(x),
\qquad
x=\lambda^2,
\label{eq:app_sym_trunc_pn}
\end{align}
where $D_n^{(s)}(x)=\sum_{r=0}^{2n-1}(r+1)^2x^r$ is the finite version of the series in Eq.~\eqref{eq:app_series_n1sq}, matching Table~\ref{tab:truncation_summary}. As with the asymmetric state, only $n=1$ has a simple closed form for $\kappa_n^{(s)}$ and $m_n^{(s)}$. Keeping only $r=0,1$,
\begin{align}
c_0
=
(1-\lambda^2)\sqrt{\frac{1-\lambda^2}{1+\lambda^2}},
\qquad
c_1
=
2\lambda(1-\lambda^2)\sqrt{\frac{1-\lambda^2}{1+\lambda^2}},
\label{eq:app_sym_n1_c}
\end{align}
so that
\begin{equation}
p_1^{(s)}
=
c_0^2+c_1^2
=
\frac{(1-\lambda^2)^3}{1+\lambda^2}\left(1+4\lambda^2\right),
\label{eq:app_sym_n1_pn}
\end{equation}
\begin{align}
\kappa_1^{(s)}
&=
\frac{2c_0c_1}{p_1^{(s)}}
=
\frac{4\lambda}{1+4\lambda^2},
\label{eq:app_sym_n1_kappa}
\end{align}
\begin{equation}
m_1^{(s)}
=
\left| \frac{c_1^2-c_0^2}{p_1^{(s)}} \right|
=
\frac{\left| 4\lambda^2-1 \right|}{1+4\lambda^2},
\label{eq:app_sym_n1_m}
\end{equation}
again matching Sec.~\ref{subsec:truncated_ppm}, and again satisfying $(\kappa_1^{(s)})^2+(m_1^{(s)})^2=1$ for the same reason as the asymmetric case.
 
\subsubsection{Truncated entangled coherent state}
 
The ECS is not of the $\ket{r,r}$ form, so its truncation is computed directly from the cat-state expansions of Eq.~\eqref{eq:app_cat_normalized}. Truncating $\ket{\alpha_+}$ and $\ket{\alpha_-}$ to their first $n$ Fock terms, that is, $\ell=0,\ldots,n-1$ in Eq.~\eqref{eq:app_cat_normalized}, gives truncated (unnormalized) states whose squared norms are
\begin{equation}
E_n(\alpha)
=
\sum_{\ell=0}^{n-1}
\frac{\alpha^{4\ell}}{(2\ell)!},
\qquad
O_n(\alpha)
=
\sum_{\ell=0}^{n-1}
\frac{\alpha^{4\ell+2}}{(2\ell+1)!},
\label{eq:app_ecs_En_On}
\end{equation}
so that $\Pi_n^{(0)}\ket{\alpha_+}$ has squared norm $C_+^2E_n(\alpha)$ and $\Pi_n^{(0)}\ket{\alpha_-}$ has squared norm $C_-^2O_n(\alpha)$. Because $\Pi_n^{(0)}$ is diagonal in the Fock basis, it cannot connect the purely even $\ket{\alpha_+}$ to the purely odd $\ket{\alpha_-}$, so $\bra{\alpha_-}\Pi_n^{(0)}\ket{\alpha_+}=0$ for every $n$, exactly as the untruncated overlap vanished in Eq.~\eqref{eq:app_ecs_diagonal_vanish}. Applying $\Pi_n^{(0)}\otimes\Pi_n^{(0)}$ to $\ket{\mathrm{ECS}_\alpha}$ and using this vanishing of the cross terms, the heralding probability is
\begin{align}
p_n^{(\mathrm{ECS})}
&=
\tfrac12
\left[
C_-^2O_n(\alpha)\cdot C_+^2E_n(\alpha)
+
C_+^2E_n(\alpha)\cdot C_-^2O_n(\alpha)
\right]
=
C_+^2C_-^2\,E_n(\alpha)O_n(\alpha),
\label{eq:app_ecs_pn_pre}
\end{align}
and substituting Eqs.~\eqref{eq:app_Cplus_squared} and~\eqref{eq:app_Cminus_squared} gives
\begin{equation}
p_n^{(\mathrm{ECS})}
=
\frac{E_n(\alpha)O_n(\alpha)}{\cosh(\alpha^2)\sinh(\alpha^2)},
\label{eq:app_ecs_pn_final}
\end{equation}
matching Table~\ref{tab:truncation_summary}. The same truncation applied to the numerator of $Q(\alpha)$ in Eq.~\eqref{eq:app_Q_prefactor} defines the truncated sum
\begin{equation}
S_n(\alpha)
=
\sum_{\ell=0}^{n-1}
\frac{\alpha^{4\ell+1}}{\sqrt{(2\ell)!(2\ell+1)!}},
\label{eq:app_ecs_Rn}
\end{equation}
and repeating the four-term expansion of Eq.~\eqref{eq:app_ecs_four_terms} inside the truncated subspace, where the diagonal terms again vanish by parity, gives the truncated transverse correlation
\begin{equation}
\kappa_n^{(\mathrm{ECS})}
=
\frac{S_n^2(\alpha)}{E_n(\alpha)O_n(\alpha)}.
\label{eq:app_ecs_kappan}
\end{equation}
At $n=1$, only the $\ell=0$ term survives in each sum, $E_1(\alpha)=1$, $O_1(\alpha)=\alpha^2$, $S_1(\alpha)=\alpha$, so that
\begin{equation}
\kappa_1^{(\mathrm{ECS})}
=
\frac{\alpha^2}{1\cdot\alpha^2}
=
1
\label{eq:app_ecs_kappa1}
\end{equation}
exactly, for every nonzero $\alpha$: projecting the ECS onto its lowest doublet alone produces a perfect pseudospin singlet, because $E_1$ and $O_1$ are exactly what is needed to normalize the two truncated cat states, and $S_1^2$ is exactly their product. The local polarization is unaffected by truncation at every order, $m_n^{(\mathrm{ECS})}=0$ for all $n$, since the truncated even and odd cat states remain exactly equally weighted in $\rho_A^{(n)}=\tfrac12\ket{\alpha_+^{(n)}}\bra{\alpha_+^{(n)}}+\tfrac12\ket{\alpha_-^{(n)}}\bra{\alpha_-^{(n)}}$, and the argument of Eq.~\eqref{eq:app_ecs_m_final} goes through unchanged with $\ket{\alpha_\pm}$ replaced by their truncated, renormalized counterparts.
 
\section{Sequential unsharp pseudospin measurements}
\label{app:unsharp}
 
This appendix derives every result of Sec.~\ref{sec:unbounded_unsharp} from first principles, again breaking each derivation into individually displayed steps.
 
\subsection{Derivation of the averaged post-measurement state}
\label{app:unsharp_state_derivation}
 
We first establish a purely algebraic fact about orthogonal pseudospin directions that is used repeatedly below. For a real unit vector $\boldsymbol n$, $S_{\boldsymbol n}^2=\mathbb I$, and for two pseudospin directions, the algebra of Eq.~\eqref{eq:pseudospin_algebra} gives $S_{\boldsymbol n}S_{\boldsymbol m}=(\boldsymbol n\cdot\boldsymbol m)\mathbb I+iS_{\boldsymbol n\times\boldsymbol m}$. If $\boldsymbol n\perp\boldsymbol m$, the first term drops out, $S_{\boldsymbol n}S_{\boldsymbol m}=iS_{\boldsymbol n\times\boldsymbol m}$, and conjugating once more by $S_{\boldsymbol n}$ gives
\begin{align}
S_{\boldsymbol n}S_{\boldsymbol m}S_{\boldsymbol n}
&=
iS_{\boldsymbol n\times\boldsymbol m}S_{\boldsymbol n}
\nonumber\\
&=
i\left[(\boldsymbol n\times\boldsymbol m)\cdot\boldsymbol n\right]\mathbb I
+
i^2S_{(\boldsymbol n\times\boldsymbol m)\times\boldsymbol n}.
\label{eq:app_conjugation_step}
\end{align}
The scalar term vanishes because $\boldsymbol n\times\boldsymbol m$ is orthogonal to $\boldsymbol n$ by construction, and the vector triple-product identity $(\boldsymbol a\times\boldsymbol b)\times\boldsymbol c=\boldsymbol b(\boldsymbol a\cdot\boldsymbol c)-\boldsymbol a(\boldsymbol b\cdot\boldsymbol c)$, applied with $\boldsymbol a=\boldsymbol n$, $\boldsymbol b=\boldsymbol m$, $\boldsymbol c=\boldsymbol n$, together with $\boldsymbol n\cdot\boldsymbol n=1$ and $\boldsymbol n\cdot\boldsymbol m=0$, gives $(\boldsymbol n\times\boldsymbol m)\times\boldsymbol n=\boldsymbol m$. Substituting into Eq.~\eqref{eq:app_conjugation_step} gives the identity we need,
\begin{equation}
S_{\boldsymbol n}S_{\boldsymbol m}S_{\boldsymbol n}
=
-S_{\boldsymbol m},
\qquad
\boldsymbol n\cdot\boldsymbol m=0.
\label{eq:pseudospin_conjugation_orthogonal}
\end{equation}
In words, conjugating an orthogonal pseudospin observable by $S_{\boldsymbol n}$ simply flips its sign; this single fact is what makes the sequential recursions below solvable in closed form.
 
Next we construct the square root of an unsharp POVM effect. Since $S_{\boldsymbol n}^2=\mathbb I$, we look for a square root of the form $a_\eta\mathbb I+b_\eta S_{\boldsymbol n}$, and squaring gives
\begin{equation}
\left(a_\eta\mathbb I+b_\eta S_{\boldsymbol n}\right)^2
=
\left(a_\eta^2+b_\eta^2\right)\mathbb I
+
2a_\eta b_\eta S_{\boldsymbol n}.
\label{eq:app_sqrt_ansatz}
\end{equation}
Matching this to $\tfrac12(\mathbb I+\eta S_{\boldsymbol n})$ requires $a_\eta^2+b_\eta^2=\tfrac12$ and $4a_\eta b_\eta=\eta$, which are solved by
\begin{align}
a_\eta
&=
\frac{\sqrt{1+\eta}+\sqrt{1-\eta}}{2\sqrt2},
\qquad
b_\eta
=
\frac{\sqrt{1+\eta}-\sqrt{1-\eta}}{2\sqrt2}.
\label{eq:app_a_b_eta}
\end{align}
It is convenient to record the squares and product of Eq.~\eqref{eq:app_a_b_eta} separately, since they recur below; expanding the two square roots and using $(\sqrt{1+\eta}\pm\sqrt{1-\eta})^2=2\pm2\sqrt{1-\eta^2}$ gives
\begin{equation}
a_\eta^2
=
\frac{1+\sqrt{1-\eta^2}}{4},
\qquad
b_\eta^2
=
\frac{1-\sqrt{1-\eta^2}}{4},
\label{eq:app_a2_b2_eta}
\end{equation}
which indeed satisfy $a_\eta^2+b_\eta^2=\tfrac12$, and confirm $4a_\eta b_\eta=\eta$ by direct multiplication of Eq.~\eqref{eq:app_a_b_eta}. So $\sqrt{E_{+|1}^{(k)}}=a_{\eta_k}\mathbb I+b_{\eta_k}S_{\boldsymbol d_2}$ and $\sqrt{E_{-|1}^{(k)}}=a_{\eta_k}\mathbb I-b_{\eta_k}S_{\boldsymbol d_2}$, since $E_{\mp|1}^{(k)}=\tfrac12(\mathbb I\mp\eta_kS_{\boldsymbol d_2})$.
 
We now average the L\"uders post-measurement state over the two outcomes of Bob$^{(k)}$'s unsharp measurement, $y=1$. Writing $\Delta_k=\sqrt{1-\eta_k^2}$ for brevity and expanding the two square terms,
\begin{align}
&\sqrt{E_{+|1}^{(k)}}\rho\sqrt{E_{+|1}^{(k)}}
+
\sqrt{E_{-|1}^{(k)}}\rho\sqrt{E_{-|1}^{(k)}}
\nonumber\\
={}&
2a_{\eta_k}^2\rho
+
2b_{\eta_k}^2S_{\boldsymbol d_2}\rho S_{\boldsymbol d_2}
+
a_{\eta_k}b_{\eta_k}\left(S_{\boldsymbol d_2}\rho+\rho S_{\boldsymbol d_2}\right)
-
a_{\eta_k}b_{\eta_k}\left(S_{\boldsymbol d_2}\rho+\rho S_{\boldsymbol d_2}\right),
\label{eq:app_luders_average_expand}
\end{align}
where the last two lines come from the cross terms of the two squared brackets and cancel exactly, leaving
\begin{equation}
\mathcal L_{\eta_k,\boldsymbol d_2}(\rho)
=
2a_{\eta_k}^2\rho
+
2b_{\eta_k}^2S_{\boldsymbol d_2}\rho S_{\boldsymbol d_2}.
\label{eq:app_luders_channel_pre}
\end{equation}
Substituting $2a_{\eta_k}^2=\tfrac12(1+\Delta_k)$ and $2b_{\eta_k}^2=\tfrac12(1-\Delta_k)$ from Eq.~\eqref{eq:app_a2_b2_eta} gives the promised channel,
\begin{equation}
\mathcal L_{\eta_k,\boldsymbol d_2}(\rho)
=
\frac{1+\Delta_k}{2}\rho
+
\frac{1-\Delta_k}{2}
S_{\boldsymbol d_2}\rho S_{\boldsymbol d_2}.
\label{eq:app_luders_channel_final}
\end{equation}
The corresponding calculation for Bob$^{(k)}$'s sharp measurement, $y=0$, with projectors $P_{\pm|\boldsymbol d_1}=\tfrac12(\mathbb I\pm S_{\boldsymbol d_1})$, is the $\eta=1$ special case of Eq.~\eqref{eq:app_luders_channel_final}, for which $\Delta=0$ and the channel reduces to the dephasing map
\begin{equation}
\mathcal D_{\boldsymbol d_1}(\rho)
=
\tfrac12\rho
+
\tfrac12
S_{\boldsymbol d_1}\rho S_{\boldsymbol d_1}.
\label{eq:app_dephasing_channel}
\end{equation}
Averaging uniformly over Bob$^{(k)}$'s two settings, $\rho_{AB}^{(k+1)}=\tfrac12\mathcal D_{\boldsymbol d_1}(\rho_{AB}^{(k)})+\tfrac12\mathcal L_{\eta_k,\boldsymbol d_2}(\rho_{AB}^{(k)})$, where $\mathcal D_{\boldsymbol d_1}$ and $\mathcal L_{\eta_k,\boldsymbol d_2}$ act as the identity on Alice's mode. Substituting Eqs.~\eqref{eq:app_luders_channel_final} and~\eqref{eq:app_dephasing_channel} and collecting the coefficient of $\rho_{AB}^{(k)}$,
\begin{equation}
\frac14+\frac{1+\Delta_k}{4}
=
\frac{2+\Delta_k}{4},
\label{eq:app_coefficient_collect}
\end{equation}
reproduces exactly Eq.~\eqref{eq:sequential_state_reduced},
\begin{align}
\rho_{AB}^{(k+1)}
={}&
\frac{2+\Delta_k}{4}\rho_{AB}^{(k)}
+
\frac{1}{4}
\left(\mathbb I\otimes S_{\boldsymbol d_1}\right)
\rho_{AB}^{(k)}
\left(\mathbb I\otimes S_{\boldsymbol d_1}\right)
+
\frac{1-\Delta_k}{4}
\left(\mathbb I\otimes S_{\boldsymbol d_2}\right)
\rho_{AB}^{(k)}
\left(\mathbb I\otimes S_{\boldsymbol d_2}\right).
\label{eq:app_sequential_state_derived}
\end{align}
 
\subsection{Proof of Proposition~\ref{prop:sequential_chsh_pseudospin}}
\label{app:unsharp_derivation}
 
Define the two correlations
\begin{align}
X_k
&=
\operatorname{Tr}\!\left[\rho_{AB}^{(k)}\left(S_{\boldsymbol c_1}\otimes S_{\boldsymbol d_1}\right)\right],
\qquad
Y_k
=
\operatorname{Tr}\!\left[\rho_{AB}^{(k)}\left(S_{\boldsymbol c_2}\otimes S_{\boldsymbol d_2}\right)\right].
\label{eq:app_unsharp_XY_def}
\end{align}
We derive the recursion for $X_k$ by substituting Eq.~\eqref{eq:app_sequential_state_derived} into $X_{k+1}=\operatorname{Tr}[\rho_{AB}^{(k+1)}(S_{\boldsymbol c_1}\otimes S_{\boldsymbol d_1})]$ and evaluating the trace of each of the three resulting terms in turn. The first term contributes directly,
\begin{equation}
\frac{2+\Delta_k}{4}
\operatorname{Tr}\!\left[\rho_{AB}^{(k)}\left(S_{\boldsymbol c_1}\otimes S_{\boldsymbol d_1}\right)\right]
=
\frac{2+\Delta_k}{4}X_k.
\label{eq:app_X_term1}
\end{equation}
For the second term, cyclicity of the trace moves the two conjugating factors of $S_{\boldsymbol d_1}$ next to each other,
\begin{align}
&\operatorname{Tr}\!\left[
\left(\mathbb I\otimes S_{\boldsymbol d_1}\right)
\rho_{AB}^{(k)}
\left(\mathbb I\otimes S_{\boldsymbol d_1}\right)
\left(S_{\boldsymbol c_1}\otimes S_{\boldsymbol d_1}\right)
\right]
=
\operatorname{Tr}\!\left[
\rho_{AB}^{(k)}
\left(S_{\boldsymbol c_1}\otimes S_{\boldsymbol d_1}^3\right)
\right],
\label{eq:app_X_term2_cyclic}
\end{align}
and since $S_{\boldsymbol d_1}^2=\mathbb I$, so that $S_{\boldsymbol d_1}^3=S_{\boldsymbol d_1}$, Eq.~\eqref{eq:app_X_term2_cyclic} is simply $X_k$, contributing $\tfrac14X_k$ once the overall prefactor of Eq.~\eqref{eq:app_sequential_state_derived} is included. For the third term, the same cyclic rearrangement gives
\begin{align}
&\operatorname{Tr}\!\left[
\left(\mathbb I\otimes S_{\boldsymbol d_2}\right)
\rho_{AB}^{(k)}
\left(\mathbb I\otimes S_{\boldsymbol d_2}\right)
\left(S_{\boldsymbol c_1}\otimes S_{\boldsymbol d_1}\right)
\right]
=
\operatorname{Tr}\!\left[
\rho_{AB}^{(k)}
\left(S_{\boldsymbol c_1}\otimes S_{\boldsymbol d_2}S_{\boldsymbol d_1}S_{\boldsymbol d_2}\right)
\right],
\label{eq:app_X_term3_cyclic}
\end{align}
and, since $\boldsymbol d_1\perp\boldsymbol d_2$, the conjugation identity Eq.~\eqref{eq:pseudospin_conjugation_orthogonal} gives $S_{\boldsymbol d_2}S_{\boldsymbol d_1}S_{\boldsymbol d_2}=-S_{\boldsymbol d_1}$, so Eq.~\eqref{eq:app_X_term3_cyclic} equals $-X_k$, contributing $-\tfrac{1-\Delta_k}{4}X_k$. Adding the three contributions,
\begin{align}
X_{k+1}
&=
\left[
\frac{2+\Delta_k}{4}
+
\frac14
-
\frac{1-\Delta_k}{4}
\right]
X_k
=
\frac{1+\Delta_k}{2}X_k.
\label{eq:app_X_recursion}
\end{align}
The recursion for $Y_k$ follows by the identical procedure with $S_{\boldsymbol c_1}\otimes S_{\boldsymbol d_1}$ replaced by $S_{\boldsymbol c_2}\otimes S_{\boldsymbol d_2}$ throughout: the first term again contributes $\tfrac{2+\Delta_k}4Y_k$; in the second term the cyclic rearrangement now produces $S_{\boldsymbol d_1}S_{\boldsymbol d_2}S_{\boldsymbol d_1}=-S_{\boldsymbol d_2}$ by Eq.~\eqref{eq:pseudospin_conjugation_orthogonal}, contributing $-\tfrac14Y_k$; and in the third term $S_{\boldsymbol d_2}^3=S_{\boldsymbol d_2}$ leaves the correlation unchanged, contributing $\tfrac{1-\Delta_k}4Y_k$. Summing,
\begin{equation}
Y_{k+1}
=
\left[
\frac{2+\Delta_k}{4}
-
\frac14
+
\frac{1-\Delta_k}{4}
\right]
Y_k
=
\frac12 Y_k.
\label{eq:app_Y_recursion}
\end{equation}
Equation~\eqref{eq:app_Y_recursion} shows that the weakly measured direction decays by exactly one half at every step, regardless of $\eta_k$, while Eq.~\eqref{eq:app_X_recursion} shows that the sharply measured direction decays by a factor set by $\eta_k$ through $\Delta_k=\sqrt{1-\eta_k^2}$: the gentler the measurement, the larger $\Delta_k$ and the slower the decay.
 
The initial values follow from the singular-value decomposition of the initial correlation matrix $T^{(1)}$: by definition of the singular vectors in Eq.~\eqref{eq:right_singular_vectors}, $\boldsymbol c_1^{\mathsf T}T^{(1)}\boldsymbol d_1=t_1=\sqrt{u_1}$ and $\boldsymbol c_2^{\mathsf T}T^{(1)}\boldsymbol d_2=t_2=\sqrt{u_2}$, so
\begin{equation}
X_1=\sqrt{u_1},
\qquad
Y_1=\sqrt{u_2}.
\label{eq:app_XY_initial}
\end{equation}
Iterating the recursions of Eqs.~\eqref{eq:app_X_recursion} and~\eqref{eq:app_Y_recursion} from these initial values gives
\begin{equation}
X_k
=
2^{1-k}\sqrt{u_1}
\prod_{j=1}^{k-1}
\left(1+\Delta_j\right),
\qquad
Y_k
=
2^{1-k}\sqrt{u_2}.
\label{eq:app_XY_iterated}
\end{equation}
Finally, since $A_0+A_1=2\cos\varphi\,S_{\boldsymbol c_1}$ and $A_0-A_1=2\sin\varphi\,S_{\boldsymbol c_2}$ by Eq.~\eqref{eq:alice_unbounded_measurements}, and $B_0^{(k)}=S_{\boldsymbol d_1}$, $B_1^{(k)}=\eta_kS_{\boldsymbol d_2}$, the CHSH value between Alice and Bob$^{(k)}$ can be written
\begin{align}
\mathcal I_k
&=
\operatorname{Tr}\!\left[
\rho_{AB}^{(k)}
\left(
(A_0+A_1)\otimes B_0^{(k)}
+
(A_0-A_1)\otimes B_1^{(k)}
\right)
\right]
=
2\cos\varphi\,X_k
+
2\eta_k\sin\varphi\,Y_k.
\label{eq:app_chsh_from_XY}
\end{align}
Substituting Eq.~\eqref{eq:app_XY_iterated} into Eq.~\eqref{eq:app_chsh_from_XY} and collecting the common factor $2^{2-k}$ gives Proposition~\ref{prop:sequential_chsh_pseudospin} exactly as stated in Eq.~\eqref{eq:general_sequential_chsh}.
 
\subsection{Proof of Lemma~\ref{lem:eta_monotonic}: monotonicity of the sharpness sequence}
\label{app:proof_eta_monotonic}
 
We prove Lemma~\ref{lem:eta_monotonic}. Write $R_k(\varphi)=\prod_{j=1}^{k-1}(1+\Delta_j(\varphi))$, with $R_1=1$ by convention, so that $\Delta_j(\varphi)=\sqrt{1-\eta_j^2(\varphi)}$ as before. Solving the violation threshold Eq.~\eqref{eq:eta_violation_condition} for $\eta_k$ at equality and inserting the safety margin $\delta$, the defining recursion for the sequence used in the proof of Theorem~\ref{thm:unbounded_cv_unsharp}, Eq.~\eqref{eq:eta_recursion} of the main text, reads
\begin{equation}
\eta_k(\varphi)
=
\left(1+\delta\right)
\frac{2^{k-1}-\cos\varphi\,R_k(\varphi)}{\sqrt{u_2}\sin\varphi},
\label{eq:app_eta_recursion_def}
\end{equation}
valid whenever all earlier terms $\eta_1,\ldots,\eta_{k-1}$ are finite and lie in $(0,1)$, and set to $+\infty$ otherwise. The numerator of Eq.~\eqref{eq:app_eta_recursion_def} is positive at every step, since $R_k\leq2^{k-1}$ (each factor $1+\Delta_j\leq2$) while $\cos\varphi<1$ strictly for $\varphi>0$, giving $\cos\varphi\,R_k<2^{k-1}$; together with $\sin\varphi>0$ for $0<\varphi\leq\pi/4$, this shows $\eta_k(\varphi)>0$ whenever it is finite.
 
To show the sequence increases, suppose $\eta_1,\ldots,\eta_{k-1}$ are all finite and in $(0,1)$, so that $1<1+\Delta_{k-1}<2$ for each of them, since $0<\Delta_{k-1}<1$. By definition $R_k=R_{k-1}\left(1+\Delta_{k-1}\right)$, and since $1+\Delta_{k-1}>1$,
\begin{equation}
R_k
>
R_{k-1}.
\label{eq:app_Rk_increases}
\end{equation}
We use this to compare the two numerators appearing in $\eta_k$ and $\eta_{k-1}$. Since $1+\Delta_{k-1}<2$,
\begin{equation}
R_k
=
R_{k-1}(1+\Delta_{k-1})
<
2R_{k-1},
\label{eq:app_Rk_upper}
\end{equation}
so that
\begin{align}
2^{k-1}-\cos\varphi\,R_k
&>
2^{k-1}-2\cos\varphi\,R_{k-1}
=
2\left(2^{k-2}-\cos\varphi\,R_{k-1}\right).
\label{eq:app_numerator_compare}
\end{align}
The right-hand side of Eq.~\eqref{eq:app_numerator_compare} is exactly twice the numerator that defines $\eta_{k-1}(\varphi)$ in Eq.~\eqref{eq:app_eta_recursion_def}, and since the denominator $\sqrt{u_2}\sin\varphi$ is the same positive constant for every step, dividing through gives
\begin{equation}
\eta_k(\varphi)
>
2\,\eta_{k-1}(\varphi).
\label{eq:app_eta_doubling}
\end{equation}
Since $\eta_{k-1}(\varphi)>0$ by the induction hypothesis, Eq.~\eqref{eq:app_eta_doubling} shows $\eta_k(\varphi)>\eta_{k-1}(\varphi)$ as well, so the sequence is strictly increasing wherever it stays finite. If any term of the sequence is set to $+\infty$, by definition every later term is too, so the sequence remains nondecreasing in that case as well. This proves Lemma~\ref{lem:eta_monotonic}.

\subsection{Proof of Lemma~\ref{lem:eta_small_angle}: arbitrarily long physical sequences}
\label{app:proof_eta_small_angle}
 
We prove Lemma~\ref{lem:eta_small_angle}, which requires an upper bound on $\eta_k(\varphi)$ that becomes small as $\varphi\to0^+$. We use three elementary bounds, each a standard consequence of the relevant Taylor series with remainder: for $x\in[0,1]$,
\begin{equation}
\sqrt{1-x^2}\geq1-x^2,
\label{eq:app_sqrt_bound}
\end{equation}
and, for $0<\varphi\leq\pi/4$,
\begin{equation}
\cos\varphi\geq1-\frac{\varphi^2}{2},
\qquad
\sin\varphi\geq\frac{\varphi}{2}.
\label{eq:app_trig_bounds}
\end{equation}
 
We first bound $R_k(\varphi)=\prod_{j=1}^{k-1}(1+\Delta_j(\varphi))$ from below. Applying Eq.~\eqref{eq:app_sqrt_bound} with $x=\eta_j(\varphi)$ to each factor,
\begin{equation}
1+\Delta_j(\varphi)
\geq
2-\eta_j^2(\varphi)
=
2\left(1-\frac{\eta_j^2(\varphi)}{2}\right),
\label{eq:app_factor_bound}
\end{equation}
and multiplying Eq.~\eqref{eq:app_factor_bound} over $j=1,\ldots,k-1$ gives
\begin{equation}
R_k(\varphi)
\geq
2^{k-1}
\prod_{j=1}^{k-1}
\left(1-\frac{\eta_j^2(\varphi)}{2}\right).
\label{eq:app_Rk_lower_bound}
\end{equation}
Since $\cos\varphi>0$, multiplying Eq.~\eqref{eq:app_Rk_lower_bound} by $-\cos\varphi$ reverses the inequality,
\begin{equation}
-\cos\varphi\,R_k(\varphi)
\leq
-\cos\varphi\cdot2^{k-1}\prod_{j=1}^{k-1}\left(1-\frac{\eta_j^2(\varphi)}2\right),
\label{eq:app_negcos_bound}
\end{equation}
and adding $2^{k-1}$ to both sides bounds the numerator of Eq.~\eqref{eq:app_eta_recursion_def} from above,
\begin{align}
&2^{k-1}-\cos\varphi\,R_k(\varphi)
\nonumber\\
&\quad\leq
2^{k-1}
\left[
1-\cos\varphi\prod_{j=1}^{k-1}\left(1-\frac{\eta_j^2(\varphi)}2\right)
\right].
\label{eq:app_numerator_bound1}
\end{align}
The product $\prod_{j=1}^{k-1}(1-\eta_j^2(\varphi)/2)$ appearing in Eq.~\eqref{eq:app_numerator_bound1} lies in $[0,1]$ whenever every $\eta_j(\varphi)\in(0,1)$, so replacing $\cos\varphi$ by the smaller quantity $1-\varphi^2/2$ from Eq.~\eqref{eq:app_trig_bounds} can only increase the right-hand side of Eq.~\eqref{eq:app_numerator_bound1},
\begin{align}
&2^{k-1}-\cos\varphi\,R_k(\varphi)
\nonumber\\
&\quad\leq
2^{k-1}
\left[
1-\left(1-\frac{\varphi^2}2\right)\prod_{j=1}^{k-1}\left(1-\frac{\eta_j^2(\varphi)}2\right)
\right].
\label{eq:app_numerator_bound_final}
\end{align}
Finally, using $\sin\varphi\geq\varphi/2$ from Eq.~\eqref{eq:app_trig_bounds} to bound the denominator of $\eta_k(\varphi)$ from below, and combining with Eq.~\eqref{eq:app_numerator_bound_final} in the definition Eq.~\eqref{eq:app_eta_recursion_def}, gives the bound we need,
\begin{align}
\eta_k(\varphi)
&\leq
\frac{(1+\delta)2^k}{\sqrt{u_2}\varphi}
\Bigg[
1-\left(1-\frac{\varphi^2}2\right)
\prod_{j=1}^{k-1}\left(1-\frac{\eta_j^2(\varphi)}2\right)
\Bigg],
\label{eq:eta_upper_bound}
\end{align}
valid whenever $\eta_k(\varphi)$ is finite.
 
We now use Eq.~\eqref{eq:eta_upper_bound} to construct an explicit majorant sequence $q_k(\varphi)$ and show it vanishes as $\varphi\to0^+$ for every fixed $k$. Define $q_1(\varphi)=(1+\delta)\varphi/\sqrt{u_2}$. Since $R_1=1$, Eq.~\eqref{eq:app_eta_recursion_def} gives $\eta_1(\varphi)=(1+\delta)(1-\cos\varphi)/(\sqrt{u_2}\sin\varphi)=(1+\delta)\tan(\varphi/2)/\sqrt{u_2}$, and because $\varphi-\tan(\varphi/2)$ vanishes at $\varphi=0$ and has derivative $1-\tfrac12\sec^2(\varphi/2)>0$ throughout $0<\varphi\leq\pi/4$, we have $\tan(\varphi/2)\leq\varphi$ there, so $q_1(\varphi)$ is a valid majorant, $\eta_1(\varphi)\leq q_1(\varphi)$, matching it only asymptotically as $\varphi\to0^+$; and, for $k\geq2$, define $q_k(\varphi)$ by the right-hand side of Eq.~\eqref{eq:eta_upper_bound} with every $\eta_j$ replaced by $q_j$, valid while $0<q_j<1$ for all $j<k$, and set to $+\infty$ otherwise. Because the right-hand side of Eq.~\eqref{eq:eta_upper_bound} is a decreasing function of each factor $(1-\eta_j^2/2)$, and hence an increasing function of each $\eta_j$, replacing every $\eta_j$ by the (by induction, no smaller) value $q_j$ can only increase the bound, so induction on $k$ using Eq.~\eqref{eq:eta_upper_bound} gives
\begin{equation}
0<\eta_k(\varphi)\leq q_k(\varphi)
\label{eq:app_eta_leq_qk}
\end{equation}
whenever $q_k(\varphi)$ is finite.
 
It remains to show $q_k(\varphi)\to0$ as $\varphi\to0^+$ for every fixed $k$. Since $q_1(\varphi)$ is linear in $\varphi$, this is immediate for $k=1$. Suppose inductively that $q_j(\varphi)$, for $j=1,\ldots,k-1$, are odd polynomials in $\varphi$ with no constant term, so that $q_j(\varphi)\to0$ as $\varphi\to0^+$; this holds for $j=1$ by construction. Then $\varphi^2/2$ and each $q_j^2(\varphi)/2$ vanish at $\varphi=0$, so the product
\begin{equation}
\left(1-\frac{\varphi^2}{2}\right)
\prod_{j=1}^{k-1}
\left(1-\frac{q_j^2(\varphi)}{2}\right)
\label{eq:app_product_at_zero}
\end{equation}
is an even polynomial in $\varphi$ with constant term $1$, since every factor is an even polynomial with constant term $1$ (each $q_j^2$ being an even polynomial, as the square of an odd one). Hence the bracket $1-(\ref{eq:app_product_at_zero})$ appearing in the definition of $q_k(\varphi)$ is an even polynomial with no constant term, so it is divisible by $\varphi^2$; dividing the overall expression by the remaining single power of $\varphi$ in the prefactor $2^k/\varphi$ shows that $q_k(\varphi)$ itself is an odd polynomial in $\varphi$ with no constant term, completing the induction. Every $q_k(\varphi)$ is therefore an odd polynomial vanishing at $\varphi=0$, so $q_k(\varphi)\to0$ as $\varphi\to0^+$ for every fixed $k$.
 
By continuity of each $q_j(\varphi)$, for any fixed $k$ there is $\varphi_k>0$ such that $0<q_j(\varphi)<1$ for all $j=1,\ldots,k$ and all $0<\varphi<\varphi_k$; by Eq.~\eqref{eq:app_eta_leq_qk}, this forces $0<\eta_j(\varphi)<1$ on the same interval. Lemma~\ref{lem:eta_monotonic} then shows that $\eta_1(\varphi)<\cdots<\eta_k(\varphi)$ there, so all $N$ terms of the sequence, for $\varphi<\varphi_N$ chosen this way, are simultaneously well-defined physical sharpness parameters. Finally, since $0<\eta_k(\varphi)\leq q_k(\varphi)$ by Eq.~\eqref{eq:app_eta_leq_qk} and $q_k(\varphi)\to0$, the squeeze theorem gives
\begin{equation}
\lim_{\varphi\to0^+}\eta_k(\varphi)=0
\label{eq:app_eta_limit_zero}
\end{equation}
for every fixed $k$, which is Lemma~\ref{lem:eta_small_angle}.
 
\subsection{The L\"uders instrument as a canonical realization}
\label{app:luders_optimality}
 
We finally justify the claim, made in Sec.~\ref{sec:unbounded_unsharp}, that the L\"uders instrument gives the canonical, minimally disturbing realization of a given unsharp POVM.
 
\begin{lemma}
\label{lem:luders_factorization}
Let $\{E_a\}$ be a POVM and $\{\mathcal M_a\}$ any quantum instrument realizing it, meaning that $\sum_a\operatorname{Tr}[\mathcal M_a(\rho)]=1$ for every state $\rho$ and outcome $a$ occurs with probability $\operatorname{Tr}[\mathcal M_a(\rho)]=\operatorname{Tr}[E_a\rho]$. Then, for each outcome $a$, there exists a completely positive trace-preserving map $\Lambda_a$ such that
\begin{equation}
\mathcal M_a(\rho)=\Lambda_a\!\left(\sqrt{E_a}\,\rho\,\sqrt{E_a}\right)
\label{eq:app_luders_factorization_statement}
\end{equation}
for every state $\rho$: every instrument realizing $\{E_a\}$ is a L\"uders update followed by a further, outcome-dependent channel.
\end{lemma}
 
\begin{proof}
Since $\{\mathcal M_a\}$ is an instrument, its outcome-$a$ component admits a Kraus decomposition,
\begin{equation}
\mathcal M_a(\rho)
=
\sum_\mu K_{a\mu}\rho K_{a\mu}^{\dagger},
\qquad
\sum_\mu K_{a\mu}^{\dagger}K_{a\mu}=E_a.
\label{eq:app_kraus_decomp}
\end{equation}
Let $\Pi_a$ be the projector onto the support of $E_a$, and let $E_a^{-1/2}$ denote its inverse restricted to that support. Define new Kraus operators
\begin{equation}
L_{a\mu}=K_{a\mu}E_a^{-1/2},
\qquad
L_{a0}=\mathbb I-\Pi_a.
\label{eq:app_new_kraus}
\end{equation}
We check that $\{L_{a\mu}\}\cup\{L_{a0}\}$ satisfy the completeness relation of a channel,
\begin{align}
&\sum_\mu L_{a\mu}^{\dagger}L_{a\mu}+L_{a0}^{\dagger}L_{a0}
\nonumber\\
&\quad=
E_a^{-1/2}
\left(\sum_\mu K_{a\mu}^{\dagger}K_{a\mu}\right)
E_a^{-1/2}
+
\left(\mathbb I-\Pi_a\right)^2
\nonumber\\
&\quad=
E_a^{-1/2}E_aE_a^{-1/2}
+
\mathbb I-\Pi_a
\nonumber\\
&\quad=
\Pi_a+\mathbb I-\Pi_a
=
\mathbb I,
\label{eq:app_completeness_check}
\end{align}
using Eq.~\eqref{eq:app_kraus_decomp} in the second line and $E_a^{-1/2}E_aE_a^{-1/2}=\Pi_a$ on the support of $E_a$ in the third, together with idempotence of $\Pi_a$. So $\Lambda_a(\sigma)=\sum_\mu L_{a\mu}\sigma L_{a\mu}^{\dagger}+L_{a0}\sigma L_{a0}^{\dagger}$ defines a valid quantum channel. It remains to check that this channel, applied to the L\"uders-updated state, reproduces $\mathcal M_a$. Since every Kraus operator $K_{a\mu}$ of the original instrument satisfies $K_{a\mu}\Pi_a=K_{a\mu}$ (its action is confined to the support of $E_a$, because $K_{a\mu}^\dagger K_{a\mu}$ is a term summing to $E_a$), we have $L_{a\mu}\sqrt{E_a}=K_{a\mu}E_a^{-1/2}\sqrt{E_a}=K_{a\mu}\Pi_a=K_{a\mu}$, so
\begin{align}
\Lambda_a\!\left(\sqrt{E_a}\rho\sqrt{E_a}\right)
&=
\sum_\mu
L_{a\mu}\sqrt{E_a}\,\rho\,\sqrt{E_a}L_{a\mu}^{\dagger}
=
\sum_\mu
K_{a\mu}\rho K_{a\mu}^{\dagger}
=
\mathcal M_a(\rho),
\label{eq:app_luders_factorization_check}
\end{align}
where the $L_{a0}$ term drops out because $L_{a0}\sqrt{E_a}=(\mathbb I-\Pi_a)\sqrt{E_a}=0$. This proves the lemma.
\end{proof}
 
Lemma~\ref{lem:luders_factorization} shows that any instrument realizing a given POVM can always be decomposed as a L\"uders update, $\rho\mapsto\sqrt{E_a}\rho\sqrt{E_a}$, followed by an additional, outcome-dependent channel $\Lambda_a$. The L\"uders instrument therefore gives the least processed post-measurement state compatible with a specified set of measurement statistics: every other realization of the same POVM produces a state related to it by a further channel applied on Bob's side alone. We adopt it for the unsharp protocol as the canonical, minimally disturbing choice, and Theorem~\ref{thm:unbounded_cv_unsharp} is established for this explicit realization. We stop short of a full optimality claim: while composing any subsequent measurement with a channel applied to Bob$^{(k)}$'s share can never outperform an equally general measurement applied directly to the pre-channel state (so nothing is gained, for the sequential-CHSH task, by post-processing the L\"uders-updated state), ruling out a different, non-L\"uders instrument that realizes a \emph{different} POVM at the same sharpness $\eta_k$ and performs better is a separate question that we have not addressed here.
 
\section{Probabilistic projective pseudospin measurements}
\label{app:ppm}
 
This appendix derives every result of Sec.~\ref{sec:ppm}, again proceeding one algebraic step at a time.
 
\subsection{Derivation of the averaged post-measurement state}
\label{app:ppm_state_derivation}
 
For Bob$^{(k)}$'s input $y=0$, the measurement is the same sharp projective measurement of $S_{\boldsymbol d_1}$ used in Appendix~\ref{app:unsharp_derivation}, so averaging over its two outcomes reproduces the dephasing channel of Eq.~\eqref{eq:app_dephasing_channel} unchanged,
\begin{equation}
\mathcal D_{\boldsymbol d_1}(\rho)
=
\tfrac12\rho
+
\tfrac12\left(\mathbb I\otimes S_{\boldsymbol d_1}\right)\rho\left(\mathbb I\otimes S_{\boldsymbol d_1}\right).
\label{eq:app_ppm_dephasing}
\end{equation}
For input $y=1$, the PPM instrument has Kraus operators $K_{\pm,1}^{(k)}=\sqrt{\gamma_k}\,P_{\pm|\boldsymbol d_2}$, with $P_{\pm|\boldsymbol d_2}=\tfrac12(\mathbb I\pm S_{\boldsymbol d_2})$, and $K_{+,0}^{(k)}=\sqrt{1-\gamma_k}\,\mathbb I$; summing over all three Kraus terms and discarding the classical outcome label gives
\begin{equation}
\mathcal P_{\gamma_k,\boldsymbol d_2}(\rho)
=
\gamma_k
\sum_{b=\pm}
P_{b|\boldsymbol d_2}\rho P_{b|\boldsymbol d_2}
+
\left(1-\gamma_k\right)\rho.
\label{eq:app_ppm_channel_def}
\end{equation}
The sum over $b$ in Eq.~\eqref{eq:app_ppm_channel_def} is exactly the projective average computed in Eq.~\eqref{eq:app_dephasing_channel}, $\sum_bP_{b|\boldsymbol d_2}\rho P_{b|\boldsymbol d_2}=\tfrac12\rho+\tfrac12S_{\boldsymbol d_2}\rho S_{\boldsymbol d_2}$, so
\begin{equation}
\mathcal P_{\gamma_k,\boldsymbol d_2}(\rho)
=
\gamma_k
\left(\tfrac12\rho+\tfrac12S_{\boldsymbol d_2}\rho S_{\boldsymbol d_2}\right)
+
(1-\gamma_k)\rho,
\label{eq:app_ppm_channel_sub}
\end{equation}
and collecting the coefficient of $\rho$, $\gamma_k/2+1-\gamma_k=1-\gamma_k/2$, gives
\begin{align}
\mathcal P_{\gamma_k,\boldsymbol d_2}(\rho)
&=
\left(1-\frac{\gamma_k}2\right)\rho
+
\frac{\gamma_k}2
\left(\mathbb I\otimes S_{\boldsymbol d_2}\right)\rho\left(\mathbb I\otimes S_{\boldsymbol d_2}\right).
\label{eq:app_ppm_channel_final}
\end{align}
Averaging uniformly over Bob$^{(k)}$'s two settings, $\rho_{AB}^{(k+1)}=\tfrac12\mathcal D_{\boldsymbol d_1}(\rho_{AB}^{(k)})+\tfrac12\mathcal P_{\gamma_k,\boldsymbol d_2}(\rho_{AB}^{(k)})$, and substituting Eqs.~\eqref{eq:app_ppm_dephasing} and~\eqref{eq:app_ppm_channel_final}, the coefficient of $\rho_{AB}^{(k)}$ collects to $\tfrac14+\tfrac12(1-\gamma_k/2)=\tfrac{3-\gamma_k}4$, reproducing Eq.~\eqref{eq:ppm_state_recurrence} exactly,
\begin{align}
\rho_{AB}^{(k+1)}
={}&
\frac{3-\gamma_k}{4}\rho_{AB}^{(k)}
+
\frac{1}{4}
\left(\mathbb I\otimes S_{\boldsymbol d_1}\right)
\rho_{AB}^{(k)}
\left(\mathbb I\otimes S_{\boldsymbol d_1}\right)
+
\frac{\gamma_k}{4}
\left(\mathbb I\otimes S_{\boldsymbol d_2}\right)
\rho_{AB}^{(k)}
\left(\mathbb I\otimes S_{\boldsymbol d_2}\right).
\label{eq:app_ppm_state_derived}
\end{align}
 
\subsection{Proof of Proposition~\ref{prop:ppm_general_chsh}}
\label{app:ppm_chsh_derivation}
 
Define the three correlations of Eq.~\eqref{eq:ppm_correlations} at step $k$,
\begin{align}
X_k
&=
\operatorname{Tr}\!\left[\rho_{AB}^{(k)}\!\left(S_{\boldsymbol c_1}\otimes S_{\boldsymbol d_1}\right)\right]\!,
\nonumber\\
Y_k
&=
\operatorname{Tr}\!\left[\rho_{AB}^{(k)}\!\left(S_{\boldsymbol c_2}\otimes S_{\boldsymbol d_2}\right)\right]\!,
\label{eq:app_ppm_XY_def} \\
M_k
&=
\operatorname{Tr}\!\left[\rho_{AB}^{(k)}\left(S_{\boldsymbol c_2}\otimes\mathbb I\right)\right].
\label{eq:app_ppm_M_def}
\end{align}
Substituting Eq.~\eqref{eq:app_ppm_state_derived} into $X_{k+1}=\operatorname{Tr}[\rho_{AB}^{(k+1)}(S_{\boldsymbol c_1}\otimes S_{\boldsymbol d_1})]$ and evaluating each of the three terms exactly as in Eqs.~\eqref{eq:app_X_term1}--\eqref{eq:app_X_term3_cyclic}, but now with coefficients $\tfrac{3-\gamma_k}4,\tfrac14,\tfrac{\gamma_k}4$ in place of $\tfrac{2+\Delta_k}4,\tfrac14,\tfrac{1-\Delta_k}4$, gives
\begin{equation}
X_{k+1}
=
\left[
\frac{3-\gamma_k}{4}
+
\frac14
-
\frac{\gamma_k}{4}
\right]
X_k
=
\left(1-\frac{\gamma_k}2\right)X_k,
\label{eq:app_ppm_X_recursion}
\end{equation}
where the sign of the third term again follows from the orthogonal conjugation identity Eq.~\eqref{eq:pseudospin_conjugation_orthogonal}, $S_{\boldsymbol d_2}S_{\boldsymbol d_1}S_{\boldsymbol d_2}=-S_{\boldsymbol d_1}$. The same substitution into $Y_{k+1}$ gives, using $S_{\boldsymbol d_1}S_{\boldsymbol d_2}S_{\boldsymbol d_1}=-S_{\boldsymbol d_2}$ for the second term and $S_{\boldsymbol d_2}^3=S_{\boldsymbol d_2}$ for the third,
\begin{equation}
Y_{k+1}
=
\left[
\frac{3-\gamma_k}{4}
-
\frac14
+
\frac{\gamma_k}{4}
\right]
Y_k
=
\frac12 Y_k.
\label{eq:app_ppm_Y_recursion}
\end{equation}
For $M_{k+1}=\operatorname{Tr}[\rho_{AB}^{(k+1)}(S_{\boldsymbol c_2}\otimes\mathbb I)]$, both the second and third terms of Eq.~\eqref{eq:app_ppm_state_derived} involve $\mathbb I\otimes S_{\boldsymbol d_i}$ conjugating an operator, $S_{\boldsymbol c_2}\otimes\mathbb I$, that acts as the identity on mode $B$; cyclicity of the trace then leaves $S_{\boldsymbol d_i}^2=\mathbb I$ acting trivially on mode $B$ in both cases,
\begin{align}
&\operatorname{Tr}\!\left[
\left(\mathbb I\otimes S_{\boldsymbol d_i}\right)
\rho_{AB}^{(k)}
\left(\mathbb I\otimes S_{\boldsymbol d_i}\right)
\left(S_{\boldsymbol c_2}\otimes\mathbb I\right)
\right]
=
\operatorname{Tr}\!\left[
\rho_{AB}^{(k)}
\left(S_{\boldsymbol c_2}\otimes S_{\boldsymbol d_i}^2\right)
\right]
=
M_k,
\label{eq:app_M_invariance}
\end{align}
for $i=1,2$, so that
\begin{equation}
M_{k+1}
=
\left[
\frac{3-\gamma_k}{4}
+
\frac14
+
\frac{\gamma_k}{4}
\right]
M_k
=
M_k.
\label{eq:app_ppm_M_recursion}
\end{equation}
Alice's local marginal is completely unaffected by any of Bob$^{(k)}$'s measurement choices, which is expected physically, since every term of Eq.~\eqref{eq:app_ppm_state_derived} acts as the identity on mode $A$ and $M_k$ depends only on mode $A$.
 
The initial values are fixed by Eq.~\eqref{eq:ppm_correlations}, $X_1=\kappa$, $Y_1=\tau$, $M_1=m$. Iterating Eqs.~\eqref{eq:app_ppm_X_recursion}, \eqref{eq:app_ppm_Y_recursion}, and~\eqref{eq:app_ppm_M_recursion} gives
\begin{align}
X_k
&=
\kappa\prod_{j=1}^{k-1}\left(1-\frac{\gamma_j}2\right),
\qquad
Y_k
=
\frac{\tau}{2^{k-1}},
\qquad
M_k
=
m.
\label{eq:app_ppm_XYM_iterated}
\end{align}
Since $A_0+A_1=2\cos\varphi\,S_{\boldsymbol c_1}$ and $A_0-A_1=2\sin\varphi\,S_{\boldsymbol c_2}$, and Bob$^{(k)}$'s expectation operators are $B_0^{(k)}=S_{\boldsymbol d_1}$ and $B_1^{(k)}=\gamma_kS_{\boldsymbol d_2}+(1-\gamma_k)\mathbb I$, the CHSH value is
\begin{align}
\mathcal I_k^{\mathrm{PPM}}
&=
2\cos\varphi\,X_k
+
2\sin\varphi\,
\operatorname{Tr}\!\left[\rho_{AB}^{(k)}\!\left(S_{\boldsymbol c_2}\otimes B_1^{(k)}\right)\right]
\nonumber\\
&=
2\cos\varphi\,X_k
+
2\sin\varphi\left[\gamma_kY_k+(1-\gamma_k)M_k\right].
\label{eq:app_ppm_chsh_XYM}
\end{align}
Substituting Eq.~\eqref{eq:app_ppm_XYM_iterated}, expanding $(1-\gamma_k)M_k=M_k-\gamma_kM_k=m-\gamma_km$, and collecting the terms proportional to $\gamma_k$,
\begin{align}
\mathcal I_k^{\mathrm{PPM}}
&=
2\cos\varphi\,\kappa\prod_{j=1}^{k-1}\left(1-\frac{\gamma_j}2\right)
+
2m\sin\varphi
+
2\sin\varphi\,\gamma_k\left(\frac{\tau}{2^{k-1}}-m\right),
\label{eq:app_ppm_chsh_grouped}
\end{align}
and writing the last term as $\left(\gamma_k/2^{k-1}\right)\sin\varphi\left(\tau-2^{k-1}m\right)$ reproduces Eq.~\eqref{eq:ppm_general_chsh_value} exactly,
\begin{align}
\mathcal I_k^{\mathrm{PPM}}
=
2\Bigg[
&\kappa\cos\varphi
\prod_{j=1}^{k-1}
\left(1-\frac{\gamma_j}{2}\right)
+
m\sin\varphi
+
\frac{\gamma_k}{2^{k-1}}
\sin\varphi
\left(\tau-2^{k-1}m\right)
\Bigg].
\label{eq:app_ppm_chsh_final}
\end{align}
 
\subsection{Proof of Lemma~\ref{lem:ppm_monotonic}: monotonicity of the PPM sequence}
\label{app:ppm_monotonicity}
 
We prove Lemma~\ref{lem:ppm_monotonic}. Solving the PPM violation threshold at equality, as in Eq.~\eqref{eq:ppm_threshold}, define
\begin{equation}
L_k(\varphi)
=
\frac{2^{k-1}\cos^2\varphi\left[1-\prod_{j=1}^{k-1}(1-\gamma_j/2)\right]}{\sin\varphi\left(1-2^{k-1}\sin\varphi\right)},
\label{eq:app_Lk_def}
\end{equation}
so that the sequence used in Theorem~\ref{thm:ppm_unbounded_cv} is $\gamma_k=(1+\epsilon)L_k(\varphi)$, valid whenever all preceding terms are physical, and $+\infty$ otherwise. For a target chain length $N$ and $0<\sin\varphi<2^{1-N}$, the denominator $\sin\varphi(1-2^{k-1}\sin\varphi)$ is positive for every $k\leq N$, since $2^{k-1}\sin\varphi\leq2^{N-1}\sin\varphi<2^{N-1}\cdot2^{1-N}=1$.
 
For $k\geq3$, we compute the ratio of two consecutive values of Eq.~\eqref{eq:app_Lk_def}. The factor $\cos^2\varphi$ is common to both and cancels; the remaining two factors are the ratio of powers of $2$ and trigonometric denominators, and the ratio of the two bracketed products,
\begin{equation}
\frac{L_k(\varphi)}{L_{k-1}(\varphi)}
=
2\cdot
\frac{1-2^{k-2}\sin\varphi}{1-2^{k-1}\sin\varphi}
\cdot
\frac{1-\prod_{j=1}^{k-1}(1-\gamma_j/2)}{1-\prod_{j=1}^{k-2}(1-\gamma_j/2)}.
\label{eq:app_Lk_ratio}
\end{equation}
Since $\sin\varphi>0$, the numerator of the first fraction in Eq.~\eqref{eq:app_Lk_ratio} exceeds its denominator, and the denominator is itself positive,
\begin{equation}
1-2^{k-2}\sin\varphi
>
1-2^{k-1}\sin\varphi
>
0,
\label{eq:app_first_factor_bound}
\end{equation}
which shows the first fraction exceeds $1$. For the second fraction, every factor $1-\gamma_j/2$ lies in $(0,1)$ for a physical $\gamma_j\in(0,1]$, so the partial product $\prod_{j=1}^{M}(1-\gamma_j/2)$ is strictly decreasing in its upper limit $M$; taking $M=k-2$ and $M=k-1$,
\begin{equation}
\prod_{j=1}^{k-1}\left(1-\frac{\gamma_j}2\right)
<
\prod_{j=1}^{k-2}\left(1-\frac{\gamma_j}2\right),
\label{eq:app_product_decreasing}
\end{equation}
so that $1-\prod_{j=1}^{k-1}(1-\gamma_j/2)>1-\prod_{j=1}^{k-2}(1-\gamma_j/2)>0$, showing the second fraction in Eq.~\eqref{eq:app_Lk_ratio} also exceeds $1$. Both factors on the right of Eq.~\eqref{eq:app_Lk_ratio} therefore exceed $1$, in addition to the explicit factor of $2$, giving $L_k(\varphi)>2L_{k-1}(\varphi)$, and since $\gamma_k=(1+\epsilon)L_k(\varphi)$ for the same $\epsilon$ at every step,
\begin{equation}
\gamma_k
>
2\,\gamma_{k-1},
\qquad
k\geq3.
\label{eq:app_alpha_doubling}
\end{equation}
 
For $k=2$, Eq.~\eqref{eq:app_Lk_def} reduces to the single term $1-(1-\gamma_1/2)=\gamma_1/2$ in place of the product,
\begin{equation}
L_2(\varphi)
=
\frac{2\cos^2\varphi\cdot(\gamma_1/2)}{\sin\varphi(1-2\sin\varphi)}
=
\frac{\gamma_1\cos^2\varphi}{\sin\varphi(1-2\sin\varphi)},
\label{eq:app_L2_explicit}
\end{equation}
so that $\gamma_2=(1+\epsilon)L_2(\varphi)$ is proportional to $\gamma_1$, with proportionality constant $(1+\epsilon)\cos^2\varphi/[\sin\varphi(1-2\sin\varphi)]$. We show this constant exceeds $1$, so that $\gamma_2>\gamma_1$, by showing the stronger, $\epsilon$-independent inequality $\cos^2\varphi>\sin\varphi(1-2\sin\varphi)$ for every $\varphi$ in the range of interest. Writing $s=\sin\varphi$ and using $\cos^2\varphi=1-s^2$, this is equivalent to
\begin{equation}
1-s^2
-
s(1-2s)
=
1-s+s^2
>
0,
\label{eq:app_quadratic_positivity}
\end{equation}
and completing the square, $1-s+s^2=(s-\tfrac12)^2+\tfrac34$, which is manifestly positive for every real $s$. So Eq.~\eqref{eq:app_quadratic_positivity} holds unconditionally, giving $\cos^2\varphi>\sin\varphi(1-2\sin\varphi)$ for every $\varphi\in(0,\pi/4]$ with $1-2\sin\varphi>0$, and hence $\gamma_2>(1+\epsilon)\gamma_1>\gamma_1$. Together with Eq.~\eqref{eq:app_alpha_doubling}, this proves Lemma~\ref{lem:ppm_monotonic}.
 
\subsection{Proof of Lemma~\ref{lem:ppm_small_gamma}: the small-\texorpdfstring{$\gamma_1$}{gamma1} limit}
\label{app:ppm_small_gamma}
 
We prove Lemma~\ref{lem:ppm_small_gamma} by induction on $k$, showing that every finite $\gamma_k$ is a polynomial in $\gamma_1$ with no constant term, so that $\gamma_k\to0$ as $\gamma_1\to0^+$.
 
The base case $k=1$ is trivial, since $\gamma_1$ is itself such a polynomial. For $k=2$, Eq.~\eqref{eq:app_L2_explicit} shows $\gamma_2=(1+\epsilon)L_2(\varphi)=C_2\gamma_1$, with
\begin{equation}
C_2
=
\frac{(1+\epsilon)\cos^2\varphi}{\sin\varphi(1-2\sin\varphi)}
\label{eq:app_C2_def}
\end{equation}
a constant independent of $\gamma_1$, so $\gamma_2$ is linear in $\gamma_1$ with no constant term, and $\gamma_2\to0$ as $\gamma_1\to0^+$.
 
Suppose inductively that $\gamma_j$, for $j=1,\ldots,k-1$, are polynomials in $\gamma_1$ with no constant term, so that each $\gamma_j\to0$ as $\gamma_1\to0^+$. Then each factor $1-\gamma_j/2$ in Eq.~\eqref{eq:app_Lk_def} is a polynomial in $\gamma_1$ with constant term $1$, so their product $\prod_{j=1}^{k-1}(1-\gamma_j/2)$ is also a polynomial with constant term $1$,
\begin{equation}
\prod_{j=1}^{k-1}\left(1-\frac{\gamma_j}2\right)
\Bigg|_{\gamma_1=0}
=
1,
\label{eq:app_product_at_alpha1_zero}
\end{equation}
and therefore the bracket $1-\prod_{j=1}^{k-1}(1-\gamma_j/2)$ appearing in the numerator of Eq.~\eqref{eq:app_Lk_def} is a polynomial in $\gamma_1$ with no constant term. Every other factor of $L_k(\varphi)$, namely $2^{k-1}\cos^2\varphi$ and $\sin\varphi(1-2^{k-1}\sin\varphi)$, depends only on $\varphi$ and is independent of $\gamma_1$, so $\gamma_k=(1+\epsilon)L_k(\varphi)$ is, whenever finite, again a polynomial in $\gamma_1$ with no constant term. This completes the induction, so for every fixed $k\leq N$,
\begin{equation}
\lim_{\gamma_1\to0^+}\gamma_k
=
0,
\label{eq:app_alpha_limit_zero}
\end{equation}
which is Lemma~\ref{lem:ppm_small_gamma}. Combined with Lemma~\ref{lem:ppm_monotonic}, this shows that, for $\gamma_1$ chosen small enough, all of $\gamma_1,\ldots,\gamma_N$ can be made simultaneously smaller than unity while remaining strictly increasing, which is exactly what Theorem~\ref{thm:ppm_unbounded_cv} requires.

\subsection{Proof of Proposition~\ref{prop:ppm_necessary}: necessary conditions for PPM sharing}
\label{app:ppm_necessary}

We first show that every state obeys
\begin{align}
\kappa^2+m^2\leq1,
\label{eq:app_kappa_m_bound}
\end{align}
with $\kappa$ and $m$ defined in Eq.~\eqref{eq:ppm_correlations}. Consider the two operators $X=S_{\boldsymbol c_1}\otimes S_{\boldsymbol d_1}$ and $Z=S_{\boldsymbol c_2}\otimes\mathbb I$. Each squares to the identity, because every pseudospin operator does. They also anticommute, since $S_{\boldsymbol c_1}$ and $S_{\boldsymbol c_2}$ anticommute for orthogonal directions,
\begin{align}
XZ
&=S_{\boldsymbol c_1}S_{\boldsymbol c_2}\otimes S_{\boldsymbol d_1}
\nonumber\\
&=-S_{\boldsymbol c_2}S_{\boldsymbol c_1}\otimes S_{\boldsymbol d_1}
=-ZX.
\label{eq:app_XZ_anticommute}
\end{align}
For any real $\theta$, the operator $O_\theta=\cos\theta\,X+\sin\theta\,Z$ then satisfies
\begin{align}
O_\theta^2
&=\cos^2\theta\,X^2+\sin^2\theta\,Z^2+\sin\theta\cos\theta\,\{X,Z\}
\nonumber\\
&=\mathbb I,
\label{eq:app_O_square}
\end{align}
so its eigenvalues are $\pm1$ and $|\operatorname{Tr}(\rho O_\theta)|\leq1$ for every state $\rho$. Since $\operatorname{Tr}(\rho_{AB}^{(1)}O_\theta)=\kappa\cos\theta+m\sin\theta$, choosing $\cos\theta=\kappa/\sqrt{\kappa^2+m^2}$ and $\sin\theta=m/\sqrt{\kappa^2+m^2}$ gives $\sqrt{\kappa^2+m^2}\leq1$, which is Eq.~\eqref{eq:app_kappa_m_bound}. If $\kappa=m=0$, the bound holds trivially.

Next we bound the CHSH value of Bob$^{(N)}$. We write $P_N=\prod_{j=1}^{N-1}(1-\gamma_j/2)$, which satisfies $0<P_N\leq1$ because each factor lies between $1/2$ and $1$. Collecting the two terms of Eq.~\eqref{eq:ppm_general_chsh_value} that multiply $\sin\varphi$, we obtain for $k=N$
\begin{align}
\frac{\mathcal I_N^{\mathrm{PPM}}}{2}
=
\kappa P_N\cos\varphi+B_N\sin\varphi,
\label{eq:app_ppm_IN_rewritten}
\end{align}
with
\begin{align}
B_N=(1-\gamma_N)\,m+\gamma_N\,2^{1-N}\tau.
\label{eq:app_BN_def}
\end{align}
Because $0\leq\gamma_N\leq1$, the quantity $B_N$ is a weighted average of $m$ and $2^{1-N}\tau$, with weights $1-\gamma_N$ and $\gamma_N$. Using $|\tau|\leq1$, its magnitude obeys
\begin{align}
|B_N|
&\leq(1-\gamma_N)|m|+\gamma_N2^{1-N}
\nonumber\\
&\leq\max\left(|m|,2^{1-N}\right)\equiv b_N.
\label{eq:app_BN_bound}
\end{align}
Together with $|\kappa P_N\cos\varphi|\leq|\kappa||\cos\varphi|$, Eq.~\eqref{eq:app_ppm_IN_rewritten} then gives
\begin{align}
\frac{\mathcal I_N^{\mathrm{PPM}}}{2}
&\leq|\kappa||\cos\varphi|+b_N|\sin\varphi|
\nonumber\\
&\leq\sqrt{\kappa^2+b_N^2},
\label{eq:app_ppm_IN_bound}
\end{align}
where the last step is the Cauchy-Schwarz inequality for the vectors $(|\kappa|,b_N)$ and $(|\cos\varphi|,|\sin\varphi|)$, the second of which has unit length. This bound does not depend on $\varphi$ or on any of the probabilities $\gamma_1,\ldots,\gamma_N$.

Suppose now that $|m|\geq2^{1-N}$. Then $b_N=|m|$, and Eqs.~\eqref{eq:app_ppm_IN_bound} and~\eqref{eq:app_kappa_m_bound} give $\mathcal I_N^{\mathrm{PPM}}\leq2\sqrt{\kappa^2+m^2}\leq2$. Bob$^{(N)}$ then cannot violate the CHSH inequality, whatever the angle of Alice and the probabilities used by him and by the earlier Bobs. A violation at step $N$ therefore requires $|m|<2^{1-N}$, which is Eq.~\eqref{eq:ppm_necessary_m}.

When $|m|<2^{1-N}$, we have $b_N=2^{1-N}$, and Eq.~\eqref{eq:app_ppm_IN_bound} reads $\mathcal I_N^{\mathrm{PPM}}\leq2\sqrt{\kappa^2+4^{1-N}}$. This exceeds $2$ only if $\kappa^2>1-4^{1-N}$, which is Eq.~\eqref{eq:ppm_necessary_kappa}. Both conditions are thus necessary for $\mathcal I_N^{\mathrm{PPM}}>2$, for every state and every choice of the orthogonal pseudospin directions. This completes the proof.

\subsection{At most two violations without local polarization}
\label{app:ppm_no_polarization}

We show that the PPM protocol of Sec.~\ref{sec:ppm} supports at most two sequential violations when $m=0$, for all values $0<\kappa\leq1$ and $0<\tau\leq1$ of the two correlations in Eq.~\eqref{eq:ppm_correlations}. For $m=0$, Eq.~\eqref{eq:ppm_general_chsh_value} reads
\begin{equation}
\frac{\mathcal I_k^{\mathrm{PPM}}}{2}
=
\kappa\cos\varphi\prod_{j=1}^{k-1}\left(1-\frac{\gamma_j}{2}\right)
+
\frac{\gamma_k}{2^{k-1}}\,\tau\sin\varphi .
\label{eq:app_nopol_chsh}
\end{equation}
Both terms are non-negative and increase with $\kappa$ and $\tau$, so a sequence of probabilities that gives violations for some $(\kappa,\tau)$ also gives violations for $\kappa=\tau=1$. It therefore suffices to exclude a third violation in that case. Let $t=\tan(\varphi/2)$, so that $(1-\cos\varphi)/\sin\varphi=t$ and $\cos\varphi/\sin\varphi=(1-t^2)/(2t)$. The condition $\mathcal I_1^{\mathrm{PPM}}>2$ requires
\begin{equation}
\gamma_1>\frac{1-\cos\varphi}{\sin\varphi}=t,
\label{eq:app_nopol_a1}
\end{equation}
and, using this bound, $\mathcal I_2^{\mathrm{PPM}}>2$ requires
\begin{equation}
\gamma_2
>
\frac{2\left[1-\cos\varphi\left(1-\gamma_1/2\right)\right]}{\sin\varphi}
>
2t+\frac{1-t^2}{2}
>
\frac12 .
\label{eq:app_nopol_a2}
\end{equation}
Hence $\left(1-\gamma_1/2\right)\left(1-\gamma_2/2\right)<3/4$. With $\gamma_3\leq1$, the third value obeys
\begin{equation}
\frac{\mathcal I_3^{\mathrm{PPM}}}{2}
\leq
\cos\varphi\left(1-\frac{\gamma_1}{2}\right)\left(1-\frac{\gamma_2}{2}\right)+\frac{\sin\varphi}{4}
<
\frac34+\frac14
=
1,
\label{eq:app_nopol_a3}
\end{equation}
so Bob$^{(3)}$ cannot violate the CHSH inequality. This reproduces, within the present protocol, the two-observer regime found for maximally entangled qubit pairs with local randomness~\cite{SteffinlongoTavakoli2022}.

The same steps give the conditions for two violations. For $\kappa=1$ and general $\tau$, the smallest admissible probabilities are $\gamma_1=t/\tau$ and $\gamma_2=2t/\tau+(1-t^2)/(2\tau^2)$. The second expression increases with $t$ as long as $t<2\tau$, and for $t\geq2\tau$ the first probability already exceeds unity. Its infimum is therefore $1/(2\tau^2)$, approached for $t\to0$, and two violations are possible if and only if $\tau>1/\sqrt2$. This is the case in which Bob measures sharply along the perfectly correlated direction and applies the probabilistic measurement along the transverse one, with $\tau=\kappa_\rho$. For $\tau=1$ and general $\kappa$, which is the choice of directions used in Sec.~\ref{sec:state_specific_results} applied to a state without local polarization, the smallest admissible second probability is $(1-\kappa\cos\varphi)(2\sin\varphi+\kappa\cos\varphi)/\sin^2\varphi$, and a numerical minimization over $\varphi$ shows that it lies below unity only for $\kappa>0.987$.

\subsection{A criterion for a third violation}
\label{app:ppm_third}

The photon-subtracted states have a nonzero local polarization, so the argument of Appendix~\ref{app:ppm_no_polarization} does not apply to them. We now show that, for the measurement directions of Sec.~\ref{sec:state_specific_results}, the existence of a third violation can nevertheless be decided by the sign of a single explicit function of Alice's angle, which removes the need to search over sequences of probabilities.

Take $\tau=1$ and $0\le m<1/4$, the latter being necessary for a third violation by Proposition~\ref{prop:ppm_necessary}. For $0<\varphi<\pi/2$ we define the gap
\begin{align}
D(\varphi)=1-\kappa\cos\varphi-m\sin\varphi,
\label{eq:app_third_gap}
\end{align}
which is non-negative because $\kappa\cos\varphi+m\sin\varphi\leq\sqrt{\kappa^2+m^2}\leq1$. We further define the two probabilities
\begin{align}
\hat\gamma_1(\varphi)
&=
\frac{D}{(1-m)\sin\varphi},
\nonumber\\
\hat\gamma_2(\varphi)
&=
\frac{D+\tfrac12\kappa\cos\varphi\,\hat\gamma_1}{\left(\tfrac12-m\right)\sin\varphi},
\label{eq:app_third_gammas}
\end{align}
and the function
\begin{align}
H(\varphi)
&=
D+\kappa\cos\varphi
\left[1-\left(1-\frac{\hat\gamma_1}{2}\right)\left(1-\frac{\hat\gamma_2}{2}\right)\right]
\nonumber\\
&\quad-\left(\frac14-m\right)\sin\varphi .
\label{eq:app_third_H}
\end{align}

\begin{lemma}
\label{lem:ppm_third}
Let $\tau=1$ and $0\le m<1/4$. Three sequential PPM violations are possible if and only if there is an angle $0<\varphi<\pi/2$ with $\hat\gamma_1(\varphi)<1$, $\hat\gamma_2(\varphi)<1$, and $H(\varphi)<0$.
\end{lemma}

\begin{proof}
With $\tau=1$, Eq.~\eqref{eq:ppm_general_chsh_value} shows that the conditions $\mathcal I_k^{\mathrm{PPM}}>2$ for $k=1,2,3$ read
\begin{align}
\gamma_1\left(1-m\right)\sin\varphi
&>
D,
\nonumber\\
\gamma_2\left(\tfrac12-m\right)\sin\varphi
&>
D+\tfrac12\kappa\cos\varphi\,\gamma_1,
\nonumber\\
\gamma_3\left(\tfrac14-m\right)\sin\varphi
&>
D+\kappa\cos\varphi\,\Big[1-\Big(1-\frac{\gamma_1}{2}\Big)\Big(1-\frac{\gamma_2}{2}\Big)\Big].
\label{eq:app_third_conditions}
\end{align}
Suppose first that three violations occur. The first line of Eq.~\eqref{eq:app_third_conditions} gives $\gamma_1>\hat\gamma_1$. Since $\kappa\cos\varphi\geq0$, the right-hand side of the second line is nondecreasing in $\gamma_1$, so $\gamma_2>\hat\gamma_2$. The bracket in the third line is nondecreasing in both $\gamma_1$ and $\gamma_2$ on $[0,1]$, so the right-hand side of the third line exceeds the value obtained by inserting $\hat\gamma_1$ and $\hat\gamma_2$. Using $\gamma_3\leq1$ on the left-hand side then gives $H(\varphi)<0$, while $\hat\gamma_1<\gamma_1\leq1$ and $\hat\gamma_2<\gamma_2\leq1$. Conversely, if $H(\varphi)<0$ with $\hat\gamma_1,\hat\gamma_2<1$ at some angle, we take $\gamma_1$ and $\gamma_2$ slightly above $\hat\gamma_1$ and $\hat\gamma_2$. The first two lines of Eq.~\eqref{eq:app_third_conditions} then hold, and by continuity the right-hand side of the third line stays below $(\tfrac14-m)\sin\varphi$, so $\gamma_3=1$ satisfies it. This completes the proof.
\end{proof}

The function $H$ is elementary, and its minimum over $\varphi$ is easily computed for every value of the squeezing. For the asymmetric and symmetric photon-subtracted states, the requirement $m_\rho<1/4$ restricts the squeezing to $\lambda>1/\sqrt3\approx0.577$ and to $\lambda^2>(\sqrt2-1)/(\sqrt2+1)$, that is $\lambda>0.414$, respectively. Minimizing $H$ over a logarithmic grid of $3\times10^5$ angles for every $\lambda$ in these ranges up to $\lambda=0.9999$, with $\kappa_\rho$ evaluated at high precision, gives a minimum of $0.107$ for $\xi_1$ and $0.249$ for $\xi_2$, attained at the lower ends where $m_\rho=1/4$. As $\lambda\to1$ the pair $(\kappa_\rho,m_\rho)$ approaches $(1,0)$ and the minimum of $H$ approaches $1/4$, its value for the pseudospin singlet, consistent with Appendix~\ref{app:ppm_no_polarization}. By Lemma~\ref{lem:ppm_third}, neither photon-subtracted state therefore supports a third violation with these measurement directions. As a check, the TMSV at $r=1.5$, which supports three violations, gives a minimum of about $-0.015$.

\bibliography{main}
\end{document}